\documentclass[12pt]{article}
\usepackage[margin=1in]{geometry}
\usepackage[T1]{fontenc}
\usepackage[utf8]{inputenc}
\usepackage{lmodern}
\usepackage{amsmath,amssymb,amsthm,mathtools}
\usepackage{bbm}
\usepackage{booktabs}
\usepackage{enumitem}

\usepackage{stmaryrd}
\usepackage{setspace}
\usepackage[authoryear]{natbib}
\usepackage[bottom]{footmisc}
\usepackage[unicode=true,
 bookmarks=true,
 bookmarksnumbered=true,
 breaklinks=false,pdfborder={0 0 1},backref=section,colorlinks=false]
 {hyperref}
\hypersetup{
    colorlinks=true,
    linkcolor=blue,
    citecolor=blue,
    urlcolor=blue
}

\usepackage{xcolor}

\makeatletter

\usepackage{amsfonts}
\usepackage{lscape}
\usepackage{appendix}
\usepackage{dcolumn}
\usepackage{rotating}
\usepackage{comment}
\usepackage{color}

\usepackage{diagbox}
\usepackage[flushleft]{threeparttable}
\usepackage{pgf}
\usepackage{tikz}
\usepackage{caption}
\usepackage{subcaption}
\usepackage{tkz-tab}
\usepackage{tikz-3dplot}
\usetikzlibrary{calc}
\usetikzlibrary{arrows, automata}

\usepackage{changepage}
\usepackage{booktabs}
\usepackage{graphicx}

\usepackage{etoolbox}
\AfterEndEnvironment{proof}{\vspace{0.6\baselineskip}}

\newcolumntype{d}[1]{D{.}{.}{#1}}
\newcolumntype{t}[1]{D{,}{,}{#1}}
\newcolumntype{i}[1]{D{.}{}{#1}}
\newtheorem{theorem}{Theorem}[section]

\newtheorem{algorithm}{Algorithm}[section]
\newtheorem{assumption}{Assumption}[section]

\newtheorem{corollary}{Corollary}[section]

\newtheorem{definition}{Definition}[section]
\newtheorem{example}{Example}[section]

\newtheorem{lemma}{Lemma}[section]

\newtheorem{proposition}{Proposition}[section]
\newtheorem{remark}{Remark}[section]

\theoremstyle{plain}

\numberwithin{equation}{section}

\usepackage{xcolor}

\newcommand{\R}{\mathbb{R}}
\newcommand{\E}{\mathbb{E}}
\newcommand{\Prb}{\mathbb{P}}
\newcommand{\ind}{\mathbf{1}}
\newcommand{\dd}{\,\mathrm{d}}
\newcommand{\argmax}{\operatorname*{arg\,max}}

\newcommand{\interior}{\operatorname{int}}
\newcommand{\supp}{\operatorname{supp}}
\newcommand{\weak}{\rightsquigarrow}
\newcommand{\weakP}{\weak_{\Prb}}
\newcommand{\calD}{\mathcal{D}}
\newcommand{\calY}{\mathcal{Y}}
\newcommand{\calX}{\mathcal{X}}

\newcommand{\calR}{\mathcal{R}}
\newcommand{\calT}{\mathcal{T}}

\newcommand{\calF}{\mathcal{F}}

\newcommand{\calU}{\mathcal{U}}

\newcommand{\asf}{\operatorname{ASF}}

\newcommand{\1}{\mathbbm 1}

\newcommand{\Pn}{\mathbb{P}_n}
\newcommand{\ZZ}{\mathbb{Z}}

\makeatother

\begin{document}
\title{Changes-in-Changes with a Continuous Treatment}
\author{Zhengrun Chen\thanks{Department of Economics, University of North Carolina at Chapel Hill. Email: \href{mailto: zhengrun@unc.edu}{zhengrun@unc.edu}.\\ I am deeply indebted to my advisor, D\'esir\'e K\'edagni, for his invaluable guidance and support. I am also grateful to my committee members, Andrii Babii, Samuel Higbee, Valentin Verdier, and Ye Wang, for their generous feedback and advice. I thank the participants in the UNC Econometrics Workshop and the 2026 Southern Economic Association Annual Meeting for their helpful comments. All errors are my own.}}

\date{\today}

\maketitle

\begin{abstract}

This paper extends the changes-in-changes framework to continuously distributed treatments in a two-period panel without requiring exact stayers. Existing approaches typically identify effects for subpopulations associated with realized treatment changes.  We instead establish point identification of counterfactual outcome distributions across treatment levels for the entire population, allowing for endogenous selection into treatment. We model selection through a copula between potential outcomes and treatment, assuming it is stable over time and belongs to a one-parameter family. We then exploit cross-period variation in treatment ranks to recover the counterfactual distributions.  We also establish identification under more flexible local Gaussian restrictions that relax the one-parameter copula restriction. We propose a semiparametric estimator based on distribution regression and establish its asymptotic properties. An application to extreme heat exposure and U.S. corn yields finds that higher heat exposure shifts the yield distribution downward, with larger losses in the lower tail.

\vspace{0.16in}

\end{abstract}


\medskip


\newpage 
\section{Introduction\label{sec:Introduction}}

Changes-in-changes (CiC), introduced by \citet{athey2006identification}, is a nonlinear extension of difference-in-differences (DiD) for evaluating the effects of policy interventions and treatments. Unlike standard DiD, CiC allows for nonlinear time effects that vary with unobserved individual characteristics, and its identifying assumptions are invariant to strictly increasing transformations of the outcome. Moreover, CiC identifies the distribution of untreated potential outcomes for the treated group, allowing researchers to study distributional effects beyond the average treatment effect. 

The canonical CiC framework, however, considers a binary treatment. Many empirical settings instead involve treatments that vary continuously in intensity, such as school spending, medication dosage, and heat exposure. In these settings, researchers may be interested in how outcomes respond to different treatment levels and how these responses vary across the outcome distribution. For example, how does additional school spending affect student achievement, and do the effects differ across the achievement distribution? These questions are particularly relevant for policies aimed at reducing educational inequality. Similarly, how does increased heat exposure affect crop yields, and does it disproportionately increase the risk of poor harvests? 
Answering such questions requires identifying counterfactual outcome distributions, that is, the distributions of outcomes that would be observed if all units received a given treatment level. This paper examines how CiC can be extended to continuous treatments and, in particular, under what conditions these counterfactual distributions can be identified.


Extending CiC to continuous treatments raises several challenges. First, there may be no natural control group. When treatment is continuously distributed, untreated units may not exist, and exact stayers, whose treatment remains unchanged across periods, may occur with probability zero. The usual treated--control comparison therefore cannot be used to separate treatment effects from a common time trend. Second, identifying treatment effects across treatment levels is challenging in the presence of treatment effect heterogeneity and endogenous selection. A common approach in settings with continuous treatments is to use a two-way fixed-effects (TWFE) regression, assuming homogeneity of treatment effects. When treatment effects are heterogeneous, however, the TWFE coefficient may not have a causal interpretation, even in a two-period setting \citep{callaway2026continuous}. Recent continuous-treatment DiD methods accommodate heterogeneous treatment effects, but they typically identify average effects for subpopulations associated with particular treatment levels or realized treatment changes \citep{callaway2026continuous,de2024difference,de2026difference}. A similar limitation arises in the continuous-treatment CiC framework of \citet{dhaultfoeuille2023changes}, which identifies treatment effects between particular pairs of treatment levels for specific subpopulations. Without additional restrictions on selection into treatment, these approaches do not generally reveal how the population would respond to alternative treatment levels or how these responses vary across the outcome distribution. 

This paper develops a framework for identifying treatment effects between any two treatment levels for the full population.
Specifically, we consider a two-period panel with continuously distributed treatments in both periods and focus on a static setting in which outcomes depend only on contemporaneous treatment. By imposing restrictions on the dependence between potential outcomes and treatment, we point-identify counterfactual outcome distributions across treatment levels in each period. These distributions allow us to characterize potentially nonlinear average and quantile dose-response functions and evaluate the distributional effects of changes in treatment intensity.

The identification strategy proceeds as follows. First, we use \emph{quasi-stayers}, units whose treatment changes only slightly across periods, to identify and remove the common time trend; see Section~\ref{subsec:Timetrend}. Second, after detrending, we turn to the identification of counterfactual outcome distributions. To convey the intuition, let $Y(d)$ denote the detrended potential outcome under treatment level $d$. Our goal is to identify the marginal distribution of $Y(d)$ in the full population. The main challenge is that we observe $Y(d)$ only for units receiving treatment $d$, who may not be representative of the full population because of selection. To address this problem, we exploit variation in the rank of a given treatment level $d$ across periods. For example, the same treatment level $d$ may lie at the 20th percentile of the treatment distribution in one period and at the 60th percentile in the other. We therefore observe two conditional distributions of $Y(d)$ corresponding to different treatment ranks. This variation provides information about the dependence between potential outcomes and treatment. We model this dependence using a \emph{copula}, which characterizes the relationship between potential outcome ranks and treatment ranks, and assume that the copula is stable over time. Under a one-parameter copula specification, these two distinct treatment ranks provide sufficient variation to identify the distribution of $Y(d)$; see Section~\ref{subsec:counterfactual}.

The use of a copula fits naturally into the rank-based framework of CiC. Because a copula captures dependence in terms of ranks, it is invariant to strictly increasing transformations of either variable. It also separates the dependence structure from the marginal distributions, allowing us to model selection without restricting the marginals. Our copula stability assumption requires this dependence structure to remain unchanged across periods. Economically, this means that the rank-based pattern of selection into treatment remains stable over time. For example, if individuals with higher treatment ranks tend to have higher potential outcome ranks in one period, this pattern persists in the other. The one-parameter copula then provides a parsimonious structure for extrapolating the dependence across treatment ranks. To allow for more flexible dependence structures, we also consider alternative nonparametric restrictions based on a local Gaussian representation, which preserve point identification; see Section~\ref{subsec:LGR}.

Based on the identification argument, we propose a semiparametric plug-in estimator. We first estimate the relevant conditional distributions by distribution regression, and then plug them into the identification formulas to recover counterfactual outcome distributions and their functionals of interest. We establish asymptotic properties of these estimators, and show the validity of the bootstrap for constructing pointwise confidence intervals and simultaneous confidence bands. The estimation and inference procedures build on \citet{chernozhukov2013inference}, while accounting for the estimation of the common time trend and the nonlinear mapping to counterfactual distributions.

We illustrate the method by studying the effect of extreme heat on corn yields, an application motivated by the nonlinear temperature response documented by \citet{schlenker2009nonlinear}.  The analysis uses a U.S. county-level panel for 2007--2008, with extreme heat exposure measured by cumulative degree-days above $29^\circ$C during the growing season. Our framework allows us to study how the effects of extreme heat vary across exposure levels and across the yield distribution. The results suggest that greater heat exposure shifts the yield distribution downward, with larger declines in the lower tail.

\paragraph{Related Literature} 
This paper connects to several strands of literature. It is most closely related to \citet{dhaultfoeuille2023changes}, who extend the changes-in-changes approach to continuous treatments in two-period repeated cross-sections. Their identification strategy relies on the stability of unobserved heterogeneity conditional on treatment rank and a crossing point of the treatment CDFs across periods, where this crossing point serves as a control group for identifying time effects. Under their baseline assumptions, treatment effects are identified only between doses with the same treatment rank across periods. For example, for units receiving dose $d$ in one period, they identify the effect of moving from $d$ to dose $d'$ that has the same treatment rank in the other period. Identifying a broader set of effects requires additional structure. They obtain point identification of average partial effects under a linear random coefficient model and partial identification of average and quantile treatment effects under shape restrictions with three periods. Our approach differs in two respects. First, with panel data, we identify the common time trend using quasi-stayers and therefore do not require a crossing point of treatment CDFs. Second, we maintain a flexible nonlinear outcome model and instead impose restrictions on the dependence between outcome and treatment to identify a broader class of treatment effects.


The second strand is DiD with continuous treatments. \citet{callaway2026continuous} consider a two-period panel in which all units are untreated in the baseline period and receive a continuously distributed treatment in the follow-up period. Under a generalized parallel trends assumption, they identify the effect of moving from $0$ to dose $d$ for the units who actually receive dose $d$, while comparisons across doses need not have a causal interpretation. They further show that identifying a population average dose-response curve requires a stronger parallel trends assumption that rules out selection into dose. Our setting differs in that treatment is continuously distributed in both periods. Instead of ruling out selection into dose, we allow for endogenous selection while imposing structure on it. \citet{de2024difference} and \citet{de2026difference} consider settings in which treatment is continuously distributed in both periods. 
Their target parameters, however, differ from ours. They identify group-specific effects associated with realized treatment changes and use weighted averages of these effects as their main estimand. In contrast, we target counterfactual outcome distributions across different treatment levels for the full population.

Our paper also connects to the literature on nonseparable panel data models. With flexible outcome models and multidimensional unobserved heterogeneity, time homogeneity restrictions generally identify treatment effects only for subpopulations associated with realized treatment paths; see, for example, \citet{hoderlein2012nonparametric,chernozhukov2013average,chernozhukov2015nonparametric}. In particular, \citet{hoderlein2012nonparametric} and \citet{chernozhukov2015nonparametric} identify marginal effects for stayers. Identifying effects beyond these subpopulations requires additional structure. In linear correlated random coefficient models, \citet{chamberlain1982multivariate} and \citet{graham2012identification} identify average partial effects. \citet{arellano2012identifying} identify the distribution of random coefficients under conditional independence between random coefficients and time-varying errors, together with restrictions on the serial dependence of errors. Our framework does not impose either type of restriction. \citet{ishihara2020identification} instead maintains a nonlinear outcome model but assumes a scalar unobservable and strict monotonicity in it. Under support restrictions on the treatment path, he identifies the structural function. In contrast, our paper identifies counterfactual outcome distributions at each treatment level, while allowing for a nonlinear outcome model and multidimensional unobserved heterogeneity.

Finally, our paper is related to work that uses dependence restrictions to identify counterfactual distributions. In binary-treatment DiD settings, \citet{callaway2018quantile} and \citet{callaway2019quantile} impose restrictions on the copula between baseline untreated potential outcomes and the change of untreated potential outcomes, across groups or over time. \citet{ghanem2025evaluating} instead assume that the copula between untreated potential outcomes and group membership is stable over time. We extend this idea to a continuous treatment by imposing stability of the dependence between potential outcome and contemporaneous treatment. Our identification strategy is also closely related to approaches in the IV literature that impose structure on dependence. Our one-parameter copula specification builds on \citet{han2017identification}, who use a parametric copula together with a dependence ordering condition to identify structural parameters in a triangular threshold-crossing model. \citet{pereda2023identification} adopts a similar copula assumption to identify the structural quantile function in a nonseparable triangular model with a binary treatment and a binary instrument. Our local Gaussian restriction is closely related to the constant local dependence condition in \citet{chernozhukov2025distribution} and \citet{chernozhukov2024estimating}, who use local dependence restrictions to identify causal effects with a binary instrument. In our setting, time plays an analogous role to an instrument. However, unlike a valid excluded instrument, time may directly affect outcomes. We therefore first identify and remove the time effects and then use cross-period variation in treatment distributions for identification.

\paragraph{Outline.}
The paper is organized as follows. Section~\ref{sec:Model} introduces the setup, target parameters, and identifying assumptions. Section~\ref{sec:Identification} establishes identification of the time transformation and the counterfactual outcome distribution. Section~\ref{sec:Extension} discusses extensions of the baseline framework. Section~\ref{sec:Inference} outlines our estimator as well as its large sample properties. Section~\ref{sec:Simulation} presents a simulation study. Section~\ref{sec:Applications} provides an empirical illustration, and Section~\ref{sec:Conclusions} concludes. Proofs and supplementary results are provided in the \hyperref[app:start]{Appendix}.

\paragraph{Notation.} 
For random variables $X$ and $Y$, let $F_{X\mid Y}(x\mid y)$ denote the conditional CDF of $X$ given $Y=y$, and for $\tau\in(0,1)$, let $F^{-1}_{X\mid Y}(\tau\mid y)\equiv \inf \{x\in \mathbb{R}:F_{X\mid Y}(x\mid y)\geq \tau\} $ denote the conditional $\tau$-th quantile of $X$ given $Y=y$. Equality in distribution is denoted by $\overset{\mathcal{L}}{=}$. The support of the random variable $X$ is denoted by $\supp(X)$. For any set $\mathcal{A}$, its interior is denoted by $\interior(\mathcal{A})$.   


\section{Analytical Framework\label{sec:Model}}

\subsection{Setup\label{subsec:Setup}}

Units are drawn from an infinite superpopulation and observed over two periods.\footnote{For ease of exposition, we focus on the two-period case, although this framework naturally extends to settings with more than two periods.} A unit may represent an individual, a firm, or a geographical entity.  In each period, we observe the treatment received by a unit and the corresponding outcome. Our goal is to study the causal effect of the treatment on the outcome. 

We consider a potential outcome framework with a continuously distributed treatment. Let $D_{it}$ denote the treatment received by unit $i$ in period $t\in\{1,2\}$, and write $\mathbf D_i=(D_{i1},D_{i2})$ for the treatment path. Let $Y_{it}(d)$ denote the potential outcome if the contemporaneous treatment were set to $d\in\calD$, where $\mathcal{D}\subseteq\mathbb{R}$ is the treatment domain over which the potential outcomes are defined. This notation imposes a static treatment effect restriction: the potential outcome at time \(t\) depends only on the contemporaneous treatment and not directly on past or future treatments.\footnote{ To state this explicitly, let $Y_{it}(\mathbf{d})$ denote the potential outcome if the treatment path were set to $\mathbf{d}=(d_1,d_2)\in\mathcal{D}^2$. We assume that $Y_{it}(\mathbf{d})=Y_{it}(d_{t})$ for all $\mathbf{d}\in\mathcal{D}^2$ and $t\in\{1,2\}$. This restriction rules out both anticipation effects and lagged treatment effects.} Let $Y_{it}$ be the observed outcome, which satisfies the consistency condition $Y_{it}=Y_{it}(D_{it})$. For notational convenience, let $\calD _t \equiv \supp(D_t)$ and $\calY_t \equiv \operatorname{supp}(Y_t) $ denote the supports of the treatment and outcome, respectively.


The observed data therefore consist of a panel $(Y_{i1},Y_{i2},D_{i1},D_{i2})$ for each unit. Baseline covariates $X_i$ can also be incorporated; we suppress them in the baseline analysis for ease of exposition and introduce them explicitly in Section~\ref{sec:Extension}. Throughout, we suppress the unit index $i$ when there is no ambiguity.

\subsection{Parameters of Interest}\label{subsec:parameters}

Our main object of interest is the counterfactual distribution of outcomes under each treatment level $d$,
\[
F_{Y_t(d)}(y)\equiv \mathbb{P}\left( Y_t(d) \le y \right), \qquad
d\in\mathcal D, \quad t\in\{1,2\} .
\]
This is the outcome distribution that would be observed if all units were assigned treatment $d$ in period $t$. The full distribution reveals heterogeneity in treatment effects that is not captured by average effects, which can be important for policy evaluation \citep{heckman2007econometric}. It is also a building block for many causal parameters, such as average and quantile treatment effects, which can be obtained as functionals of the counterfactual distribution \citep{imbens2009identification}. We define several such parameters below.

\paragraph{Average effects.}
The \emph{average structural function} (ASF) is defined as
\begin{equation*}
    {ASF}_{t}(d) \equiv \mathbb{E}[Y_{t}(d)] = \int_{\mathbb{R}} y \, dF_{Y_t(d)}(y).
\end{equation*}
For any $d, d' \in \mathcal{D}$, the \emph{average treatment effect} (ATE) of changing from $d$ to $d'$ is
\begin{equation*}
    ATE_{t}(d,d') \equiv {ASF}_{t}(d')-{ASF}_{t}(d).
\end{equation*}

\paragraph{Quantile effects.}
For $\tau \in (0,1)$, the \emph{quantile structural function} (QSF) is defined as the $\tau$-th quantile of the potential outcome distribution
\begin{equation*}
    QSF_{t}(\tau,d) \equiv F^{-1}_{Y_t(d)}(\tau)= \inf\{y \in \mathbb{R} : F_{Y_t(d)}(y) \geq \tau\}.
\end{equation*}
For any $d, d' \in \mathcal{D}$, the corresponding \emph{quantile treatment effect} (QTE) is defined as\footnote{A QTE compares quantiles of two marginal outcome distributions. It generally differs from a quantile of the individual treatment effect $Y_t(d')-Y_t(d)$.}
\begin{equation*}
    {QTE}_{t}(\tau,d,d') 
    \equiv {QSF}_{t}(\tau,d')-{QSF}_{t}(\tau,d).
\end{equation*}
Under additional smoothness conditions, one may also consider marginal effects obtained by differentiating ASF or QSF with respect to the treatment.


\subsection{Assumptions\label{subsec:Assumptions}}

We maintain the following assumptions.

\begin{assumption}[Common Time Trend]\label{ass:commontrend}
For each $t\in\{1,2\}$ and $d\in\mathcal{D}$,
\begin{equation}\label{eq:model}
Y_{it}(d)=g_{t}\bigl(\hspace{0.6mm} \widetilde{Y}_{it}(d) \hspace{0.6mm} \bigr)
\end{equation}
where $\widetilde{Y}_{it}(d)\in \mathbb{R}$, and $ y\mapsto g_t(y)$ is strictly increasing, with the normalization $g_2(y)=y$.
\end{assumption}



We represent potential outcomes using a common time transformation and an underlying detrended outcome. The transformations $g_t$ capture common time effects, such as aggregate shocks or technological change. These effects may be nonlinear and vary across the underlying outcome distribution, but must preserve outcome ranks and cannot depend directly on treatment intensity. The specification nests, for example, additive time effects, $ g_t(y)=\delta_t+y$, as well as location-scale time effects, $ g_t(y)=\delta_t+ s_t \cdot y$ with $s_t>0$, as considered in \citet{chernozhukov2015nonparametric}. We refer to $\widetilde{Y}_{it}(d)$ as the detrended potential outcome, since it is net of the common time transformation $g_t$. It can, for example, arise from a structural relationship
\[
    \widetilde{Y}_{it}(d)=h(d,U_{it}),
\]
where $U_{it}$ denotes possibly multidimensional unobserved heterogeneity, such as preferences, ability, productivity, or soil quality. The normalization $g_2(y)=y$ is without loss of generality. To see this, if we take period 2 as the reference period and redefine the detrended potential outcome as $ \widetilde{Y}_{it}^*(d) 
= g_2 \left(\widetilde{Y}_{it}(d)\right)$ and the time transformation as
    $g_t^* = g_t\circ g_2^{-1},$ then $g_2^*$ is the identity map. Hence, throughout the analysis, it suffices to identify the period-1 transformation $g_1$.

 Assumption~\ref{ass:commontrend} is analogous to the changes-in-changes assumption that the time transformation of untreated potential outcomes is common across treatment groups. In our setting, the time trend is common across all treatment levels.

\begin{assumption}[Conditional Stationarity]\label{ass:stationary} The conditional distribution of $\widetilde{Y}_{it}(d)$ given the treatment path $\mathbf{D}_i$ is the same across $t$. That is, for all $d\in\mathcal{D}$ and $\mathbf{d}=(d_1,d_2)\in\supp(D_1,D_2)$,
\begin{equation}\label{eq:condstat}
\widetilde{Y}_{i1}(d)\mid\mathbf{D}_{i}=\mathbf{d} \ \overset{\mathcal{L}}{=} \ \widetilde{Y}_{i2}(d)\mid\mathbf{D}_{i}=\mathbf{d}.
\end{equation}
\end{assumption}

Assumption~\ref{ass:stationary} is commonly used in the panel data literature \citep[see, e.g.,][]{manski1987semiparametric,
hoderlein2012nonparametric,graham2012identification,
chernozhukov2013average,chernozhukov2015nonparametric}. It requires that, conditional on the realized treatment path, the distribution of the detrended potential outcome at each treatment level $d$ is invariant across periods.  To illustrate, suppose
\[
    \widetilde{Y}_{it}(d)
    =
    h(d,\alpha_i,\varepsilon_{it}),
\]
where $\alpha_i$ captures time-invariant unobserved heterogeneity and $\varepsilon_{it}$ is a time-varying idiosyncratic shock. Then
Assumption~\ref{ass:stationary} holds if
\begin{equation}\label{eq:condstat2}
    \varepsilon_{i1}
    \mid \alpha_i,\mathbf{D}_i=\mathbf{d}
    \ \overset{\mathcal L}{=}\ 
    \varepsilon_{i2}
    \mid \alpha_i,\mathbf{D}_i=\mathbf{d}.
\end{equation}
Condition~\eqref{eq:condstat2} allows $\alpha_i$ to be arbitrarily correlated with the treatment path $\mathbf{D}_i$, while requiring the conditional distribution of the idiosyncratic shock to remain stable over time. 

Since we allow selection into treatment based on unobserved characteristics that affect outcomes,  $\widetilde{Y}_t(d)$ and $D_t$ may be dependent. We characterize this dependence using a copula,\footnote{A function $C:[0,1]^2\to[0,1]$ is a two-dimensional copula if:
(i) for all $u\le u'$ and $v\le v'$,  $C(u',v')+C(u,v)\ge C(u',v)+C(u,v')$, and (ii) for all $u,v\in[0,1]$, $C(u,0)=C(0,v)=0$, $C(1,v)=v$, and $C(u,1)=u$.} and our identification requires some structure on it.

For a fixed treatment level $d$, let $C_{\widetilde{Y}_t(d),D_t}$ denote the copula of $(\widetilde{Y}_t(d),D_t)$. By Sklar's theorem
\citep{sklar1959fonctions}, their joint distribution can be expressed as\footnote{Here, $d$ denotes the treatment level at which the potential outcome is evaluated, while $\delta$ denotes a possible value of the observed treatment $D_t$.}
\begin{equation}\label{eq:Sklar}
F_{\widetilde{Y}_t(d),D_t}(y,\delta)
=
C_{\widetilde{Y}_t(d),D_t}\!\left(
F_{\widetilde{Y}_t(d)}(y),
F_{D_t}(\delta)
\right),
\qquad (y,\delta)\in\mathbb R^2,
\end{equation}
where $C_{\widetilde{Y}_t(d),D_t}:[0,1]^2\to[0,1]$ links the marginal distributions of two variables to their joint distribution.
Such a copula always exists, and is unique when $\widetilde{Y}_t(d)$ and $D_t$ are continuously distributed. The copula can also be viewed as the joint distribution of their ranks,
\[
\left(
F_{\widetilde{Y}_t(d)}(\widetilde{Y}_t(d)),
F_{D_t}(D_t)
\right).
\]
It is therefore a scale-free measure of dependence, invariant to strictly increasing transformations of either variable.\footnote{The copula of $(\widetilde{Y}_t(d), D_t)$ is the same as that of $(Y_t(d),D_t)$ since $g_t$ is strictly increasing in the outcome.}


\begin{example}[Copula examples]\label{eg:copula}
Fix $t$ and $d$, and let $C$ denote the copula of $(\widetilde Y_t(d),D_t)$.
\begin{enumerate}
\item[(i)] The independence copula is defined as 
\[
  C^{\perp}(u,v) \equiv uv.
\] 
If  $\widetilde{Y}_t(d)$ and $D_t$ are
independent, then $C=C^{\perp}$.

\item[(ii)] The Gaussian copula with dependence parameter $\rho\in(-1,1)$ is
    defined by
    \[
    C^{\mathrm{G}}(u,v;\rho)
    \equiv
    \Phi_{2,\rho}\left(
    \Phi^{-1}(u),
    \Phi^{-1}(v)
    \right),
    \]
    where $\Phi$ denotes the standard normal CDF and $\Phi_{2,\rho}$ denotes the bivariate standard normal CDF with correlation $\rho$.\footnote{The case where $\rho=0$ reduces to the independence copula. As $\rho\to \pm 1$, the Gaussian copula converges to the Fr\'echet--Hoeffding upper and lower bounds, respectively.} Let $U=F_{\widetilde Y_t(d)}(\widetilde Y_t(d))$ and $V=F_{D_t}(D_t)$. If $\bigl(\Phi^{-1}(U),\Phi^{-1}(V)\bigr)$ is bivariate normal with correlation $\rho\in(-1,1)$, then $ C = C^{\mathrm{G}}(\cdot,\cdot;\rho)$.

\end{enumerate}
\end{example}

Because the copula isolates the dependence between $\widetilde{Y}_t(d)$ and $D_t$ from their marginal distributions, we restrict the copula while leaving the marginals unrestricted.

\begin{assumption}[Time-invariant copula]\label{ass:copula_timeinvariant} 
For each $d \in\mathcal{D}$, the copula between $\widetilde{Y}_t(d)$ and $D_t$ is stable over time. That is,
\begin{equation*}
    C_{\widetilde{Y}_1(d),D_1}(u,v)=C_{\widetilde{Y}_2(d),D_2}(u,v)\equiv C_d(u,v), \quad  (u,v)\in [0,1]^2.
\end{equation*}

\end{assumption}

Assumption~\ref{ass:copula_timeinvariant} requires the dependence between $\widetilde{Y}_t(d)$ and $D_t$ to remain stable over time, as captured by the time-invariant copula $C_d$. In terms of ranks, this means that individuals at the same relative position in the treatment distribution have the same distribution of potential outcome ranks across periods. For example, if individuals with higher potential outcome ranks tend to have higher treatment ranks in the first period, this pattern of selection must remain unchanged in the second period. This assumption thus allows endogenous selection into treatment but rules out changes in the selection pattern over time. Unlike conditional stationarity, which restricts the distribution of potential outcomes given the full treatment path, copula stability restricts the relationship between potential outcomes and contemporaneous treatment.

This assumption is plausible in settings where an external shock, such as a policy change, shifts the marginal distributions without altering the underlying selection mechanism. For example, such stability may arise if selection is driven by time-invariant latent factors, such as unobserved individual ability, persistent firm productivity, or fixed geographic characteristics. Examples~\ref{eg:CRC}--\ref{eg:quantile} below illustrate models in which the assumption holds.


\begin{assumption}[One-Parameter Copula and Dependence Ordering]
\label{ass:copula_oneparameter}
For each $d\in\mathcal D$, 
\begin{enumerate}[label=(\roman*),leftmargin=*]
\item The copula $C_d$ belongs to a known one-parameter family,
\[
C_d(u,v)=C(u,v;\theta_d),
\qquad
\theta_d\in\Theta_d\subset\mathbb R.
\]
The copula is continuously differentiable in $v$, and its
conditional copula $C(u\mid v;\theta)
\equiv \frac{\partial}{\partial v}C(u,v;\theta)$
is continuous and strictly increasing in $u$ for all
$(v,\theta)\in(0,1)\times\Theta_d$.
\item  For any $\theta<\theta'$ in $\Theta_d$, the conditional copula $C(u\mid v;\theta')$ is strictly more stochastically increasing than $C(u\mid v;\theta)$ in the sense of Definition~\ref{def:dependence_ordering} below.
\end{enumerate}

\end{assumption}


Assumption~\ref{ass:copula_oneparameter} imposes additional structure on the copula. First, the copula belongs to a known one-parameter family, so the dependence at each $d$ is characterized by a scalar parameter $\theta_d$. Second, this dependence needs to satisfy a specific ordering as the parameter $\theta_d$ varies. Similar restrictions have been used by \citet{han2017identification} to identify structural parameters in triangular threshold-crossing models, and by \citet{pereda2023identification} to identify structural functions in a nonseparable triangular model with a binary endogenous treatment. Following \citet{han2017identification}, we introduce the following definition of dependence ordering.

\begin{definition}[Stochastically Increasing]\label{def:dependence_ordering}

For random variables $U$ and $V$, the conditional distribution $F_{U|V}$ is stochastically increasing if $\mathbb{P}(U>u\mid V=v)= 1- F_{U\mid V}(u\mid v)$ is increasing in $v$.\footnote{Stochastic decreasingness can be defined analogously, with higher values of $V$ associated with stochastically lower values of $U$.} Let $F_{U\mid V}$ and $\widetilde F_{U\mid V}$ be conditional distributions that are continuous and strictly increasing in $u$. We say that $\widetilde F_{U\mid V}$ is strictly more stochastically increasing than $F_{U\mid V}$ if $\psi(u,v)\equiv
\widetilde F^{-1}_{U\mid V}
\left(F_{U\mid V}(u\mid v)\mid v\right)$
is strictly increasing in $v$ for every $u$.
\end{definition}

To illustrate, consider the relationship between earnings $U$ and education $V$. \emph{Stochastic increasingness} means that individuals with higher education tend to have higher earnings.  \emph{More stochastic increasingness} compares this relationship across two distributions. For example, education and earnings may be weakly associated in one economy, represented by $F_{U\mid V}$, but more strongly positively associated in another, represented by $\widetilde F_{U\mid V}$. In this case, relative to the first economy, the conditional earnings distribution in the second economy shifts more toward higher earnings as education increases.\footnote{The ordering also allows for negative dependence. For example, a negative relationship between education and earnings may become weaker.}

In our setting, let
$
U = F_{\widetilde Y_t(d)}(\widetilde Y_t(d)),\ V = F_{D_t}(D_t)
$
denote the ranks of the potential outcome and treatment,
respectively. The conditional copula
$
C(u\mid v;\theta)
=
\mathbb P_\theta(U\le u\mid V=v)
$
describes the distribution of outcome ranks conditional on treatment ranks. Assumption~\ref{ass:copula_oneparameter}(ii) requires
this dependence to become more stochastically increasing
as $\theta$ increases. Specifically, for any
$\theta<\theta'$ and a fixed outcome rank $u$, let
$\widetilde u(v)$ satisfy
\[
C(\widetilde u(v)\mid v;\theta')
=
C(u\mid v;\theta).
\]
Thus, $\widetilde u(v)$ is the outcome rank under
$\theta'$ that yields the same conditional probability as rank $u$ under $\theta$. The assumption requires this matching rank to be strictly increasing in the treatment rank $v$. Many common copula families satisfy Assumption~\ref{ass:copula_oneparameter}, including the Gaussian, Clayton, and Gumbel families.

The key implication is that a change in the dependence parameter $\theta$ cannot be offset by the same adjustment in the outcome rank at different treatment ranks. As shown in the next section, this restriction allows us to separately identify the counterfactual outcome distribution and the dependence parameter using variation in treatment ranks across periods.

With a continuously distributed treatment, there may be no units whose treatment remains unchanged across periods, which we refer to as exact stayers. We therefore rely on units with arbitrarily small treatment changes to identify the time effects, in the spirit of \citet{graham2012identification} and \citet{de2024difference}. Let $\Delta D \equiv D_2-D_1$ denote the change in treatment between two periods. We impose the following assumption.

\begin{assumption}[Stayers or Quasi-stayers] \label{ass:quasi_stayer} 
For every $\epsilon>0$, $\mathbb{P}(|\Delta D|<\epsilon)>0$.
\end{assumption}

\begin{assumption}[Common Support]\label{ass:commonsupport}
For each $t$, $\supp(Y_t\mid \mathbf D=\mathbf d)=\supp(Y_t)\equiv \calY_t$ for all $\mathbf d\in\supp(D_1,D_2)$.
    
\end{assumption}

Assumption~\ref{ass:quasi_stayer} covers two cases. If
$\mathbb{P}(\Delta D=0)>0$, there is a positive mass of exact stayers, which
will serve as the control group for identifying the common time trend. If $\mathbb{P}(\Delta D=0)=0$, then the assumption requires $0$ to lie in the support of $\Delta D$. Hence, there are units whose treatment changes are arbitrarily close to zero. We refer to these units as \emph{quasi-stayers} and use them as the control group. Assumption~\ref{ass:commonsupport} requires the conditional support of $Y_t$ to be the same across treatment paths. It ensures that the time trend identified from the control group applies to the full support of observed outcomes.\footnote{Assumption~\ref{ass:commonsupport} is imposed for convenience. For identification of the time trend, it suffices that $\supp(Y_t\mid \Delta D\neq 0)\subseteq\supp(Y_t\mid\Delta D=0)$ for $t=1,2$.}

\begin{assumption}[Regularity Conditions]\label{ass:regularity} For each $t$, the following hold:
\begin{enumerate}[label=(\roman*),leftmargin=*]
\item $D_t$ admits a density $f_{D_t}$ that is strictly positive on $\interior(\calD_t)$. 
\item There exist versions of the conditional distributions $F_{Y_t \mid D_t}$, $F_{Y_t \mid \mathbf{D}}$, and $F_{Y_t \mid \Delta D}$ such that the maps $d\mapsto F_{Y_t \mid D_t}(y\mid d)$,  $\mathbf{d} \mapsto F_{Y_t \mid \mathbf{D}}(y \mid \mathbf{d})$, and $\delta \mapsto F_{Y_t \mid \Delta D}(y \mid \delta)$ are continuous for every $y$.
\item $F_{Y_t \mid \Delta D}(\cdot \mid 0)$ is continuous and strictly increasing on $\supp(Y_t \mid \Delta D = 0)$.
\end{enumerate}
\end{assumption}
Assumption \ref{ass:regularity}(i) requires the treatment to be absolutely continuous. Assumption \ref{ass:regularity}(ii) ensures that the conditional distribution functions are well defined at measure-zero conditioning events through their corresponding limits, for example, $F_{Y_t\mid \Delta D}(y\mid 0) \equiv  \lim_{\delta\to 0} F_{Y_t\mid \Delta D}(y\mid \delta)$. Assumption \ref{ass:regularity}(iii) guarantees the invertibility of $F_{Y_t\mid \Delta D}(\cdot\mid 0)$, a property used in identifying the time trend below.

\begin{example}[Linear correlated random coefficient model]\label{eg:CRC}
Consider the model for $t\in\{1,2\}$, where the potential outcome and treatment are generated by
\begin{align*}
Y_{it}(d)&=\delta_{t}+\alpha_i +\beta_i d+\varepsilon_{it},\label{eq:LRCM-Y}\\
D_{it}&=\eta_{t}+\gamma_{i}+\nu_{it},
\end{align*}
where $\delta_{t}$ and $\eta_{t}$ are deterministic time effects, and $(\alpha_{i},\beta_{i},\gamma_i)$ capture time-invariant unobserved heterogeneity. The random coefficient $\beta_i$ allows the treatment effect to vary across individuals, and $\gamma_i$ can be arbitrarily correlated with $(\alpha_i,\beta_i)$, generating endogenous selection. Let $A_i=(\alpha_i,\beta_i,\gamma_i)$, and suppose $\varepsilon_{i1}\mid A_i,\mathbf{D}_i \overset{\mathcal{L}}{=} \varepsilon_{i2}\mid A_i,\mathbf{D}_i$, and $(\varepsilon_{i1},\nu_{i1})\mid A_i \overset{\mathcal{L}}{=} (\varepsilon_{i2},\nu_{i2})\mid A_i $.  

In this model, Assumption \ref{ass:commontrend} holds with $g_{t}(y) = \delta_{t} + y$ and $\widetilde{Y}_{it}(d) = \alpha_{i} + \beta_i d + \varepsilon_{it}$. Assumption~\ref{ass:stationary} follows from the conditional stationarity of $\varepsilon_{it}$ given $(A_i,\mathbf D_i)$. Likewise, the time-invariance of $A_i$ and the conditional stationarity of $(\varepsilon_{it},\nu_{it})$ given $A_i$ imply Assumption~\ref{ass:copula_timeinvariant}. Assumption~\ref{ass:copula_oneparameter} holds when the copula between $\alpha_i+\beta_i d+\varepsilon_{it}$ and $\gamma_i+\nu_{it}$ belongs to a one-parameter family, such as Gaussian, Clayton, or Gumbel. Under suitable support and regularity conditions,\footnote{For example, suppose $(\nu_{i1},\nu_{i2})$ admits a continuous joint density that is strictly positive on $\mathbb{R}^2$ and satisfies a suitable integrable domination condition, and $\varepsilon_{it}$ admits a density that is strictly positive on $\mathbb{R}$.} Assumptions~\ref{ass:quasi_stayer}--\ref{ass:regularity} are satisfied.

\end{example}



\begin{example}[Structural quantile model]\label{eg:quantile}
Consider the model for $t\in\{1,2\}$,
\begin{align*}
Y_{it}(d) &= g_t\bigl(  q(d,U_{it} )  \bigr), \\
D_{it} &= h_t(V_{it}),
\end{align*}
where $U_{it} \sim \mathcal{U}(0,1)$ and $V_{it} \sim \mathcal{U}(0,1)$ are latent ranks.\footnote{More generally, the latent rank may depend on the treatment level, in which case we can write $U_{it}(d)$. We suppress the dependence on $d$ for notational simplicity.} For each $d$, the mappings $u\mapsto q(d,u)$, $y \mapsto g_t(y)$, and $v\mapsto h_t(v)$ are strictly increasing. Suppose that $U_{i1}\mid(V_{i1},V_{i2})
\overset{\mathcal L}{=}
U_{i2}\mid(V_{i1},V_{i2})$, and 
$(U_{i1},V_{i1})
\overset{\mathcal L}{=}
(U_{i2},V_{i2}).$

In this model, Assumption~\ref{ass:commontrend} holds with $\widetilde Y_{it}(d)=q(d,U_{it})$. The first stability condition implies Assumption~\ref{ass:stationary}, since conditioning on $\mathbf D_i$ is equivalent to conditioning on $(V_{i1},V_{i2})$. The second implies Assumption~\ref{ass:copula_timeinvariant} since strictly increasing transformations preserve copulas. Moreover, Assumption~\ref{ass:copula_oneparameter} holds if the copula between $U_{it}$ and $V_{it}$ belongs to a one-parameter family satisfying the dependence-ordering condition. Under suitable support and regularity conditions, Assumptions~\ref{ass:quasi_stayer}--%
\ref{ass:regularity} also hold.

\end{example}

\section{Identification\label{sec:Identification}}
We establish identification in two steps. First, we recover the common time trend from stayers, or locally from quasi-stayers. We then use the detrended outcome distributions together with the dependence restrictions to identify the counterfactual outcome distributions.

\subsection{Identification of the Time Trend}\label{subsec:Timetrend}

Under Assumption~\ref{ass:commontrend}, $g_2$ is normalized to the identity map, so that
\begin{equation}\label{eq:normalization}
Y_{1}(d)=g_{1}\bigl(\widetilde{Y}_{1}(d)\bigr), \qquad Y_{2}(d)=\widetilde{Y}_{2}(d).
\end{equation}
Identifying the time trend thus reduces to recovering the unknown function $g_1$.

For a generic treatment path $\mathbf{D} = (d_1, d_2)$, the conditional outcome distributions are given by
\begin{align*}
 F_{Y_1 \mid \mathbf{D}}(y \mid d_1, d_2) &= \mathbb{P}\left(g_1(\widetilde{Y}_1(d_1)) \le y \mid D_1=d_1, D_2=d_2\right), \\
 F_{Y_2 \mid \mathbf{D}}(y \mid d_1, d_2) &= \mathbb{P}\left(\widetilde{Y}_2(d_2) \le y \mid D_1=d_1, D_2=d_2\right).
\end{align*}
When $d_1 \neq d_2$, comparing $Y_1$ and $Y_2$ confounds the time transformation $g_1$ with the causal effect of changing treatment.

To isolate $g_1$, we restrict attention to paths with no treatment change. For $d_1=d_2=d$, under Assumptions \ref{ass:commontrend}--\ref{ass:stationary} and \ref{ass:commonsupport}--\ref{ass:regularity},
\begin{align*}
   F_{Y_2\mid \mathbf{D}}(y\mid d,d)&=\mathbb{P}\bigl(\widetilde{Y}_{2}(d)\leq y\mid D_1=d,D_2=d\bigr)\\
	&=\mathbb{P}\bigl(\widetilde{Y}_{1}(d)\leq y\mid D_1=d,D_2=d\bigr) \\
	&=\mathbb{P}\left(g_{1}( \widetilde{Y}_{1}(d) )\leq g_{1}(y)\mid D_1=d,D_2=d\right)\\
	&=F_{Y_{1}\mid \mathbf{D}}\big(g_{1}(y)\mid d,d\big),
\end{align*}
where the first equality holds by consistency and normalization, the second follows from conditional stationarity, the third uses the strict monotonicity of $g_1$, and the last equality follows from the model and consistency.

Since $g_1$ is common across all $d$, integrating both sides with respect to $F_{D_1\mid\Delta D}(\cdot\mid 0)$ yields
\[ F_{Y_2\mid \Delta D}\big(y\mid 0\big)= F_{Y_1\mid \Delta D}\big(g_1(y)\mid 0\big),
\]
where $\Delta D\equiv D_{2}-D_{1}$. Since \(F_{Y_1\mid \Delta D}(\cdot\mid 0)\) is continuous and strictly increasing on its support, $g_1$ is recovered by the quantile-quantile map:
\begin{equation}\label{eq:timetrend}
    g_{1}(y)=F_{Y_{1}\mid\Delta D}^{-1}\left(F_{Y_{2}\mid\Delta D}(y\mid0)\mid0\right), \quad \text{for } y\in \calY_2.
\end{equation}

Intuitively, among stayers or quasi-stayers, changes in the outcome distribution reflect only the common time effect, since treatment remains unchanged or changes negligibly. We can therefore recover $g_1$ by matching the same percentiles of the outcome distributions across periods, as in \citet{athey2006identification}.  When exact stayers have probability zero, the conditional distributions at $\Delta D=0$ are defined via regular conditional distributions and are identified from quasi-stayers with $\Delta D$ close to zero. Having identified $g_{1}$, we recover the observed detrended outcomes by 
\[\widetilde Y_1=g_1^{-1}(Y_1),
\qquad
\widetilde Y_2=Y_2,\]
and define the corresponding detrended potential outcomes as
\[\widetilde Y_1(d)=g_1^{-1}(Y_1(d)),
\qquad
\widetilde Y_2(d)=Y_2(d).\]


\begin{remark}[Testable implication]
Suppose there exist $d\neq d'$ such that $(d,d)$ and $(d',d')$ belong to the support of $(D_1,D_2)$. Under Assumptions~\ref{ass:commontrend},
\ref{ass:stationary}, and \ref{ass:regularity}, the quantile--quantile map must coincide across these treatment levels. That is, for any $y\in\supp(Y_2)$,
\begin{equation}\label{eq:trendtest}
F_{Y_{1}\mid \mathbf{D}}^{-1}
\left(
F_{Y_{2}\mid \mathbf{D}}(y\mid d,d)
\mid d,d
\right)
=
F_{Y_{1}\mid \mathbf{D}}^{-1}
\left(
F_{Y_{2}\mid \mathbf{D}}(y\mid d',d')
\mid d',d'
\right).
\end{equation}
Thus, the common time trend assumption imposes an overidentifying restriction. If \eqref{eq:trendtest} is rejected, a natural relaxation is to allow the time trend to depend on the treatment level. For example, one may consider
\begin{equation}
Y_{it}(d)=g_t\bigl(d,\widetilde Y_{it}(d)\bigr),
\end{equation}
where \(y\mapsto g_t(d,y)\) is strictly increasing for each \(d\), with normalization \(g_2(d,y)=y\). Identifying the dose-specific trend $g_t(d,\cdot)$ requires a stronger support condition $(d,d)\in\supp(D_1,D_2)$ for the doses $d$ of interest, under which
\begin{equation}
g_1(d,y)=F_{Y_{1}\mid \mathbf{D}}^{-1}\left(F_{Y_{2}\mid \mathbf{D}}(y\mid d,d)\mid d,d\right),
\qquad y\in\calY_2.
\end{equation}

\end{remark}


\subsection{Identification of the Counterfactual Distribution }\label{subsec:counterfactual}

We now turn to identifying the distribution of potential outcomes.
Consider the conditional distribution of $\widetilde{Y}_t$ given the treatment path $\mathbf{D}=(d_1,d_2)$. Assumption \ref{ass:stationary} implies that  
\begin{align*}
    F_{\widetilde{Y}_1 \mid \mathbf{D}}(y\mid d_1,d_2) & = F_{\widetilde{Y}_2(d_1) \mid \mathbf{D}}(y\mid d_1,d_2),\\
    F_{\widetilde{Y}_2 \mid \mathbf{D}}(y\mid d_1,d_2) & = F_{\widetilde{Y}_2(d_2) \mid \mathbf{D}}(y\mid d_1,d_2).
\end{align*}
Hence, for units with treatment path $(d_1,d_2)$, the conditional distributions of $\widetilde{Y}_2(d_1)$ and $\widetilde{Y}_2(d_2)$ are identified. This identifies, for example, the path-specific average treatment effect in period 2: 
\[ATE_2(d_1,d_2\mid d_1,d_2)\equiv\mathbb{E}[Y_2(d_2)-Y_2(d_1)\mid D_1=d_1,D_2=d_2],\]
as well as the corresponding quantile treatment effect
\[QTE_2(\tau, d_1,d_2\mid d_1,d_2) \equiv F^{-1}_{Y_2(d_2)\mid \mathbf{D}}(\tau\mid d_1,d_2)-F^{-1}_{Y_2(d_1)\mid \mathbf{D}}(\tau\mid d_1,d_2).\]
An analogous argument identifies the corresponding effects in period 1 after applying the time transformation. However, the potential outcome distribution at other treatment levels $d\not\in\{d_1,d_2\}$ is not identified, since neither period reveals outcomes under these levels. Therefore, conditional stationarity alone does not identify the full structural functions $ASF_t(d)=\mathbb{E}[Y_t(d)]$ and $ QSF_t(\tau,d)=F^{-1}_{Y_t(d)}(\tau).$

Assumption~\ref{ass:copula_timeinvariant} links the endogenous selection structure across periods by requiring the dependence between the potential outcome and the contemporaneous treatment to be time-invariant. Specifically, for each $d$,
\[C_{\widetilde{Y}_1(d),D_1}
=
C_{\widetilde{Y}_2(d),D_2}
\equiv C_d.\]
In addition, Assumption~\ref{ass:stationary} implies that the marginal distribution of the detrended potential outcome is also time-invariant,
\[
F_{\widetilde{Y}_1(d)}
=
F_{\widetilde{Y}_2(d)}
\equiv F_{\widetilde{Y}(d)}.
\]
Together, these time-invariance restrictions yield the following representation of the outcome distribution conditional on contemporaneous treatment.

\begin{lemma}\label{lem:conditionalCDF_copula}
Suppose Assumptions~\ref{ass:commontrend}--\ref{ass:copula_timeinvariant} and \ref{ass:regularity}(i) hold. Then, for each $t\in \{1,2\}$ and $d\in\interior(\calD_t)$,
\begin{equation}\label{eq:representation}
F_{\widetilde{Y}_t\mid D_t}(y\mid d)
=\partial_2 C_d\bigl(F_{\widetilde{Y}(d)}(y),\,F_{D_t}(d)\bigr),
\end{equation}
where $\partial_2 C_d(u,v)\equiv \partial C_d(u,v)/\partial v$ denotes the partial derivative of the copula with respect to its second argument.
\end{lemma}

Lemma~\ref{lem:conditionalCDF_copula} links the observed conditional distribution of the detrended outcome to two unknown objects: the counterfactual distribution $F_{\widetilde Y(d)}$ and the copula $C_d$. Without further structure, these objects cannot be separately recovered. We therefore impose the one-parameter restriction in Assumption~\ref{ass:copula_oneparameter}(i). Then, for each fixed $(y,d)$,
\begin{align}
    F_{\widetilde{Y}_1\mid D_1}(y\mid d) &= \partial_2 C\bigl(F_{\widetilde{Y}(d)}(y),F_{D_1}(d);\theta_d \bigr), \label{eq:sys1} \\
    F_{\widetilde{Y}_2\mid D_2}(y\mid d) &= \partial_2 C\bigl(F_{\widetilde{Y}(d)}(y),F_{D_2}(d); \theta_d \bigr). \label{eq:sys2} 
\end{align}
Equations~\eqref{eq:sys1}--\eqref{eq:sys2} give two equations in two unknowns $F_{\widetilde{Y}(d)}(y)$ and $\theta_d$. When $F_{D_1}(d)\neq F_{D_2}(d)$, Assumption~\ref{ass:copula_oneparameter}(ii) ensures that this nonlinear system has a unique solution. Intuitively, when $\theta_d$ changes, the adjustment in the counterfactual outcome rank $F_{\widetilde Y(d)}(y)$ to keep the observed conditional distribution fixed varies strictly with treatment rank $F_{D_t}(d)$. Therefore, at two different treatment ranks, the same change in the counterfactual outcome rank cannot offset a change in $\theta_d$ in both equations.


Define the identified treatment region as
\[
\mathcal D^{\mathrm{id}}
\equiv
\left\{
d\in
\operatorname{int}(\mathcal D_1)
\cap
\operatorname{int}(\mathcal D_2):
F_{D_1}(d)\neq F_{D_2}(d)
\right\}.
\]

\begin{proposition}[Identification under one-parameter copula]\label{prop:globalID}
Suppose Assumptions~\ref{ass:commontrend}--\ref{ass:regularity} hold. Then, for each $t \in \{1,2\}$ and $d \in \mathcal{D}^{\mathrm{id}}$, the function $y\mapsto F_{Y_t(d)}(y)$ is point-identified on $(\inf \mathcal{Y}_t,\sup \mathcal{Y}_t)$.
\end{proposition}

Proposition~\ref{prop:globalID} shows that the counterfactual distribution is identified at any dose that lies in the common interior support and has different ranks in two periods, $F_{D_1}(d)\neq F_{D_2}(d)$. Under copula stability, the two periods provide information about the same selection relationship at different treatment ranks. Together with the one-parameter copula and dependence ordering, this rank variation ensures that equations~\eqref{eq:sys1}--\eqref{eq:sys2} have a unique solution, allowing us to separately identify $F_{\widetilde Y(d)}(y)$ and the dependence parameter $\theta_d$.

The identified objects also allow us to recover counterfactual distributions conditional on observed treatment. In particular, for a target dose $d\in\mathcal D^{\mathrm{id}}$ and any
$\delta\in\operatorname{int}(\mathcal D_t)$,
\[
F_{\widetilde Y_t(d)\mid D_t}(y\mid\delta)
=
\partial_2 C\!\left(
F_{\widetilde Y_t(d)}(y),F_{D_t}(\delta);\theta_d
\right).
\]
Thus, we can identify the counterfactual distribution under dose $d$ for units receiving treatment $\delta$ in period $t$. Additionally, conditional stationarity implies that $Y_2(d)$ and $\widetilde Y_1(d)$ have the same distribution conditional on $D_1=\delta$, so
\[
F_{Y_2(d)\mid D_1}(y\mid\delta)
=
\partial_2 C\!\left(
F_{Y_2(d)}(y),F_{D_1}(\delta);\theta_d
\right).
\]
This gives the period-2 counterfactual distribution for units with period-1 treatment $\delta$.  This can be useful when the policy question concerns how subpopulations defined by past treatment would respond to alternative treatment levels.

Proposition~\ref{prop:globalID} applies to a broad class of one-parameter copulas. For tractability, we use the Gaussian copula as our main parametric benchmark.\footnote{ See definition in Example~\ref{eg:copula}.} The next corollary shows that it satisfies Assumption~\ref{ass:copula_oneparameter} and yields a convenient closed-form expression for the counterfactual distribution. For other admissible copulas, see Appendix~\ref{appsubsec:othercopulas}.

\begin{corollary}[Identification under Gaussian copula] \label{cor:Gaussian}
Suppose Assumptions~\ref{ass:commontrend}--\ref{ass:regularity} hold and the copula of $(\widetilde{Y}_t(d),D_t)$ is Gaussian with correlation $\rho_d\in(-1,1)$ for $t\in\{1,2\}$ and $d\in\mathcal D^{\mathrm{id}}$. Then, for any $d\in \mathcal{D}^{\mathrm{id}}$ and $y\in (\inf\mathcal{\widetilde{Y}}_t,\sup \mathcal{\widetilde{Y}}_t)$,\footnote{We write $\mathcal{\widetilde{Y}}_t=\supp(\widetilde{Y}_t)$.} $F_{\widetilde{Y}(d)}(y)$ is point-identified by 
\begin{align}
    F_{\widetilde{Y}(d)}(y)=\Phi\Big(\frac{a_{d,y}}{\sqrt{1+b_{d}^2}}\Big),
\end{align} 
where
    \begin{align}
    a_{d,y} & = \frac{\Phi^{-1}\bigl(F_{\widetilde{Y}_{1}\mid D_{1}}(y\mid d)\bigr)   \Phi^{-1}\bigl(F_{D_{2}}(d)\bigr) - \Phi^{-1}\bigl(F_{\widetilde{Y}_{2}\mid D_{2}}(y\mid d)\bigr) 
    \Phi^{-1}\bigl(F_{D_{1}}(d)\bigr)}{\Phi^{-1}\bigl(F_{D_{2}}(d)\bigr) - \Phi^{-1}\bigl(F_{D_{1}}(d)\bigr)} \label{eq:a_dy}\\
    b_d & = \frac{\Phi^{-1}\bigl(F_{\widetilde{Y}_{2}\mid D_{2}}(y\mid d)\bigr) -\Phi^{-1}\bigl(F_{\widetilde{Y}_{1}\mid D_{1}}(y\mid d)\bigr) }{\Phi^{-1}\bigl(F_{D_{2}}(d)\bigr) - \Phi^{-1}\bigl(F_{D_{1}}(d)\bigr)}\label{eq:b_d}
\end{align}
Thus, counterfactual distributions are identified by 
\[ F_{Y_2(d)}(y) =  F_{\widetilde{Y}(d)}(y), \qquad
    F_{Y_1(d)}(y) =  F_{\widetilde{Y}(d)}\big(g^{-1}_1(y)\big)\]
\end{corollary}

The corollary shows that the Gaussian copula yields a closed-form solution. Specifically, equations \eqref{eq:sys1}--\eqref{eq:sys2} take the following probit index form:
\begin{align} 
F_{\widetilde{Y}_{1}\mid D_{1}}(y\mid d) &=\Phi\left(a_{d,y}+b_{d}\,\Phi^{-1}\!\left(F_{D_{1}}(d)\right)\right),  \label{eq:textsys1} \\
F_{\widetilde{Y}_{2}\mid D_{2}}(y\mid d)
&=\Phi\left(a_{d,y}+b_{d}\, \Phi^{-1}\!\left(F_{D_{2}}(d)\right)\right),  \label{eq:textsys2} 
\end{align}
where
\[a_{d,y}\equiv\frac{\Phi^{-1}\!\left(F_{\widetilde{Y}(d)}(y)\right)}{\sqrt{1-\rho_{d}^{2}}},\qquad b_{d}\equiv-\frac{\rho_{d}}{\sqrt{1-\rho_{d}^{2}}}.\]
Thus, $F_{\widetilde{Y}(d)}(y)$ and $\rho_d$ can be obtained in closed form by inverting this system. Beyond analytical tractability, the Gaussian copula is a natural benchmark because its parameter $\rho_d \in (-1,1)$ has a direct interpretation as the correlation between the latent variables. This gives an intuitive measure of endogenous selection, ranging from independence ($\rho_d=0$) to extreme dependence captured by the Fréchet-Hoeffding bounds ($\rho_d \to \pm 1$).

\begin{figure}[htbp]
    \centering
    \begin{subfigure}[t]{0.32\textwidth}
        \centering
        \includegraphics[width=\linewidth]{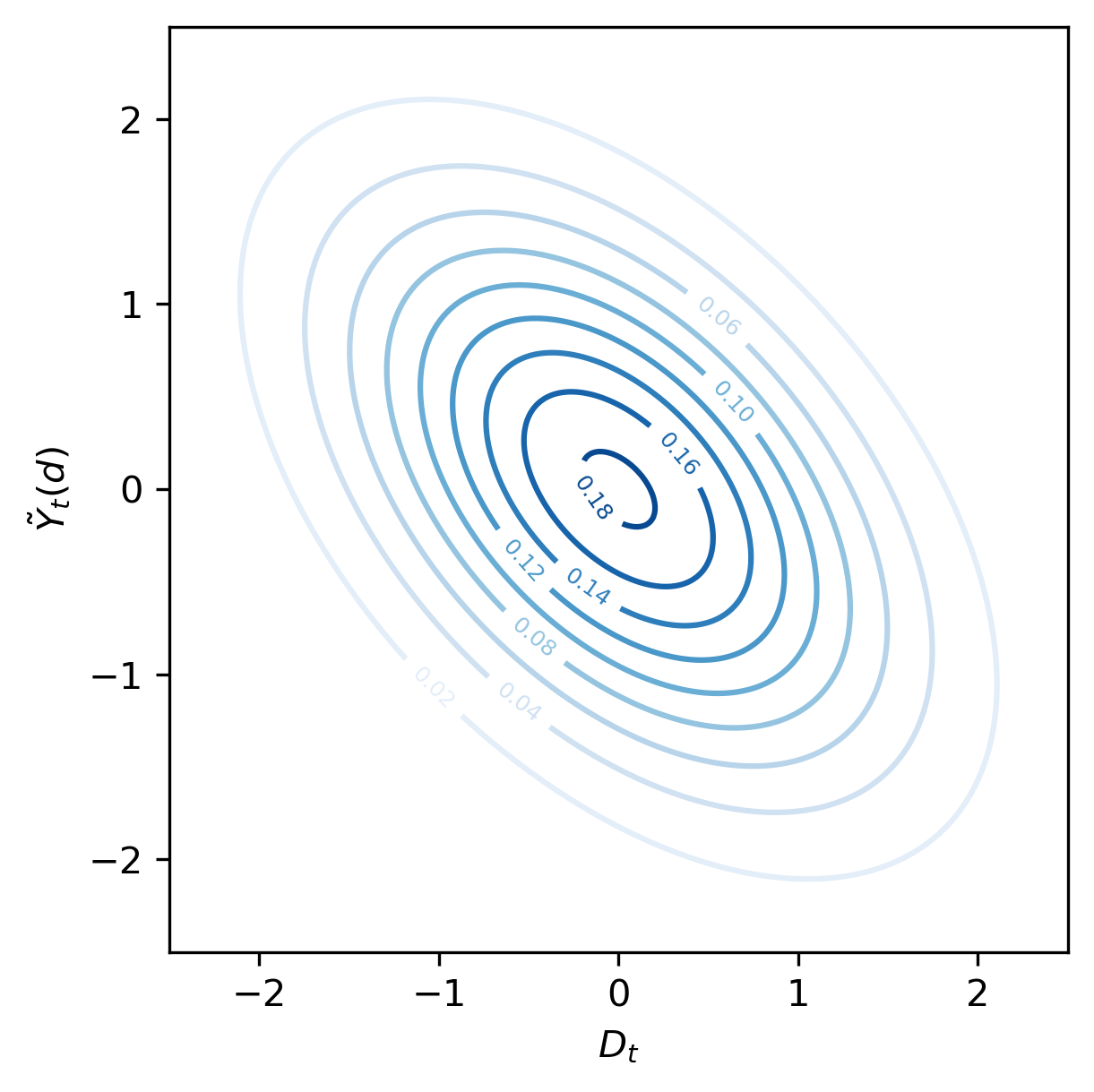}
        \caption{Normal marginals}
        \label{fig:cop1}
    \end{subfigure}
    \hfill
    \begin{subfigure}[t]{0.32\textwidth}
        \centering
        \includegraphics[width=\linewidth]{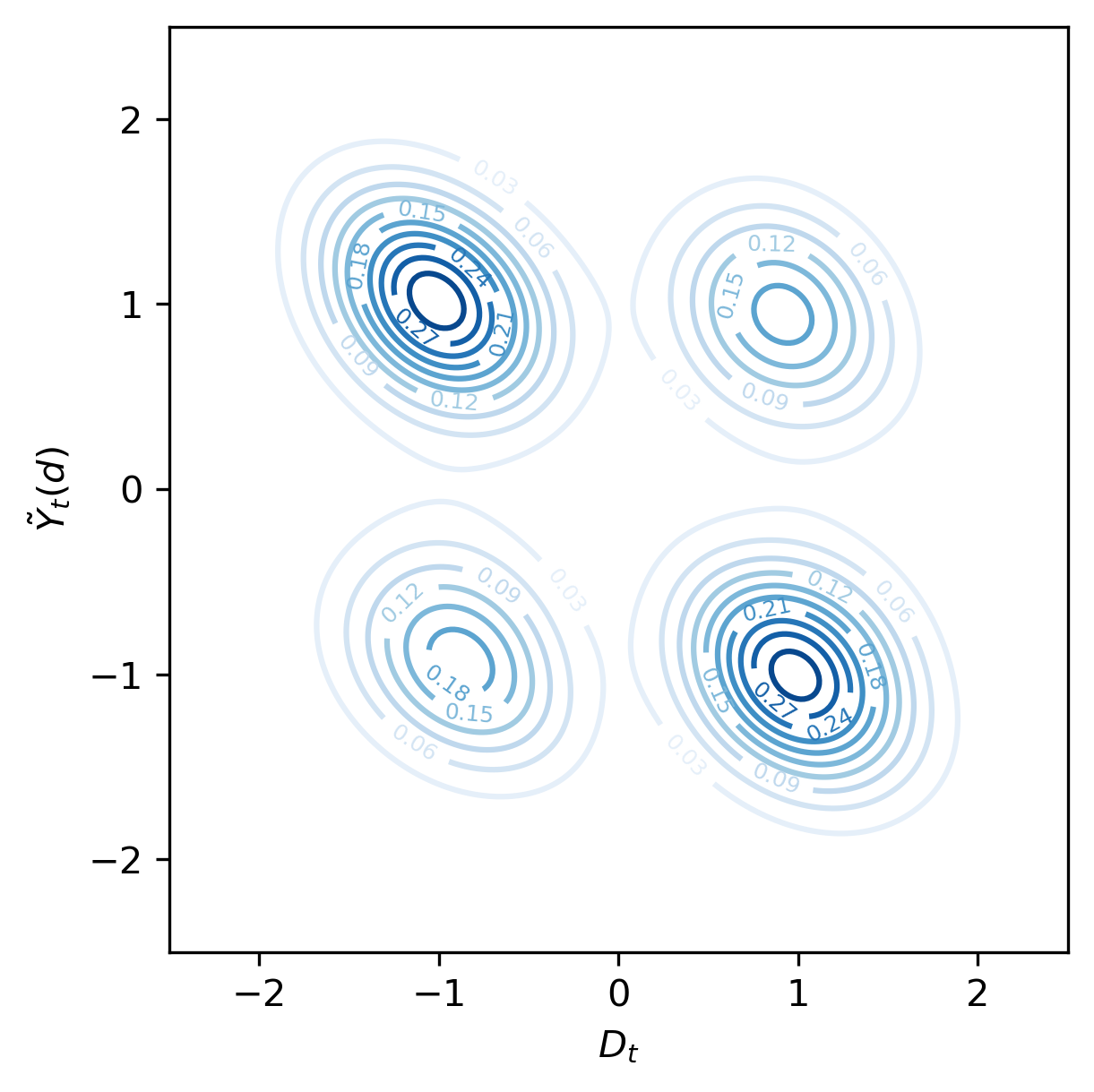}
        \caption{Bimodal marginals}
        \label{fig:cop2}
    \end{subfigure}
    \hfill
    \begin{subfigure}[t]{0.32\textwidth}
        \centering
        \includegraphics[width=\linewidth]{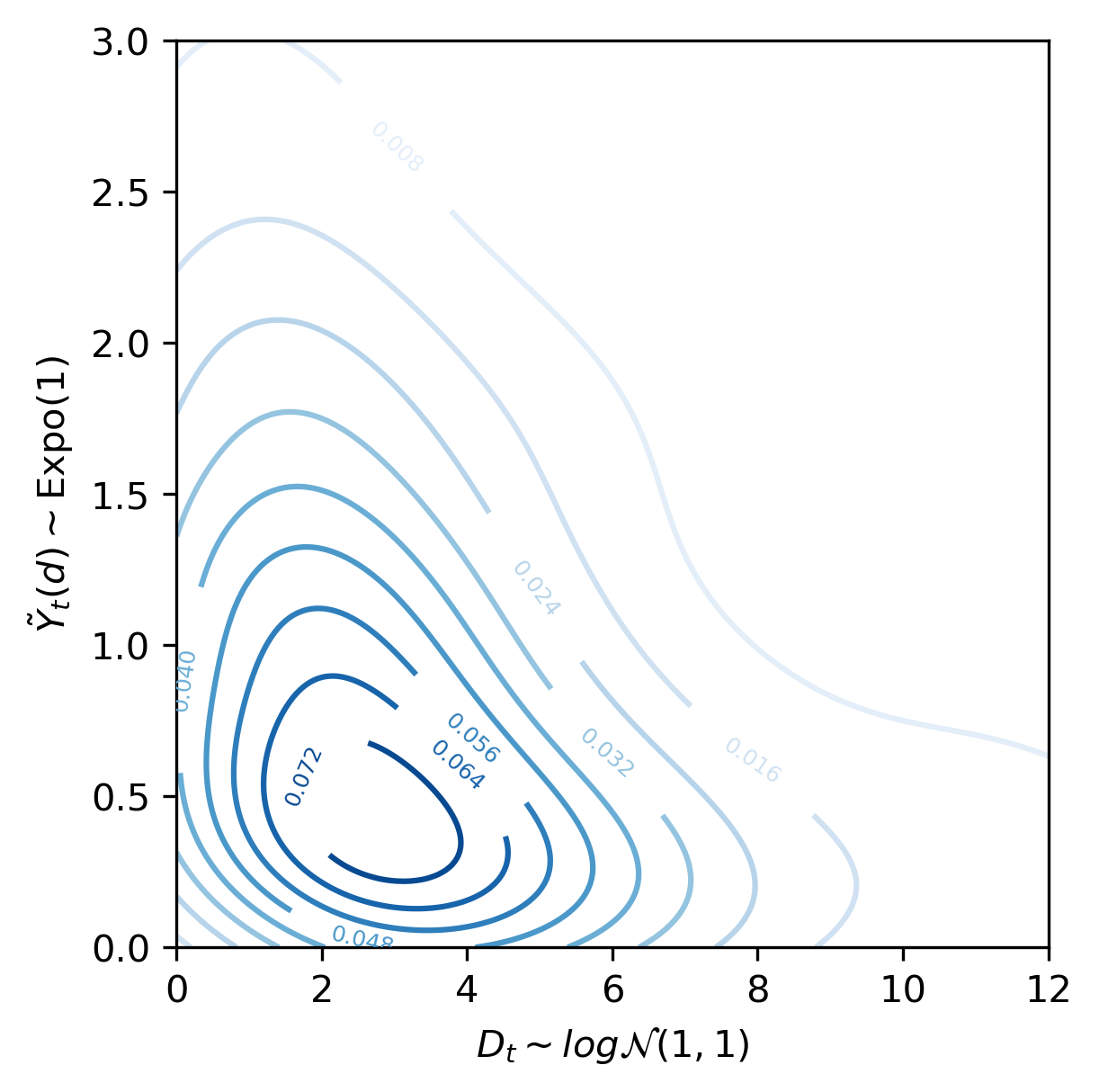}
        \caption{Skewed marginals}
        \label{fig:cop3}
    \end{subfigure}

    \caption{Contour plots of the joint density of $\widetilde{Y}_t(d)$ and $D_t$.}
    \label{fig:gaussiancopula}
    \vspace{0.6em}

    \begin{minipage}{0.95\textwidth}
        \footnotesize
        \textit{Notes:} The panels illustrate joint density contours of $\widetilde{Y}_t(d)$ and $D_t$ under a Gaussian copula with correlation $\rho=-0.5$, with marginal distributions varying across panels. Panel~(a): both marginals are standard normal. Panel~(b): both marginals follow the bimodal mixture $\tfrac{1}{2}\mathcal{N}(-1,0.3^2) + \tfrac{1}{2}\mathcal{N}(1,0.3^2)$. Panel~(c): $\widetilde{Y}_t(d)\sim\mathrm{Exp}(1)$ and $D_t\sim\log\mathcal{N}(1,1)$.
    \end{minipage}
\end{figure}

Importantly, our parametric restriction is imposed only on the copula, leaving the marginal distributions of the potential outcome and treatment fully nonparametric. Figure~\ref{fig:gaussiancopula} illustrates several examples of these dependence patterns.

\begin{remark}[Testable implication] A key implication of the Gaussian copula assumption is that, given a treatment level $d$, the dependence parameter $\rho_d$ is constant across all outcome thresholds $y$ by definition. Therefore, the values of $\rho_d$ obtained from different values of $y$ should coincide, which provides a testable overidentifying restriction for the model. In Section~\ref{subsec:LGR}, we relax this restriction by allowing the dependence parameter to flexibly vary with $y$, motivated by a local Gaussian representation.  Alternatively, if this overidentifying restriction is rejected, one can also adopt other parametric copulas; see Appendix~\ref{appsubsec:othercopulas}.
\end{remark}

\subsection{Local Gaussian Restriction}\label{subsec:LGR}

While the global Gaussian copula provides a convenient benchmark, it imposes a symmetric dependence structure across the distribution and rules out tail dependence. If the overidentifying restriction discussed above is rejected, a more flexible dependence structure is needed. We therefore relax the global Gaussian specification while preserving point identification. To do so, we use a local Gaussian representation, which characterizes dependence at each point $(y,\delta)$ by a local correlation parameter.

\begin{lemma}[Local Gaussian representation] \label{lem:LGR}
Fix $t\in\{1,2\}$ and a target dose $d\in\mathcal{D}$. For any $(y,\delta)$ such that $0<F_{\widetilde{Y}_t(d)}(y)<1$ and $0<F_{D_t}(\delta)<1$, there exists a unique local correlation parameter $\rho_{\widetilde{Y}_{t}(d),D_{t}}(y,\delta) \in[-1,1]$ such that
        \[F_{\widetilde{Y}_{t}(d),D_{t}}(y,\delta)=\Phi_2\Big( 
        \ \Phi^{-1}\left(F_{\widetilde{Y}_{t}(d)}(y) \right),\hspace{0.05cm} \Phi^{-1}\big( F_{D_t}(\delta)\big) \hspace{0.05cm} ; \hspace{0.1cm} \rho_{\widetilde{Y}_{t}(d),D_{t}}(y,\delta) \Big),\] where $\Phi_2(\cdot,\cdot;\rho)$ is the standard bivariate normal CDF with parameter \(\rho\).
\end{lemma}

Lemma~\ref{lem:LGR} provides a pointwise reparametrization of an arbitrary bivariate distribution; see \citet{anjos2005representation} and \citet{chernozhukov2024estimating,chernozhukov2025distribution}. It does not require either the marginal or joint distribution to be Gaussian. Instead, $\rho_{\widetilde Y_t(d),D_t}(y,\delta)$ summarizes the dependence at the particular point $(y,\delta)$. A Gaussian copula is the special case in which the local correlation parameter is constant over $(y,\delta)$.

\begin{assumption}[Local Gaussian restrictions] \label{ass:LGR}
For every target dose $d$ and $y$,
\begin{enumerate}[label=(\roman*),leftmargin=*]
  \item Local time invariance: $\rho_{\widetilde{Y}_t(d),D_t}(y,\delta)$ is the same across periods at $\delta=d$. That is,
  \[
    \rho_{\widetilde Y_1(d),D_1}(y,d)
    =\rho_{\widetilde Y_2(d),D_2}(y,d)\in(-1,1),
  \]
  \item Local flatness: for each $t$, the map
  $\delta\mapsto\rho_{\widetilde Y_t(d),D_t}(y,\delta)$ is differentiable at
  $\delta=d$ with
  \[
    \frac{\partial}{\partial\delta}
      \rho_{\widetilde Y_t(d),D_t}(y,\delta)\Big|_{\delta=d}=0.
  \]
\end{enumerate}

\end{assumption}

\begin{figure}[htbp]
    \centering

    \begin{subfigure}[t]{0.36\textwidth}
        \centering
        \includegraphics[width=\linewidth]{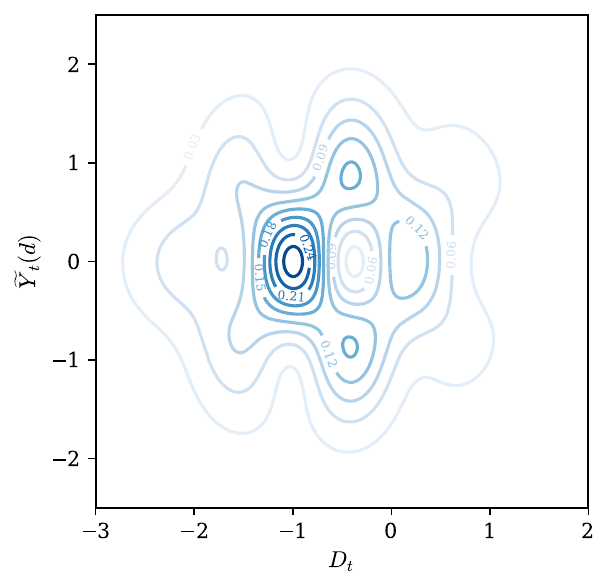}
        \caption{Joint density of $\widetilde{Y}_t(d)$ and $D_t$}
    \end{subfigure}
    \hspace{0.08\textwidth}
    \begin{subfigure}[t]{0.45\textwidth}
        \centering
        \includegraphics[width=\linewidth]{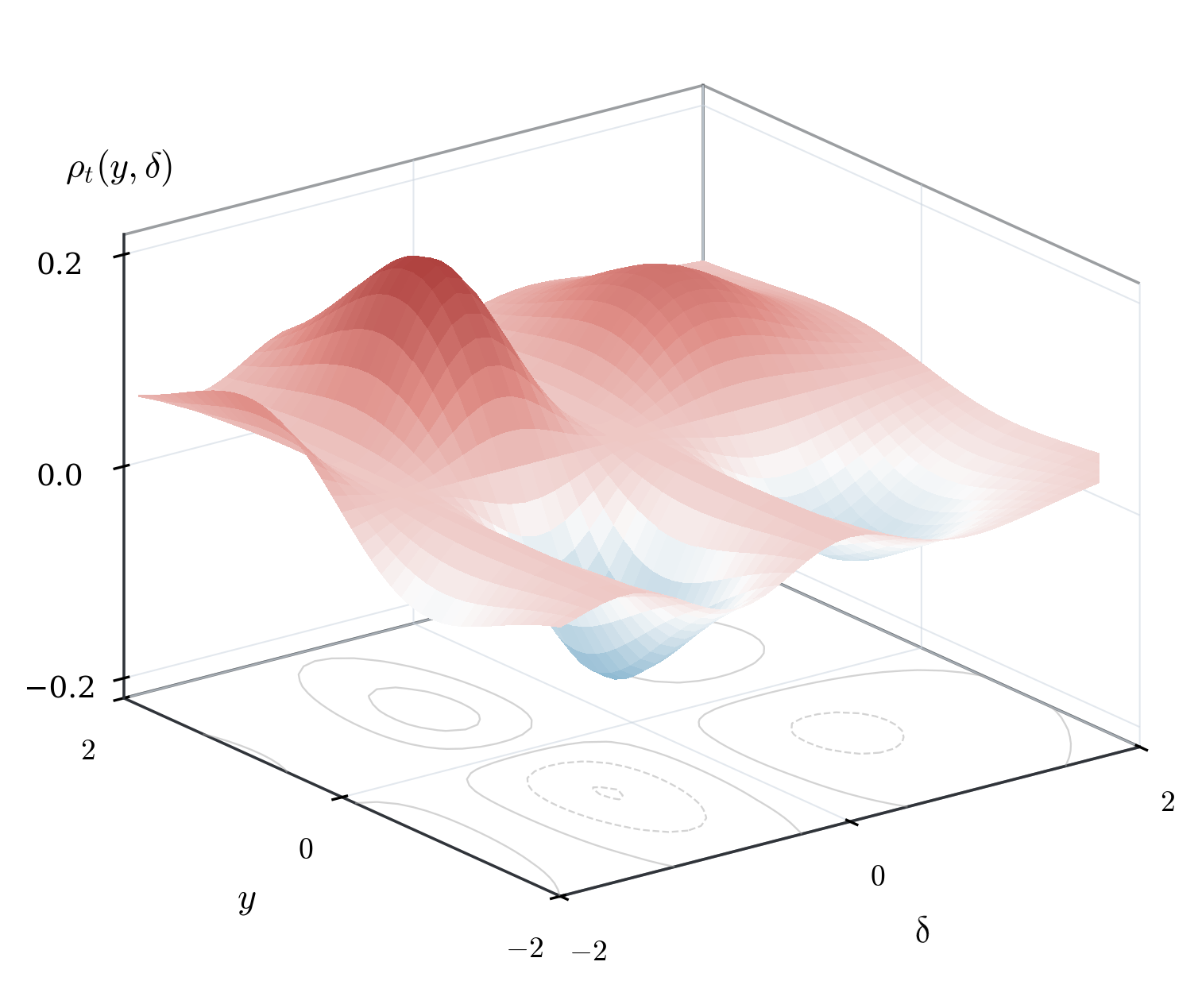}
        \caption{Local Gaussian correlation}
    \end{subfigure}

    \caption{Non-Gaussian dependence under local correlation restrictions}
    \label{fig:nonGaussian_copula}

    \vspace{0.6em}
    \begin{minipage}{0.95\linewidth}
        \footnotesize
        \emph{Notes.} This figure illustrates a non-Gaussian dependence structure generated from the numerical DGP in Appendix~\ref{appsubsec:numerical}. Here, we fix $t=1$ and the target dose $d=0$. The marginals are Gaussian, with $\widetilde Y_1(0)\sim N(0,1)$ and $D_1\sim N(-0.7,1)$, while their dependence is generated by a non-Gaussian copula. Panel (a) plots the contour of the joint density of $\widetilde Y_1(0)$ and $D_1$, and panel (b) shows the corresponding local Gaussian correlation surface, $\rho_{\widetilde Y_1(0),D_1}(y,\delta)$. At $\delta=0$, it satisfies Assumption~\ref{ass:LGR}. Away from $\delta=0$, the local Gaussian correlation varies nonlinearly with both $y$ and $\delta$ and may change sign.
    \end{minipage}
\end{figure}

Assumption~\ref{ass:LGR} restricts the dependence between $\widetilde Y_t(d)$ and $D_t$ only locally at the treatment value $d$. Part~(i) requires the local dependence at $\delta=d$ to be the same across periods. Part~(ii) requires this local dependence function to be flat in the treatment argument at $\delta=d$. These restrictions still allow the dependence pattern to vary across both outcome thresholds and treatment values. In particular, at $\delta=d$, the function $ y\mapsto \rho_{\widetilde Y_t(d),D_t}(y,d) $ may vary with $y$. Likewise, for a given outcome threshold $y$, the function $ \delta\mapsto \rho_{\widetilde Y_t(d),D_t}(y,\delta) $ need only have zero derivative at $\delta=d$ and be unrestricted away from $d$. Figure~\ref{fig:nonGaussian_copula} illustrates a dependence pattern permitted by these local restrictions. The global Gaussian copula is a special case in which the dependence parameter is constant across both outcome thresholds and treatment values.

Assumption~\ref{ass:LGR} also yields a local single-index representation; see details in \citet{chernozhukov2024estimating}. Let $v_t(d)\equiv F_{D_t}(d)$ denote the rank of dose $d$ in period $t$, and $ \rho_d(y)\equiv \rho_{\widetilde Y_1(d),D_1}(y,d)
    =\rho_{\widetilde Y_2(d),D_2}(y,d)$. Then,

$$
F_{\widetilde Y_t\mid D_t}(y\mid d)
=
\Phi\!\left(
a_{d,y}
+
b_{d,y}\Phi^{-1}\!\left(v_t(d)\right)
\right),
\qquad t=1,2,
$$
where
$$
a_{d,y}
=
\frac{\Phi^{-1}\!\left(F_{\widetilde Y(d)}(y)\right)}
{\sqrt{1-\rho_d(y)^2}},
\qquad
b_{d,y}
=
-\frac{\rho_d(y)}
{\sqrt{1-\rho_d(y)^2}}.
$$
Thus, at each \((y,d)\), the conditional outcome distribution is linked to the treatment rank through a probit single index. The coefficient $b_{d,y}$ captures endogenous selection at the outcome threshold \(y\).

Under a global Gaussian copula, the dependence parameter $\rho_d$, and hence $b_{d}$, does not vary with $y$, so the conditional distribution moves with the treatment rank in the same direction for all $y$. This implies monotone selection and a first-order stochastic ordering across treatment ranks. Under Assumption~\ref{ass:LGR}, by contrast, the local correlation parameter $\rho_d(y)$ may vary with $y$, allowing both the direction and strength of selection to differ across the outcome distribution. For example, if $D_t$ is study time and $\widetilde Y_t(d)$ is the potential exam score under dose $d$, students with low potential scores may study more because they are struggling, so $\rho_d(y_L)<0$ at a low outcome threshold $y_L$, whereas students with high potential scores may study more because they are highly motivated, so $\rho_d(y_H)>0$ at a high outcome threshold $y_H$. Thus, the direction of selection may vary across outcome thresholds.


\begin{proposition}[Identification under local Gaussian restriction]\label{prop:globalID_LGR}
Suppose Assumptions~\ref{ass:commontrend}--\ref{ass:stationary}, \ref{ass:quasi_stayer}--\ref{ass:regularity}, and \ref{ass:LGR} hold.
 Then, for each $t\in\{1,2\}$ and $d\in\mathcal{D}^{\mathrm{id}}$, $y\mapsto F_{Y_t(d)}(y)$ is point-identified on $(\inf\mathcal{Y}_t,\sup\mathcal{Y}_t)$.
\end{proposition}

As in Corollary~\ref{cor:Gaussian}, the counterfactual distribution $F_{Y_t(d)}$ admits a similar closed-form expression. The key difference is that the local correlation parameter $\rho_d(y)$ (and $b_{d,y}$) may vary with $y$, allowing the pattern of endogenous selection to differ across the outcome distribution.

\section{Extensions\label{sec:Extension}}

\subsection{Identification with Covariates}\label{subsec:ID_X}
We now extend the framework to incorporate covariates. Let $X_i\in\mathcal X\subseteq\mathbb R^{d_X}$ denote a vector of baseline covariates or time-invariant characteristics.\footnote{Throughout, $X_i$ excludes post-treatment variables. In particular, $X_i$ is not affected by the treatment.}

\begin{assumption}\label{ass:commontrend_X}
For each $t\in\{1,2\}$ and $d\in\mathcal{D}$,
\begin{equation}
        Y_{it}(d)=g_t\big( \widetilde Y_{it}(d),X_i \big),
\end{equation}
where $\widetilde Y_{it}(d)\in \R $, and $y\mapsto g_t(y,x)$ is strictly increasing, with the normalization $  g_2(y,x)=y$ for all $x\in\calX$.
\end{assumption}

We allow the time trend to depend on $X_i$ and $g_t$ is therefore covariate-specific. Likewise, the latent detrended outcome $\widetilde Y_{it}(d)$ may also depend on $X_i$.

\begin{assumption}\label{ass:stationary_X}
For each $d \in\mathcal{D}$ and each $(d_1,d_2,x)$ in its support,
\begin{equation} \label{eq:stationary_X}
        \widetilde Y_{i1}(d)\mid (D_{i1},D_{i2},X_i)=(d_1,d_2,x)\ 
        \overset{\mathcal L}{=} \
        \widetilde Y_{i2}(d)\mid (D_{i1},D_{i2},X_i)=(d_1,d_2,x).
\end{equation}
\end{assumption}

Conditional stationarity now holds given both the treatment path and the covariates. This allows any time-invariant unobservables to be correlated with $X_i$ and with the treatment path. The restriction is on the conditional distribution of the time-varying shocks across periods, after conditioning on $(D_{i1},D_{i2},X_i)$.

We next impose the local Gaussian restriction conditional on $X_i$. As in the baseline model, the restriction requires local time invariance and flatness of the dependence parameter, but now within covariate groups. Thus, the dependence structure may differ across values of $X_i$.

\begin{assumption}\label{ass:copula_timeinvariant_X} 
For every $(y,d)$ and $F_X$-almost all $x$, the conditional local correlation $\rho_{\widetilde Y_t(d),D_t\mid X}(y,\delta \mid x)$ satisfies:
\begin{enumerate}[leftmargin=2.2em]
  \item[(i)] Local time invariance: it is invariant across periods at $\delta=d$,
  \[
    \rho_{\widetilde Y_1(d),D_1\mid X}(y,d\mid x)
    =\rho_{\widetilde Y_2(d),D_2\mid X}(y,d\mid x)\in(-1,1),
  \]
  \item[(ii)] Local flatness: for each $t$, the map
  $\delta\mapsto\rho_{\widetilde Y_t(d),D_t\mid X}(y,\delta\mid x)$ is differentiable at
  $\delta=d$ with
  \[
    \frac{\partial}{\partial\delta}
      \rho_{\widetilde Y_t(d),D_t\mid X}(y,\delta\mid x)\Big|_{\delta=d}=0.
  \]
\end{enumerate}
\end{assumption}

The remaining assumptions are conditional analogues of the stayer/quasi-stayer, common support, and regularity conditions in the baseline model.

\begin{assumption}
     For $F_X$-almost every $x$ and every $\epsilon>0$, $ \mathbb{P}(|\Delta D|<\epsilon\mid X=x)>0$.
\end{assumption}

\begin{assumption}
    For each $t$  and $F_X$-almost every $x\in\calX$,  $\supp(Y_t\mid\mathbf D=\mathbf d,X=x)=\supp(Y_t\mid X=x)$ for all $\mathbf d\in\supp(\mathbf D\mid X=x)$.
\end{assumption}

\begin{assumption}\label{ass:regularity_X} For each $t$ and $F_X$-almost every $x\in\calX$, the following hold:
\begin{enumerate}
\item[(i)] $D_t\mid X=x$ admits a density $f_{D_t\mid X}(\cdot\mid x)$ that is strictly positive on the interior of $ \supp (D_t\mid X=x)$.
\item[(ii)] There exist versions of $F_{Y_t \mid D_t,X}$, $F_{Y_t \mid \mathbf{D},X}$, and $F_{Y_t \mid \Delta D,X}$ such that the maps $d\mapsto F_{Y_t \mid D_t,X}(y\mid d,x)$,  $\mathbf{d} \mapsto F_{Y_t \mid \mathbf{D},X}(y \mid \mathbf{d},x)$, and $\delta \mapsto F_{Y_t \mid \Delta D,X}(y \mid \delta,x)$ are continuous for every $y$.
\item[(iii)] $F_{Y_t \mid \Delta D,X}(\cdot \mid 0,x)$ is continuous and strictly increasing on $\supp(Y_t \mid \Delta D = 0,X=x)$.

\end{enumerate}
\end{assumption}

\begin{proposition}\label{prop:globalID_X}
Let $\calD^\mathrm{id}(x)\equiv \{d\in \interior \supp(D_1\mid X=x)\cap \interior \supp(D_2\mid X=x) : F_{D_1\mid X}(d\mid x)\neq F_{D_2\mid X}(d\mid x)\}$.
Suppose Assumptions~\ref{ass:commontrend_X}--\ref{ass:regularity_X} hold. Then, for each
$t\in\{1,2\}$, almost every $x\in\calX$, and $d\in \calD^\mathrm{id}(x)$,
$y\mapsto F_{Y_t(d)\mid X}(y\mid x)$ is point-identified on
$\left(\inf \supp(Y_t\mid X=x),\ \sup\supp(Y_t\mid X=x)\right)$.
\end{proposition}

Proposition~\ref{prop:globalID_X} extends the baseline
identification result to conditional counterfactual
distributions $F_{Y_t(d)\mid X}(\cdot\mid x)$. The argument parallels that of Proposition~\ref{prop:globalID_LGR}, with all objects now conditioned on $X=x$. In particular, the covariate-specific time trend is identified by
\begin{equation}
    g_{1}(y,x)=F_{Y_{1}\mid\Delta D,X}^{-1}\left(F_{Y_{2}\mid\Delta D,X}(y\mid 0,x)\mid 0, x\right),
\end{equation} 
and the conditional counterfactual distribution is then obtained by inverting the probit index system. Applying the functionals of interest to $F_{Y_t(d)\mid X}(\cdot\mid x)$ yields the conditional parameters, which can be used to study heterogeneity across values of $X$.

Suppose in addition that the dose $d$ belongs to $\calD^\mathrm{id}(x)$ for $F_X$-almost every $x$.\footnote{ A sufficient condition is that $\supp(D_t\mid X=x)=\calD$ for all $t$ and $F_X$-a.e.\ $x$, and that $D_2\mid X=x$ strictly first-order stochastically dominates $D_1\mid X=x$ on $\calD$ for $F_X$-a.e.\ $x$. Under these conditions, $\calD^{\mathrm{id}}(x)=\interior \calD$ for $F_X$-a.e.\ $x$, so every $d\in\interior \calD$ satisfies the requirement.} Averaging the conditional distribution over the covariates then identifies the marginal counterfactual distribution,
\[F_{Y_t(d)}(y)=\int_{\calX}F_{Y_t(d)\mid X}(y\mid x)\,\dd F_X(x).\]
Therefore, the unconditional parameters introduced in Section~\ref{subsec:parameters} are identified as functionals of  $F_{Y_t(d)}$.

\subsection{Multiple Periods}

We extend our identification argument to panels with $T\geq 3$ periods. Additional periods can enlarge the set of identified treatment levels and provide overidentifying restrictions. They may also permit more flexible specifications of selection into treatment.    

Suppose $Y_t(d)=g_t(\widetilde{Y}_t(d))$, with $g_T$ normalized to the identity. Extend conditional stationarity to the full treatment history $(D_1,...,D_T)$ and assume that the copula of $(\widetilde{Y}_t(d),D_t)$ is common across periods. For each $t<T$, suppose that 0 lies in the support of $D_T-D_t$ and other regularity conditions hold. The time trends are then identified from the pairwise quantile-quantile maps
\[g_t(y)=F^{-1}_{Y_t\mid D_T-D_t}\left(F_{Y_T\mid D_T-D_t}(y\mid 0)\mid 0\right),\quad t=1,...,T-1\]
Thus, as in the two-period case, we can remove common time effects.

Conditional stationarity and copula stability imply, for each period in which $d$ lies in the interior treatment support,
\[F_{\widetilde{Y}_t\mid D_t}(y\mid d)=\partial_2C_d\left(F_{\widetilde Y(d)}(y),F_{D_t}(d) \right).\]
Under the one-parameter copula and dependence-ordering restriction in the baseline analysis, any two periods $s<t$ with $F_{D_s}(d)\neq F_{D_t}(d)$ identify $F_{\widetilde Y(d)}(y)$ and the copula parameter. Consequently, the identified treatment region becomes
\[\calD_T^\mathrm{id}=\bigcup_{1\leq s<t\leq T}\big\{d\in \interior(\calD_s)\cap \interior(\calD_t):F_{D_s}(d)\neq F_{D_t}(d) \big\}. \]
For every $d$ in this region, the counterfactual distributions $F_{Y_t(d)}$ are identified after applying the period-specific time transformations. The same pairwise identification argument applies under the local Gaussian restrictions, provided they hold for the periods being compared. With covariates, the argument proceeds conditional on $X=x$.

With more than two periods, the selection restrictions have testable implications. Under the local Gaussian specification, for each fixed $(y,d)$,
\[\Phi^{-1} \left(F_{\widetilde Y_t\mid D_t}(y\mid d)\right)=a_{d,y}+b_{d,y}\Phi^{-1}\left(F_{D_t}(d)\right), \quad t=1,...,T.\]
Thus, for each fixed outcome threshold, the probit-transformed conditional outcome probabilities must lie on a common line when plotted against the probit-transformed treatment ranks. With at least three different ranks, this restriction can be tested using observed data.










\section{Estimation and Inference} \label{sec:Inference}

This section develops estimation and inference for the model with covariates in Section~\ref{subsec:ID_X}. We propose a plug-in estimator based on distribution regression (DR). Our asymptotic framework builds on \citet{chernozhukov2013inference} while accounting for the estimation of the time transformation and the inversion of the probit-index system. We establish the large sample properties of the proposed estimators and justify bootstrap inference for pointwise confidence intervals and simultaneous confidence bands.

\subsection{Estimation\label{subsec:Inf_estimation}}

We observe an i.i.d.\ sample
\[
W_i=(Y_{i1},Y_{i2},D_{i1},D_{i2},X_i),\qquad i=1,\ldots,n,
\]
with covariates $X_i\in\calX\subseteq \mathbb{R}^{d_X}$. let $\Delta D_i=D_{i2}-D_{i1}$, and $\calD_0$ denote the treatment region of interest.
The estimation procedure has four steps: (1) estimate the conditional distributions by DR; (2) estimate the time transformation from quasi-stayers; (3)  correct for selection by solving the probit-index system; and (4) average over covariates and compute the functional of interest. In practice, all functions are computed on fine grids of outcome thresholds and treatment levels.


\paragraph{Distribution regression (DR).} The identification argument uses three sets of conditional distributions, which we model as
\begin{align}
    F_{Y_t\mid \Delta D,X}(y\mid \delta, x) &= \Lambda \big(S_t(\delta,x)'\, \gamma_t(y)\big),\label{eq:H}\\
    F_{Y_t\mid D_t,X}(y\mid d ,x) &= \Lambda \big(P_t(d,x)'\, \beta_t(y)\big),\label{eq:FY}\\
    F_{D_t\mid X}(d\mid x) &= \Lambda \big(R_t(x)'\, \pi_t(d)\big),\label{eq:FD}
\end{align}
where $\Lambda$ is the logit or probit link, and $S_t(\delta,x)$, $P_t(d,x)$, and $R_t(x)$ are vectors of known transformations of $(\delta, x)$, $(d,x)$, and $x$, such as polynomials or splines. At each threshold, the coefficients are estimated by binary-response maximum likelihood. For example, 
\[
 \widehat\gamma_{t}(y) \in
    \argmax_{\gamma}\ \sum_{i=1}^{n}
    \Big\{\ind\{Y_{it}\le y\}\log \Lambda(S_{it}'\gamma)
    +\ind\{Y_{it}> y\}\log\big(1- \Lambda(S_{it}'\gamma)\big)\Big\}
\]
with $S_{it}\equiv S_t(\Delta D_i,X_i)$. The coefficients $\widehat \beta_t(y)$ and $\widehat \pi_t(d)$ are estimated in the same way, by regressing $\ind\{Y_{it}\leq y\} $ on $P_t(D_{it},X_i)$ and $\ind\{D_{it}\leq d\}$ on $R_t(X_i)$, respectively. For notational convenience, write $H_t(y\mid x) \equiv F_{Y_t\mid \Delta D,X }(y\mid 0,x)$. The fitted CDFs are
\begin{align}
      \widehat H_t(y\mid x)&=\Lambda\bigl(S_{t}(0,x)' \,\widehat\gamma_{t}(y)\bigr),\label{eq:hat_H}\\
    \widehat F_{Y_t\mid D_t,X}(y\mid d,x)&=\Lambda\bigl(P_{t}(d,x)' \,\widehat\beta_{t}(y)\bigr),\label{eq:hat_FY}\\
      \widehat F_{D_t\mid X}(d\mid x)&=\Lambda\bigl(R_{t}(x)' \,\widehat\pi_{t}(d)\bigr).\label{eq:hat_FD}
\end{align}
We estimate $H_t$ by fitting the distribution of $Y_t$ given $(\Delta D,X)$ and evaluating at $\Delta D=0$, rather than using a local nonparametric estimator around 0. This yields $\sqrt{n}$-consistency under correct specification, whereas fully nonparametric methods generally converge at a slower rate. The trade-off is that $\widehat H_t$ relies on the functional form of the DR model.

\paragraph{Time trend.} 
We estimate the time trend and its inverse by
\begin{align}
    \widehat g_{1}(y,x)&= \widehat H^{-1}_1\big(\widehat H_2(y\mid x)\mid x\big),  \label{eq:hat_g1}\\
    \widehat g_{1}^{-1}(y,x)&= \widehat H^{-1}_2\big(\widehat H_1(y\mid x)\mid x\big), \label{eq:hat_g1inverse}
\end{align}
where $g_1^{-1}$ is estimated by reversing the two CDFs rather than numerically inverting $\widehat g_1$.

\paragraph{Probit-index inversion.}
For $(y,d,x)$ on the detrended outcome scale, define
\begin{align*}
\widehat q_1(y,d,x)
  &=\Phi^{-1}\left(\,
    \widehat F_{Y_1\mid D_1,X}\left(\,\widehat g_1(y,x)\mid d,x\right)
    \, \right),\\
\widehat q_2(y,d,x)
  &=\Phi^{-1}\left(\,\widehat F_{Y_2\mid D_2,X}(\,y\mid d,x)\,\right),\\
\widehat z_t(d,x)
  &=\Phi^{-1}\left(\,\widehat F_{D_t\mid X}(d\mid x)\, \right).
\end{align*}
Solving the two-equation system gives
\begin{align}
    \widehat a(y,d,x)&=\frac{\widehat q_1(y,d,x)\widehat z_2(d,x)-\widehat q_2(y,d,x)\widehat z_1(d,x)}{\widehat z_2(d,x)-\widehat z_1(d,x)},\label{eq:hat_a}\\
     \widehat b(y,d,x)&=\frac{\widehat q_2(y,d,x)-\widehat q_1(y,d,x)}{\widehat z_2(d,x)-\widehat z_1(d,x)},\label{eq:hat_b}
\end{align}
and the estimated distribution of the detrended potential outcome is
\begin{equation}\label{eq:hat_F_detrend}
    \widehat F_{\widetilde{Y}(d)\mid X}(y\mid x)=\Phi\left(\frac{\widehat a(y,d,x)}{\sqrt{1+\widehat b(y,d,x)^2}}\right).
\end{equation}

\paragraph{Counterfactual distributions and functionals.}
Transforming back to the period-specific outcome scales and averaging over the empirical distribution of $X$ yields
\begin{align}
\widehat F_{Y_1(d)}(y) &=\frac{1}{n}\sum_{i=1}^n \widehat F_{\widetilde{Y}(d)\mid X}\left(\widehat g_1^{-1}(y,X_i)\mid X_i\right),\label{eq:hat_F1}\\
\widehat F_{Y_2(d)}(y) &=\frac{1}{n}\sum_{i=1}^n\widehat F_{\widetilde{Y}(d)\mid X}(y\mid X_i).\label{eq:hat_F2}
\end{align}
For a compact set $\calU_\tau \subset (0,1)$, the QSF and QTE estimators are
\begin{equation}\label{eq:hat_QSF}
    \widehat{QSF}_t(\tau,d)=\widehat F_{Y_t(d)}^{-1}(\tau), \qquad \widehat{QTE}_t(\tau,d,d')=\widehat{QSF}_t(\tau,d')-\widehat{QSF}_t(\tau,d),
\end{equation}
for $\tau\in \calU_\tau$ and $d,d'\in \calD_0$.
The ASF estimator is 
\begin{equation}\label{eq:hat_ASF}
    \widehat{\asf}_t(d)=
      \int_{\R}\left\{\1\{y\geq 0\}-\widehat F_{Y_t(d)}(y)\right\}\dd y.
\end{equation}
In computation, we evaluate \eqref{eq:hat_ASF} over a wide outcome grid. Throughout the procedure, we rearrange fitted CDFs in the outcome threshold to ensure monotonicity when necessary.

\subsection{Asymptotic Theory}\label{subsec:Inf_asymptotics}

We maintain the identifying assumptions in Section~\ref{subsec:ID_X}. By the identification results, the counterfactual distributions are a known map $\Psi$ of 
\[
\eta=
\left(
H_1,H_2,
F_{Y_1\mid D_1,X},
F_{Y_2\mid D_2,X},
F_{D_1\mid X},
F_{D_2\mid X},
F_X
\right),
\]
that is, $\Psi(\eta)=\left( F_{Y_1(d)},F_{Y_2(d)}\right)$, and the corresponding estimator is $\Psi(\widehat \eta)$. The asymptotic analysis proceeds as follows. First, we establish a functional central limit theorem (FCLT) for the first-stage estimator $\widehat \eta$. Second, we show that the map $\Psi$ is Hadamard differentiable. Finally, we apply the functional delta method to obtain the limiting distributions of the estimated counterfactual distributions and their smooth functionals.

The assumptions below are organized accordingly: Assumption~\ref{ass:Inf_regions} specifies the regions on which the estimator is evaluated, Assumption~\ref{ass:Inf_DR} provides regularity conditions for the first-stage DR estimators, and Assumption~\ref{ass:Inf_smooth} ensures the smoothness of the plug-in map.

Let $\calD_0$ be a compact treatment region contained in $\calD^{\mathrm{id}}(x)$ for every $x$. For each $t\in\{1,2\}$, let $\calY_{t,0}$ be a compact interval of outcome values at which $F_{Y_t(d)}$ is reported, and let
\[
\calT_t=\calY_{t,0}\times\calD_0.
\]

\begin{assumption}[Target Regions]\label{ass:Inf_regions}
\leavevmode
\begin{enumerate}[label=(\roman*),leftmargin=*]
\item $\calD_0$ is compact and lies uniformly in the interior of $\supp(D_1\mid X=x)\cap \supp(D_2\mid X=x)$, and $\calX=\supp(X)$ is compact. 
\item There exist compact intervals $\calY_1^+$, $\calY_2^+$,
and $\widetilde{\calY}^+$ such that, uniformly over $x\in\calX$, $\calY_{1,0}\cup g_1(\widetilde{\calY}^+,x)
    \subset \interior\calY_1^+$, \ $ \widetilde{\calY}^+\subset \interior\calY_2^+$, and \ $\calY_{2,0}\cup g_1^{-1}(\calY_{1,0},x)\subset \interior\widetilde{\calY}^+$.\footnote{For a set $A$, write $g_1(A,x)=\{g_1(y,x):y\in A\}$, and $g_1^{-1}( A,x)=\{g_1^{-1}(y,x):y\in A\}$. }
\end{enumerate}
\end{assumption}

Assumption~\ref{ass:Inf_regions}(i) ensures common interior treatment support and compact covariate support. Since the first-stage CDFs are evaluated at estimated thresholds, such as $\widehat g_1(y,x)$, we need slightly larger regions to allow for estimation error in $\widehat g_1$ . Part (ii) provides these regions, ensuring that the estimated thresholds remain inside them with probability approaching one, provided $\widehat g_1$ is uniformly consistent. Accordingly, the DR models for $H_t$ and $F_{Y_t\mid D_t,X}$ are estimated at thresholds in $\calY_t^+$, and those for $F_{D_t\mid X}$ are estimated at thresholds in $\calD_0$. 

For the outcome DR \eqref{eq:FY}, define its information matrix 
\[
J_t^Y(y) =
 \E \bigg[
\frac{
\dot\Lambda\big(P_t(D_t,X)'\beta_t(y)\big)^2
}{
\Lambda\big(P_t(D_t,X)'\beta_t(y)\big)
\cdot \big[1-\Lambda\big(P_t(D_t,X)'\beta_t(y)\big)\big]
}
P_t(D_t,X)P_t(D_t,X)'
\bigg],
\]
where $\dot\Lambda$ is the derivative of $\Lambda$. Define $J_t^H(y)$ and $J_t^D(d)$ analogously for \eqref{eq:H} and \eqref{eq:FD}.

\begin{assumption}[Regularity of Distribution Regression]\label{ass:Inf_DR}
For each $t\in\{1,2\}$,
\begin{enumerate}[label=(\roman*),leftmargin=*]
\item The  conditional CDFs are correctly specified by \eqref{eq:H}--\eqref{eq:FD}.
\item The conditional densities
$f_{Y_t\mid\Delta D,X}(y\mid\delta,x)$,
$f_{Y_t\mid D_t,X}(y\mid d,x)$, and
$f_{D_t\mid X}(d\mid x)$ exist, and they are uniformly bounded and uniformly continuous.
\item The transformations $S_t$, $P_t$, and $R_t$ are continuous and have finite second moments, $\E \lVert S_t(\Delta D,X)\rVert^2<\infty$, \ $\E \lVert P_t(D_t,X)\rVert^2<\infty$, and \ $\E \lVert R_t(X)\rVert^2<\infty$.
\item The minimum eigenvalues of $J_t^H(y)$, $J_t^Y(y)$ and $J_t^D(d)$ are bounded away from 0 over the threshold regions above.
\end{enumerate}
\end{assumption}

Assumption~\ref{ass:Inf_DR} are standard regularity conditions for the DR models; see \citet[Condition DR]{chernozhukov2013inference}. Correct specification is the main restriction. The density and moment conditions ensure regular score processes, and the eigenvalue bound ensures uniformly nonsingular information matrices.

\begin{assumption}[Regularity of the Plug-in Map]\label{ass:Inf_smooth}
\leavevmode
\begin{enumerate}[label=(\roman*),leftmargin=*]
\item  For some $c_H>0$, the quasi-stayer densities satisfy $f_{Y_t\mid \Delta D,X}(y\mid 0,x)\geq c_H$ for all $(y,x)\in \calY_t^+\times \calX$ and $t\in\{1,2\}$.
\item For some $\kappa\in(0,\frac{1}{2})$, $F_{Y_t\mid D_t,X}(y\mid d,x)$ lie in $[\kappa,1-\kappa]$ for all $y\in\calY_t^+$, and $F_{D_t\mid X}(d\mid x)$ lies in $[\kappa,1-\kappa]$, for all $(d,x)\in \calD_0\times \calX$.
\item Let $z_t(d,x)\equiv\Phi^{-1}(F_{D_t\mid X}(d\mid x))$. For some $c_z>0$,\ $|z_2(d,x)-z_1(d,x)|\ge c_z$ for all $(d,x)\in \calD_0\times \calX$.
\item $d\mapsto F_{Y_t\mid D_t,X}(y\mid d,x)$ is Lipschitz on $\calD_0$, uniformly in $(y,x)\in \calY_t^+\times \calX$.
\end{enumerate}
\end{assumption}

Assumption~\ref{ass:Inf_smooth} imposes the additional regularity for the plug-in map. Part (i) bounds the quasi-stayer densities away from zero, so that the quantile-quantile (QQ) map is well behaved. Part (ii) keeps the arguments of $\Phi^{-1}$ away from 0 and 1. Part (iii) keeps the treatment-rank difference bounded away from zero, so that the inversion in \eqref{eq:hat_a}--\eqref{eq:hat_b} is stable. Part (iv) requires the observed conditional distributions to vary smoothly with the treatment level. This makes the conditional counterfactual distributions Lipschitz in $d$, which is needed to average over covariates uniformly in $d$. It holds, for example, when $P_t(d,x)$ is continuously differentiable in $d$.

\begin{theorem}[Counterfactual distribution]\label{thm:Inf_FCLT}
Suppose Assumptions~\ref{ass:Inf_regions}--\ref{ass:Inf_smooth} hold. Then the estimators in \eqref{eq:hat_F1}--\eqref{eq:hat_F2} are uniformly consistent and, jointly for
$t\in\{1,2\}$,
\begin{equation}\label{eq:Inf_FCLT}
\left\{
\sqrt n\left(\widehat F_{Y_t(d)}(y)-F_{Y_t(d)}(y)\right)
\right\}_{t=1,2}
\weak (\ZZ_1,\ZZ_2) \ \text{ in } \ell^\infty(\calT_1)\times\ell^\infty(\calT_2),
\end{equation}
where $(\ZZ_1,\ZZ_2)=\Psi'_\eta[\mathbb G_\eta]$ is a tight mean-zero Gaussian process with uniformly continuous sample paths, $\mathbb G_\eta$ is the Gaussian limit of the first-stage estimators, and $\Psi'_\eta$ is the derivative of the plug-in map $\Psi$.
\end{theorem}

The result follows from joint DR limit theory and the differentiability of the plug-in map. The proof and derivative formulas for $\Psi'_\eta$ are provided in Appendix~\ref{appsec:Inf_details}.

\begin{corollary}[Quantile structural function]\label{cor:Inf_functionals}
Suppose the conditions of Theorem~\ref{thm:Inf_FCLT} hold. Let $\calU_\tau$ be a compact subset of $(0,1)$. Suppose that, for some $\varepsilon>0$, $\calY_{t,0}$ contains all points within distance $\varepsilon$ of $QSF_t(\tau,d)$ for every $(\tau,d)\in \calU_\tau\times \calD_0$, and that $F_{Y_t(d)}$ has a density $f_{Y_t(d)}(y)$ that is positive on $\calY_{t,0}\times \calD_0$ and continuous in $(y,d)$. Then
\begin{equation}\label{eq:EI_QSF_limit}
\sqrt n\left\{\widehat{QSF}_t(\tau,d)-{QSF}_t(\tau,d)\right\}
\weak
-\frac{\ZZ_t({QSF}_t(\tau,d),d)}
       {f_{Y_t(d)}({QSF}_t(\tau,d))} \quad\text{in }\ell^\infty(\calU_\tau\times\calD_0).
\end{equation}
\end{corollary}

The density condition ensures that the inverse CDF map is uniformly well behaved over the reported quantiles. Because QTEs are differences of QSFs across doses, Corollary~\ref{cor:Inf_functionals} also gives their joint limit. The ASF integrates the counterfactual CDF over the whole real line, which Theorem~\ref {thm:Inf_FCLT} does not cover. Appendix~\ref{appsubsec:ASF} gives the corresponding result for the ASF and ATE under an additional condition on the tails.


\subsection{Bootstrap Inference}\label{subsec:Inf_bootstrap}
We use the nonparametric bootstrap for inference. Bootstrap samples are drawn at the unit level, which preserves the dependence between the two periods, and the entire plug-in procedure is recomputed in each draw. The following theorem establishes bootstrap validity.


\begin{theorem}[Bootstrap validity]\label{thm:Inf_bootstrap}
Under the conditions of Theorem~\ref{thm:Inf_FCLT}, conditional on the data,
\begin{equation}\label{eq:Inf_bootFCLT}
\left\{
\sqrt n \, \left(\widehat F^*_{Y_t(d)}(y)-\widehat F_{Y_t(d)}(y)\right)
\right\}_{t=1,2}
\weakP (\ZZ_1,\ZZ_2) \ \text{ in } \ell^\infty(\calT_1)\times\ell^\infty(\calT_2).
\end{equation}
Under the additional conditions of Corollary~\ref{cor:Inf_functionals}, the bootstrap is also valid for the QSF. 
\end{theorem}

The theorem shows that the bootstrap consistently estimates the limiting law of the counterfactual distribution process. The result follows from the bootstrap functional delta method; see Appendix~\ref{appsec:Inf_details}. We then use the bootstrap draws to construct simultaneous confidence bands for the counterfactual distributions and their functionals. Let $u\mapsto\xi_u$, $u\in\calU$ denote a reported function, such as $y\mapsto F_{Y_t(d)}(y)$ or $\tau\mapsto QTE_t(\tau,d,d')$, with estimator $\widehat \xi_u$. A $(1-\alpha)$ simultaneous confidence band $CB_{1-\alpha}(u)$ for $\xi_u$ covers the whole function with probability approaching $1-\alpha$:
\[
\lim_{n\to\infty}
\Prb \big(\xi_u\in\operatorname{CB}_{1-\alpha}(u)
\text{ for all }u\in\calU\big)=1-\alpha.
\]
Following \citet{chernozhukov2013inference}, we use a studentized bootstrap procedure below.
\begin{algorithm}[Simultaneous confidence bands]\label{alg:Inf_bands}
\leavevmode
\begin{enumerate}[label=\textup{Step \arabic*.},leftmargin=*,itemsep=3pt]
\item For each $u\in\calU$ and $b = 1,\ldots, B$, compute bootstrap draws 
$\widehat Z^{*(b)}_u = \sqrt n (\, \widehat\xi^{*(b)}_u - \widehat \xi_u \,)$.
\item Estimate asymptotic standard deviation by the rescaled bootstrap interquartile range,
\[
\widehat \sigma(u)=
\frac{\widehat Q_{0.75}(\widehat Z_u^*)-\widehat Q_{0.25}(\widehat Z_u^*)}
     {\Phi^{-1}(0.75)-\Phi^{-1}(0.25)},
\]
where $\widehat Q_{\tau}(\widehat Z_u^*)$ is the $\tau$-quantile of $\{\widehat Z^{*(b)}_u: b=1,\ldots,B\}.$
\item Let $\widehat c_{1-\alpha}$ be the $(1-\alpha)$ quantile of
\[
\left\{
\sup_{u\in \calU}
\frac{|\widehat Z^{*(b)}_u|}{ \widehat\sigma(u)}
:b = 1,\ldots, B
\right\}.
\]
\item Obtain the simultaneous confidence band
\begin{equation}\label{eq:EI_band}
\operatorname{CB}_{1-\alpha}(u)
=\left[
\widehat\xi_u\pm\widehat c_{1-\alpha} \frac{\widehat\sigma(u)}{\sqrt n}
\right],
\qquad u\in \calU.
\end{equation}
\end{enumerate}
\end{algorithm}

Let  $\sigma^2(u)$ be the variance of the Gaussian limit of $\sqrt n(\widehat\xi_u-\xi_u)$. If $\inf_{u\in\calU}\sigma(u)>0$, Theorem~\ref{thm:Inf_bootstrap} implies that the confidence band in Algorithm~\ref{alg:Inf_bands} is asymptotically valid as $n,B\to\infty$; see \citet[Remark~3.2]{chernozhukov2013inference}. Pointwise confidence intervals are obtained by replacing the supremum in step 3 with the value at a fixed $u$. In computation, the supremum is taken over a fine grid.

\section{Simulation}\label{sec:Simulation}
This section illustrates our approach in a linear random coefficient model with location-scale time effects. We compare estimates of quantile structural functions and average partial effects with those of existing methods. Appendix~\ref{appsubsec:simulation_nonlinear} considers a nonlinear model with covariates and evaluates the finite-sample performance of the proposed estimator under different dependence structures and model specifications.

\paragraph{Data generating process.} Units are i.i.d. and observed in two periods $t\in\{1,2\}$. Potential outcomes and treatments are generated by
\begin{align*}
   Y_{it}(d) = &\  \delta_t + s_t \left(\alpha_i+\beta_i\,d + \varepsilon_{it}\right), \\
    D_{it}= &\  \eta_t+\gamma_i+\nu_{it},
\end{align*}
 where $(\delta_1,\delta_2)=(0.5,0)$, $(s_1,s_2)=(1.5,1)$,  $(\eta_1,\eta_2)=(0,1)$ are deterministic time effects, and 
 $(\alpha_i,\beta_i,\gamma_i)$ capture unobserved individual heterogeneity,
 \[
\begin{pmatrix}
\alpha_i\\ \beta_i\\ \gamma_i
\end{pmatrix}
\sim
\mathcal{N} \!\left(
\begin{pmatrix}
0\\1\\0
\end{pmatrix},
\begin{pmatrix}
1 & 0.5 & -0.5\\
0.5 & 1 & -0.8\\
-0.5 & -0.8 & 1
\end{pmatrix}
\right).
\]
The shocks $\varepsilon_{it}$ and $\nu_{it}$ are i.i.d. standard normals and independent of $(\alpha_i,\beta_i,\gamma_i)$.
Treatment is endogenous since $\gamma_i$ is correlated with both $\alpha_i$ and $\beta_i$. Units with a higher treatment propensity tend to have lower intercepts and smaller treatment responses.

\paragraph{Implementation.} The proposed estimator uses probit distribution regression. The outcome regressions use a natural cubic spline in treatment with five knots, and the quasi-stayer regressions use a cubic polynomial in $\Delta D$. Under random slopes, these specifications are working approximations rather than correctly specified DR models. We evaluate the structural functions at 21 equally spaced treatment values in $[-0.2, 1.2]$, which is the overlap of the central 60\% intervals of the two treatment distributions.

\paragraph{Quantile structural functions.} We first examine the estimation of quantile structural functions under selection and multidimensional unobserved heterogeneity. We estimate $\operatorname{QSF}_2(\tau,d)$ at $\tau\in\{0.25,0.50,0.75\}$ by inverting the estimated counterfactual CDF.

We compare our estimates with two alternatives.\footnote{\citet{arellano2012identifying} require more than two periods in models with a random intercept and slope, so their approach is not applicable in our two-period setting.} The first, labeled Naive DR, directly inverts the fitted $F_{Y_2\mid D_2}(\cdot\mid d)$ and ignores selection on unobservables. The second is the kernel estimator of \citet{ishihara2020identification}, which allows endogenous treatment but requires outcomes to be strictly monotone in a scalar unobservable common across treatment levels.

\begin{figure}[htbp]
\centering
\includegraphics[width=\textwidth]{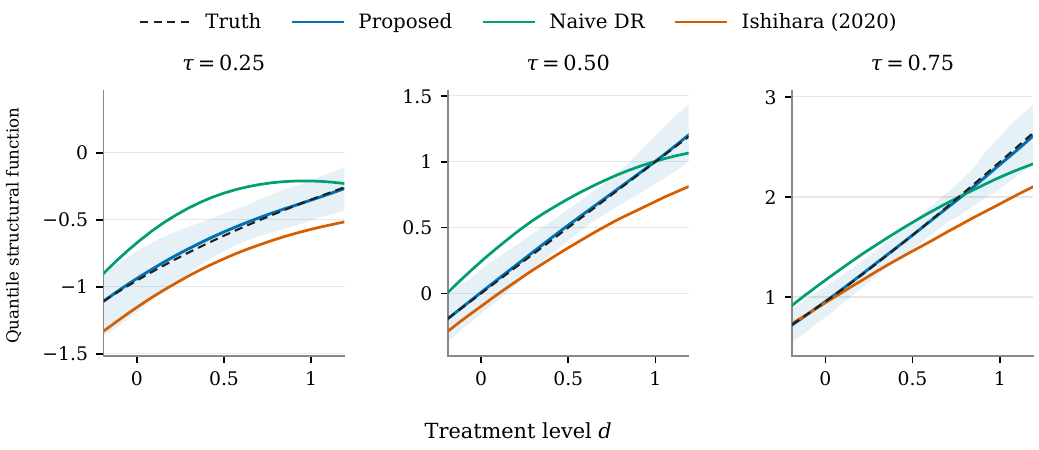}
\caption{$QSF_2(\tau,d)$ at $\tau\in\{0.25,0.5,0.75\}$.}
\label{fig:rc-qsf}
  \vspace{0.6em}
\begin{minipage}{\textwidth}\footnotesize
\textit{Notes:} Results are based on 500 Monte Carlo replications with $n=2000$. Solid curves show Monte Carlo means for the proposed estimator, Naive DR, and the kernel estimator of \citet{ishihara2020identification}. The shaded area represents the central 90\% range of the proposed estimator across replications. The dashed black curve shows the true quantile structural function,  $\operatorname{QSF}_2(\tau,d) =d+\Phi^{-1}(\tau)\sqrt{2+d+d^2}$.
\end{minipage}
\end{figure}

Figure~\ref{fig:rc-qsf} shows that our proposed estimator is close to the truth at all three quartiles. Naive DR is biased because units receiving higher doses have systematically different intercepts and returns. The kernel estimator of \citet{ishihara2020identification} also exhibits substantial bias because its scalar monotonicity assumption is violated. With random slopes, outcomes depend on unobservables $(\alpha_i,\beta_i,\varepsilon_{it})$ and generally cannot be represented as a function that is monotone in a scalar unobservable. To assess the role of random slopes, we also consider a fixed-slope design with $\beta_i=1$ for every unit in Appendix~\ref{appsubsec:simulation_linear}. In this design, $U_{it}=\alpha_i+\varepsilon_{it}$ is a scalar unobservable, and outcomes are strictly increasing in $U_{it}$. At $n=2000$, the RMS bias of Ishihara's kernel estimator falls to 0.08--0.11 across three quartiles, compared with 0.20--0.26 in the random-slope design.\footnote{Results for bias are based on the kernel estimator of \citet{ishihara2020identification}. Appendix~\ref{appsubsec:simulation_linear} instead compares Ishihara's parametric minimum-distance estimator with our estimator using linear probit DRs. Both use correctly specified models in the fixed-slope design.} Our estimator performs well in both designs.

\paragraph{Average partial effects.} 
We also consider the average partial effect, \[\mathbb{E}\left(\frac{\partial Y_{i2}(d)}{\partial d}\right) =\mathbb{E}[\beta_i]=1.\]  We compare our estimator with the two-way fixed effects estimator (TWFE) and the estimator of \citet{graham2012identification} (GP), both of which target the same parameter. Our estimator uses the slope between two endpoints of the estimated average structural function:
\[ \frac{\widehat{\operatorname{ASF}}_2(d_H)
      -\widehat{\operatorname{ASF}}_2(d_L)}
     {d_H-d_L}, \]
where $d_L$ and $d_H$ are the endpoints of the treatment evaluation grid. Since the ASF is linear with slope $\mathbb{E}[\beta_i]$, this estimator targets the average partial effect.

Table~\ref{tab:rc-slope} reports bias and RMSE for $n=500$, $1000$, and $2000$. Under the location-scale time effect, both TWFE and GP are misspecified. The TWFE estimate converges to $(1+s_1)/2=1.25$, yielding an asymptotic bias of $0.25$. GP also exhibits positive bias at all three sample sizes and has the largest RMSE. In contrast, the bias of our estimator decreases in magnitude from $-0.078$ at $n=500$ to $-0.029$ at $n=2000$. Its RMSE is similar to that of TWFE at $n = 500$ and smaller at larger sample sizes. We also consider a design with additive time effects ($s_1=1$) in Appendix~\ref{appsubsec:simulation_linear}. In this case, TWFE is unbiased and has the smallest RMSE at every sample size. Thus, allowing for nonadditive time effects comes at a cost in precision when time effects are additive.

\begin{table}[htbp]
\centering
\caption{Accuracy of estimated average partial effects}
\label{tab:rc-slope}
\begin{tabular}{lrrrrrr}
\toprule
& \multicolumn{2}{c}{$n=500$} & \multicolumn{2}{c}{$n=1000$} & \multicolumn{2}{c}{$n=2000$} \\
\cmidrule(lr){2-3}\cmidrule(lr){4-5}\cmidrule(lr){6-7}
Method & Bias & RMSE & Bias & RMSE & Bias & RMSE \\
\midrule
\addlinespace[5pt]
Proposed & $-$0.078 & 0.266 & $-$0.045 & 0.185 & $-$0.029 & 0.126 \\
GP & 0.126 & 0.474 & 0.066 & 0.417 & 0.072 & 0.304 \\
TWFE & 0.247 & 0.273 & 0.243 & 0.259 & 0.249 & 0.257 \\
\bottomrule
\end{tabular}
\par\vspace{7pt}
\begin{minipage}{\textwidth}\footnotesize
\textit{Notes:} Results are based on 500 Monte Carlo replications. GP denotes the estimator of \citet{graham2012identification}, which allows common intercept and slope shifts across periods. TWFE denotes the two-way fixed effects estimator. The proposed estimator is the slope between the two endpoints of the estimated ASF in period 2. The true average partial effect is 1. RMSE is the root mean squared error across replications.
\end{minipage}
\end{table}

Overall, the results show that our estimator can recover distributional treatment effects in the presence of endogenous treatment, multidimensional unobserved heterogeneity, and nonadditive time effects, whereas existing methods can be biased.

\section{Empirical Illustration}\label{sec:Applications}

Extreme heat is a major source of risk for agricultural production. \citet{schlenker2009nonlinear} document that corn yields respond nonlinearly to temperature, with average yields falling sharply when temperatures exceed $29^\circ$C. However, average effects capture only part of the production risk. We therefore apply our method to study how extreme heat affects both average yields and the distribution of yields across U.S. counties.

\paragraph{Data.} The analysis combines county-level corn yields, weather, and soil characteristics from the Agro-Climatic Data by County (ACDC) dataset \citep{yun2019agro}. To fit our two-period framework, we focus on 2007 and 2008. The outcome is log corn yield, measured in bushels per harvested acre. The treatment is cumulative degree-days above $29^\circ$C during the March--August growing season, which we refer to as extreme degree-days (EDD).\footnote{This measure is also referred to as growing degree-days (GDD) above $29^\circ$C in \citet{burke2016adaptation} and \citet{klosin2022estimating}.} It is defined as \[\mathrm{EDD}_{it}=\sum_{b>29}(b-29)E_{it}(b),\] where $E_{it}(b)$ is county $i$'s exposure to the temperature bin $b$ in year $t$, measured in equivalent days. EDD captures both the intensity and duration of extreme heat exposure and is measured in degree-days. The sample contains 1453 counties across 41 states.

\begin{figure}[!htbp]
\centering
\begin{subfigure}[t]{0.45\textwidth}
    \centering
    \includegraphics[width=\linewidth]{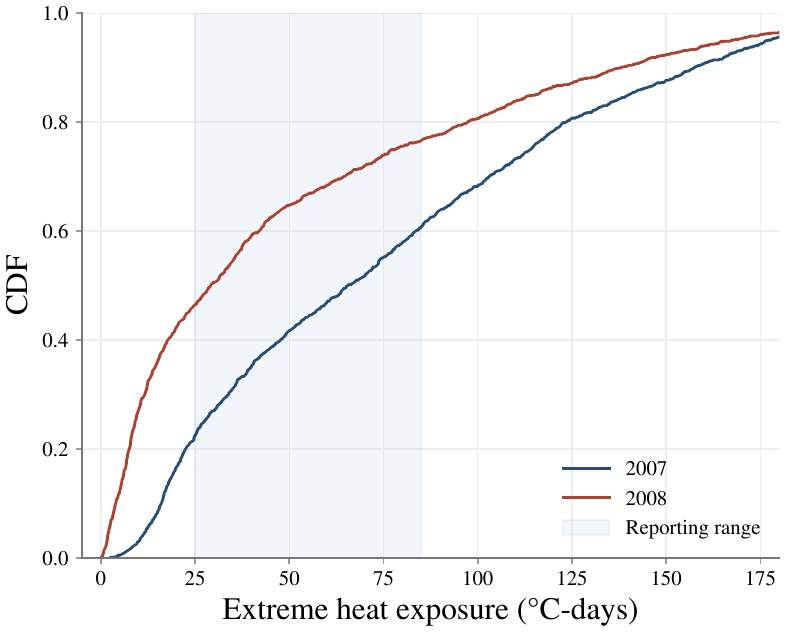}
    \caption{Treatment distributions in 2007 and 2008}
\end{subfigure}\hfill
\begin{subfigure}[t]{0.45\textwidth}
    \centering
    \includegraphics[width=\linewidth]{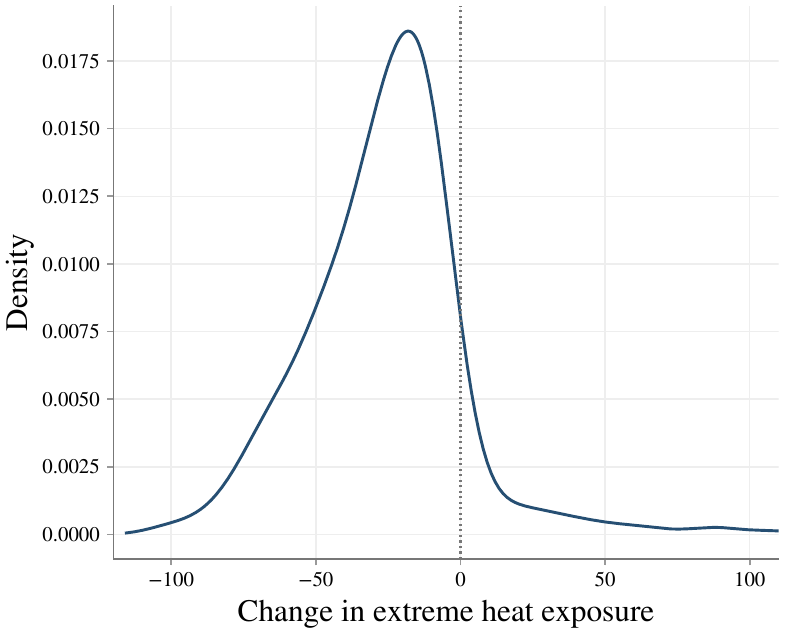}
    \caption{Density of treatment change $\Delta D$}
\end{subfigure}
\caption{Treatment-rank shifts and existence of quasi-stayers}
\label{fig:corn_variation}
\caption*{\footnotesize\textit{Notes:} Panel (a) shows treatment CDFs in two years. The shaded region marks the fixed dose range of 25--85 degree-days. Panel (b) shows a kernel density of $\Delta D_i=D_{i2}-D_{i1}$. The dashed vertical line marks zero.}
\end{figure}

Figure~\ref{fig:corn_variation} illustrates the identifying variation in 2007 and 2008. Panel (a) shows the treatment distributions in the two years. The distribution of extreme heat exposure shifted to the left from 2007 to 2008, with counties generally experiencing less extreme heat in 2008. As a result, over much of the common support, a given treatment level $d$ has different ranks in the two years. We focus on the exposure levels between $d_L=25$ and $d_H = 85$ degree-days. Within this range, there is sufficient variation in treatment ranks across periods.\footnote{Within this range, the percentile rank of a given exposure differs by at least 17.8 percentage points between 2007 and 2008.} Panel (b) shows the distribution of changes in treatment between two years. Zero lies in the support of this distribution, indicating the existence of quasi-stayers whose heat exposure changes little over time.\footnote{No county has exactly the same exposure in both years, and 82 counties change by less than $5\,^\circ$C-days.} We then rely on the presence of quasi-stayers to identify the common time trend.

For the main illustration, we implement the estimator without covariates. We estimate the outcome distribution by logistic distribution regressions that are quadratic in heat exposure. To estimate the common time trend, we fit separate logistic distribution regressions that are quadratic in exposure changes and evaluate them at zero change.  Appendix~\ref{appsec:empirical} considers alternative specifications and models with covariates, including soil water-holding capacity and precipitation.

\begin{figure}[!htbp]
\centering
\begin{subfigure}[t]{0.48\textwidth}
    \centering
    \includegraphics[width=\linewidth]{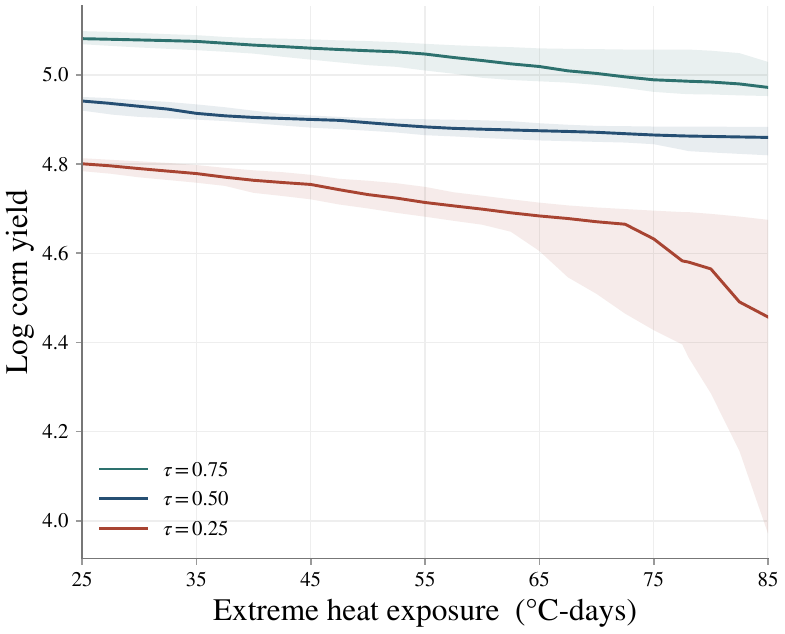}
    \caption{Quantile structural functions $QSF(\tau,d)$}
\end{subfigure}\hfill
\begin{subfigure}[t]{0.48\textwidth}
    \centering
    \includegraphics[width=\linewidth]{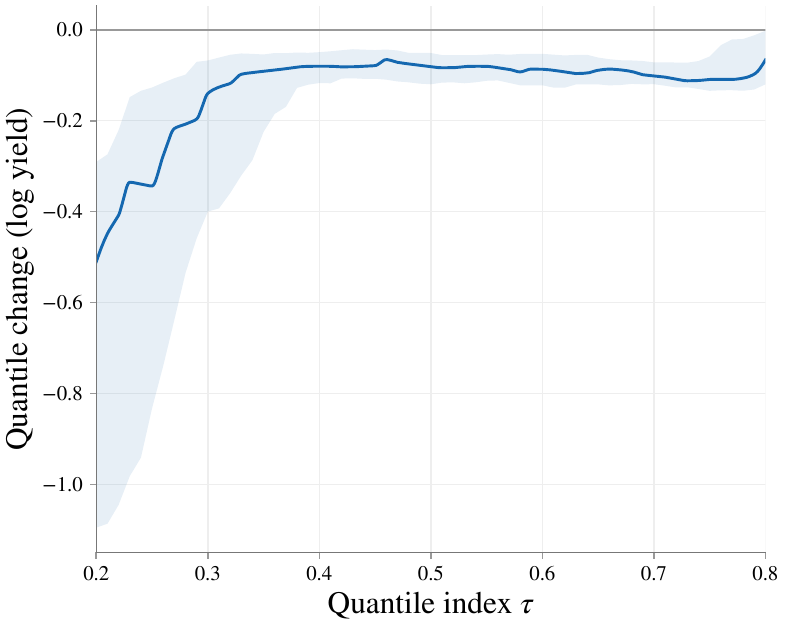}
    \caption{Quantile treatment effects $QTE(\tau,25,85)$}
\end{subfigure}
\caption{Quantile responses of corn yield to extreme heat in 2008}
\label{fig:corn_quantiles}
\caption*{\footnotesize\textit{Notes:} Panel (a) plots $QSF_{2008}(\tau,d)$ for $\tau\in\{0.25,0.50,0.75\}$ over $d\in[d_L,d_H]$. Panel (b) shows the high-minus-low quantile treatment effect $QTE_{2008}(\tau, d_L,d_H)\equiv QSF_{2008}(\tau,d_H)-QSF_{2008}(\tau,d_L)$ for $\tau\in[0.20,0.80]$, where $d_L=25$ and $d_H=85$. Shaded areas show 95\% pointwise confidence intervals based on 300 bootstrap resamples.}
\end{figure}

\paragraph{Results.}
Figure~\ref{fig:corn_quantiles}(a) shows the estimated quantile structural functions in 2008. All three quantiles decline with exposure. The 25th percentile declines sharply as extreme heat exposure increases, suggesting that the lower tail of the yield distribution is particularly sensitive to extreme heat. Figure~\ref{fig:corn_quantiles}(b) shows the corresponding quantile treatment effects of increasing exposure from 25 to 85 degree-days. The estimates are negative throughout and become larger in magnitude below the 30th percentile. At the 25th percentile, corn yield falls by 29.1\%,  compared with 7.8\% at the median and 10.3\% at the 75th percentile. All these effects are statistically significant at the $5\%$ level.

A question closer to climate projections is how yields would respond if each county experienced more heat than it actually did. We consider an increase of 20 degree-days relative to each county’s observed exposure in 2008. We restrict the sample to 843 counties with initial exposure between 5 and 65 degree-days, ensuring that counterfactual exposure falls within the identified range of 25--85 degree-days. We construct the counterfactual distribution by averaging the estimated yield distributions at each county's higher exposure level, conditional on its original exposure.

\begin{figure}[h]
\centering
\begin{subfigure}[t]{0.48\textwidth}
    \centering
    \includegraphics[width=\linewidth]{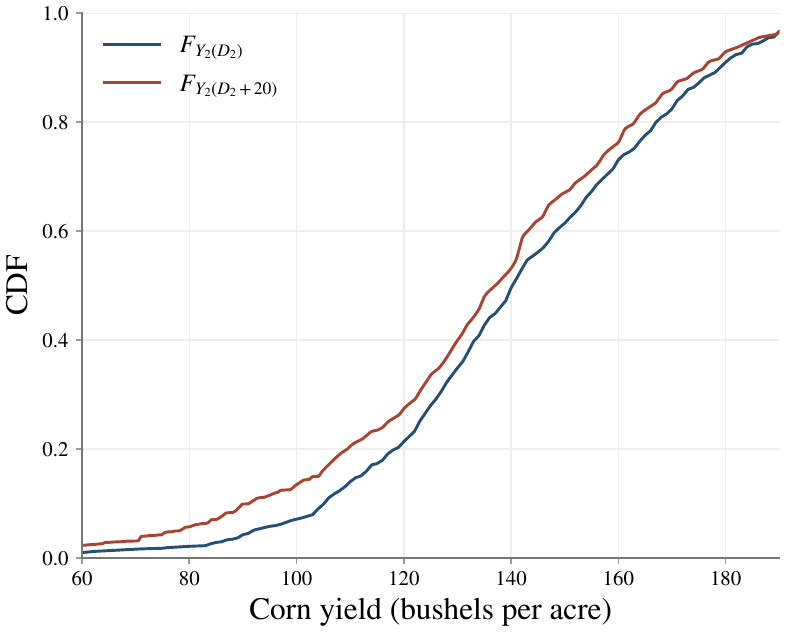}
    \caption{Observed and counterfactual distributions}
\end{subfigure}\hfill
\begin{subfigure}[t]{0.48\textwidth}
    \centering
    \includegraphics[width=\linewidth]{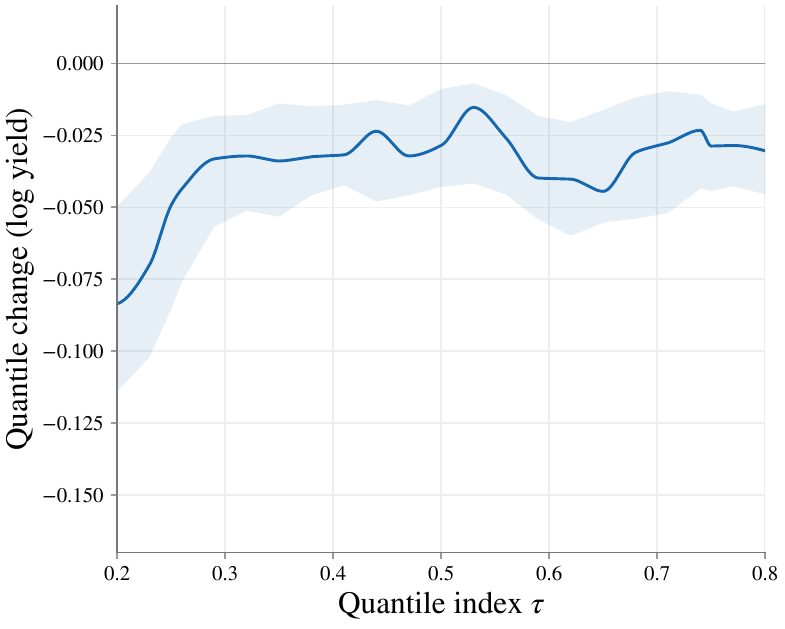}
    \caption{Quantile effects of 20 additional degree-days}
\end{subfigure}
\caption{Corn yields with 20 additional degree-days of extreme heat}
\label{fig:corn_conditional}
\caption*{\footnotesize\textit{Notes:}  Panel (a) compares the observed CDF with the estimated counterfactual CDF under an additional 20 degree-days. Panel (b) shows the corresponding differences in log-yield quantiles. Shaded areas show 95\% pointwise confidence intervals based on 300 bootstrap resamples.}
\end{figure}

Figure~\ref{fig:corn_conditional}(a) compares the observed and counterfactual yield distributions. An additional 20 degree-days shifts the distribution to the left, increasing the probability of low yields. For example, the probability that yield is at or below 100 bushels per acre rises from 7.1\% to 13.5\%, an increase of 6.4 percentage points. Panel (b) reports the corresponding quantile treatment effects. The estimates are negative throughout the plotted range, with larger declines at lower quantiles. Yields decline by 4.8\% at the 25th percentile and 2.8\% at both the median and the 75th percentile. The 95\% pointwise bootstrap confidence intervals exclude zero at all three quartiles. These results illustrate how additional heat affects the yield distribution and the risk of low yields across counties with different initial exposure levels.

Overall, these exercises illustrate how our method recovers counterfactual yield distributions both at fixed exposure levels and under increases relative to observed exposure, while allowing treatment to be correlated with unobserved county characteristics. The results highlight the importance of accounting for distributional effects beyond average effects.


\section{Concluding Remarks}\label{sec:Conclusions}
This paper extends the changes-in-changes framework to a continuous treatment in a two-period panel. Our identification strategy is rank-based, in the spirit of \citet{athey2006identification}. We first use units whose treatment barely changes to identify and remove the common time trend. We then use changes in treatment ranks across periods, together with restrictions on the dependence between potential outcomes and treatment, to recover counterfactual outcome distributions. This allows us to study average and distributional treatment effects for the full population.

We propose a semiparametric estimator based on distribution regression and establish the validity of bootstrap inference. We illustrate the method by studying the effects of extreme heat on corn yields in the U.S. The results suggest that greater heat exposure reduces corn yields, with larger declines in the lower tail of the yield distribution. 


Several limitations suggest directions for future work. First, identification relies on restrictions on the dependence between potential outcomes and treatment. A natural extension is to develop partial identification or sensitivity analysis under a more general dependence structure. Second, identification requires changes in treatment ranks across periods. Small rank shifts may lead to weak identification, making estimation and inference less precise. Developing inference methods robust to weak identification is another direction for future work.

\clearpage

\bibliographystyle{chicago}
\bibliography{Reference}

\clearpage

\appendix
\begin{appendix}

\setcounter{page}{1} 

\begin{center}
    \LARGE{Supplemental Appendix }

\end{center}

\section{Supplements to Identification}\label{appsec:ID}
\label{app:start}

\subsection{Proofs} \label{appsubsec:Proofs_ID}

\begin{proof}[Proof of Lemma \ref{lem:conditionalCDF_copula}]
Fix $t\in \{1,2\}$ and $d\in \interior(\calD_t)$,
\begin{align}\label{eq:per-t}
    F_{\widetilde{Y}_t\mid D_t}\big(y\mid d \big) &= F_{\widetilde{Y}_t(d)\mid D_t}\big(y\mid d \big) \nonumber \\
    & =   \frac{\frac{\partial}{\partial \delta}F_{\widetilde{Y}_t(d),D_t}(y,\delta)}{f_{D_t}(\delta)} \bigg|_{\delta=d}  \nonumber \\
    &= \frac{\frac{\partial}{\partial \delta}C_{\widetilde{Y}_{t}(d),D_t}\bigl(F_{\widetilde{Y}_{t}(d)}(y),F_{D_t}(\delta)\bigr)}{f_{D_t}(\delta)}  \bigg|_{\delta=d}   \nonumber  \\ 
    & = \frac{\partial_2 C_{\widetilde{Y}_{t}(d),D_t}\bigl(F_{\widetilde{Y}_{t}(d)}(y),F_{D_t}(\delta) \bigr)\cdot f_{D_t}(\delta)}{f_{D_t}(\delta)} \bigg|_{\delta=d} \nonumber  \\
    & = \partial_2 C_{\widetilde{Y}_{t}(d),D_t}\bigl(F_{\widetilde{Y}_{t}(d)}(y),F_{D_t}(d) \bigr)
\end{align}
where $C_{\widetilde{Y}_t(d),D_t}$ is the copula of
$(\widetilde{Y}_t(d),D_t)$ and $\partial_2$ denotes partial derivative with respect to the second argument. The first equality follows from consistency; the second from the definition of the conditional distribution, valid since $f_{D_t}$ is strictly positive on $\interior(\mathcal{D}_t)$ by Assumption~\ref{ass:regularity}(i); the third from Sklar's theorem; the fourth from the chain rule; and the last from evaluating at $\delta=d$ and canceling $f_{D_t}(d)$.

Finally, Assumption~\ref{ass:stationary} implies $F_{\widetilde{Y}_1(d)} = F_{\widetilde{Y}_2(d)} \equiv F_{\widetilde{Y}(d)}$, and Assumption~\ref{ass:copula_timeinvariant} gives
$C_{\widetilde{Y}_1(d),D_1} = C_{\widetilde{Y}_2(d),D_2} \equiv C_d$. Substituting $F_{\widetilde{Y}(d)}$ and $C_d$ 
into \eqref{eq:per-t} yields \eqref{eq:representation}.
\end{proof}

\begin{proof}[Proof of Proposition~\ref{prop:globalID}]
Write $\widetilde{\cal Y}_t\equiv \supp(\widetilde{Y}_t)$.
Fix $d\in \mathcal{D}^{\mathrm{id}}$ and $y\in (\inf \widetilde{\mathcal{Y}}_t,\sup \widetilde{\mathcal{Y}}_t)$, define \[q_t\equiv F_{\widetilde{Y}_t\mid D_t}(y\mid d),\quad v_t \equiv F_{D_t}(d),\] and let \[ u^*\equiv F_{\widetilde{Y}(d)}(y), \quad \theta^*\equiv\theta_d.\] By Assumption~\ref{ass:commonsupport}, the support of $\widetilde{Y}_t$ given $D_t=d$ equals $\widetilde{\cal Y}_t$, so $y\in (\inf \widetilde{\mathcal{Y}}_t,\sup \widetilde{\mathcal{Y}}_t)$ gives $q_t\in (0,1)$. Since $d\in \calD^{\mathrm{id}}$, $v_t\in (0,1)$ and $v_1\neq v_2$. By Lemma \ref{lem:conditionalCDF_copula}, the true pair $(u^*,\theta^*)$ solves
\begin{equation}\label{eq:system}
    q_t  = C(u \mid v_t;\theta), \qquad t=1,2,
\end{equation}
where $C(u\mid v;\theta)\equiv \frac{\partial}{\partial v} C(u,v;\theta)$. It remains to show that this solution is unique.

Suppose $(u',\theta')\in(0,1)\times\Theta_d$  also solves \eqref{eq:system}. If $\theta'=\theta^*$, then $C(u'\mid v_1;\theta^*) = C(u^*\mid v_1;\theta^*)$ and strict monotonicity of $u\mapsto C(u\mid v_1;\theta^*)$ implies $u'=u^*$. Suppose $\theta'\neq\theta^*$. Without loss of generality, let $\theta^*<\theta'$. For the fixed pair $(u^*,\theta^*)$, let $\tilde u(v)$ be the matching outcome rank under $\theta'$ defined by Assumption~\ref{ass:copula_oneparameter}(ii),
\[C\left(\tilde u(v)\mid v;\theta' \right)=C\left( u^*\mid v;\theta^* \right).\]
Since $(u',\theta')$ and $(u^*,\theta^*)$ solve \eqref{eq:system}, for $t=1,2,$
\[C(u'\mid v_t;\theta')=C(u^*\mid v_t;\theta^* )=C(\tilde u(v_t)\mid v_t;\theta' ). \]
By the strict monotonicity of $u\mapsto C(u\mid v_1;\theta')$, we have $\tilde u(v_1)=u'=\tilde u(v_2)$. Since $v_1\neq v_2$, it contradicts the strict monotonicity of $v\mapsto\widetilde u(v)$ in Assumption~\ref{ass:copula_oneparameter}(ii). Hence, $(u',\theta')=(u^*,\theta^*)$, and $F_{\widetilde{Y}(d)}(y)$ and $\theta_d$ are identified.

Finally, by the normalization $g_2(y)=y$, for $y\in (\inf \mathcal{Y}_2,\sup \mathcal{Y}_2) $, 
\[F_{Y_2(d)}(y)=F_{\widetilde{Y}(d)}(y),\]
and by the strict monotonicity of the identified $g_1$, for $y\in (\inf \mathcal{Y}_1,\sup \mathcal{Y}_1) $,
\[F_{Y_1(d)}(y)=\mathbb{P}\big(g_1(\widetilde{Y}_1(d))\leq y \big)=F_{\widetilde{Y}(d)}(g_1^{-1}(y)).\]
\end{proof}

\begin{proof}[Proof of Corollary~\ref{cor:Gaussian}]
We first verify Assumption~\ref{ass:copula_oneparameter} for the Gaussian copula. The Gaussian copula is defined by
    \[
    C^{\mathrm{G}}(u,v;\rho)
    \equiv
    \Phi_{2,\rho}\left(
    \Phi^{-1}(u),
    \Phi^{-1}(v)
    \right),
    \]
    where $\Phi$ denotes the standard normal CDF and
    $\Phi_{2,\rho}$ denotes the bivariate standard normal CDF with correlation coefficient $\rho\in (-1,1)$. Its  conditional copula is
\[
C(u\mid v;\rho) \equiv\frac{\partial}{\partial v}C^{G}(u,v;\rho)
=
\Phi\left(
\frac{\Phi^{-1}(u)-\rho\Phi^{-1}(v)}
{\sqrt{1-\rho^2}}
\right),
\qquad \rho\in(-1,1).
\]
For any $\rho<\rho'$, define $\widetilde u(v)$ by
\[
C(\widetilde u(v)\mid v;\rho')
=
C(u\mid v;\rho).
\]
Solving for $\widetilde u(v)$ yields
\[
\widetilde u(v)
=
\Phi\left(
a\Phi^{-1}(u)+b\Phi^{-1}(v)
\right),
\]
where
\[
a=\sqrt{\frac{1-\rho'^2}{1-\rho^2}},
\qquad
b=\sqrt{1-\rho'^2}
\left(
\frac{\rho'}{\sqrt{1-\rho'^2}}
-
\frac{\rho}{\sqrt{1-\rho^2}}
\right).
\]
Since $\rho\mapsto\rho/\sqrt{1-\rho^2}$ is
strictly increasing, we have
$b>0$ whenever $\rho'>\rho$.
Hence, $\widetilde u(v)$ is strictly increasing
in $v$, Assumption~\ref{ass:copula_oneparameter} holds. Therefore, by Proposition \ref{prop:globalID}, $F_{Y_t(d)}$ is identified.

Note that under the Gaussian copula,
\begin{equation}\label{eq:derivativeGC}
    \frac{\partial}{\partial v}C_{\widetilde{Y}_{t}(d),V_t}\bigl(u,v \bigr)=\frac{\partial}{\partial v}C_{\widetilde{Y}_{t}(d),D_t}\bigl(u,v \bigr)=\Phi\bigg( \frac{\Phi^{-1}(u)-\rho_{d,t}\Phi^{-1}(v)}{\sqrt{1-\rho_{d,t}^2}}\bigg)
\end{equation}
Assumptions \ref{ass:stationary} and \ref{ass:copula_timeinvariant} imply that  $F_{\widetilde{Y}_t(d)}(y)$  and $\rho_{d,t}$ are invariant across $t$, so write $\rho_d \equiv \rho_{d,t} $ and $F_{\widetilde{Y}(d)}(y)\equiv F_{\widetilde{Y}_t(d)}(y)$. Thus,
for each $y\in \interior(\supp(\widetilde{Y}_t))$ and $d\in \interior(\calD_1)\cap \interior (\calD_2)$,
Equations \eqref{eq:sys1}--\eqref{eq:sys2} can be written compactly as
\begin{equation}
\underbrace{\begin{pmatrix}
\Phi^{-1}\bigl(F_{\widetilde{Y}_{1}\mid D_{1}}(y\mid d)\bigr)\\[4pt]
\Phi^{-1}\bigl(F_{\widetilde{Y}_{2}\mid D_{2}}(y\mid d)\bigr)
\end{pmatrix}}_{\displaystyle \equiv\, z_{d,y}}
=
\underbrace{\begin{pmatrix}
1 & \Phi^{-1}\bigl(F_{D_{1}}(d)\bigr)\\[4pt]
1 & \Phi^{-1}\bigl(F_{D_{2}}(d)\bigr)
\end{pmatrix}}_{\displaystyle \equiv\, M_{d}}
\begin{pmatrix} a_{d,y}\\ b_{d}\end{pmatrix}.
\label{eq:system-matrix}
\end{equation}
where
\[a_{d,y}\equiv\frac{\Phi^{-1}\bigl(F_{\widetilde{Y}(d)}(y)\bigr)}{\sqrt{1-\rho_{d}^{2}}},\qquad b_{d}\equiv-\frac{\rho_{d}}{\sqrt{1-\rho_{d}^{2}}}.\]
$M_d$ is invertible if and only if $F_{D_{1}}(d)\neq F_{D_{2}}(d)$, i.e.\ the dose $d$ occupies distinct ranks in the period-1 and period-2 treatment distributions (strict monotonicity of $\Phi^{-1}$ makes the rank condition equivalent to the
determinant condition).  By definition of $\mathcal{D}^{\mathrm{id}}$, \eqref{eq:system-matrix} admits the unique solution
\begin{equation}
\begin{pmatrix} a_{d,y}\\ b_{d}\end{pmatrix}
= \frac{1}{\Phi^{-1}\bigl(F_{D_{2}}(d)\bigr)-\Phi^{-1}\bigl(F_{D_{1}}(d)\bigr)}
\begin{pmatrix}
\Phi^{-1}\bigl(F_{D_{2}}(d)\bigr) & -\Phi^{-1}\bigl(F_{D_{1}}(d)\bigr)\\[2pt]
-1 & 1
\end{pmatrix} z_{d,y},
\label{eq:system-inverse}
\end{equation}
which gives the closed-form expressions in \eqref{eq:a_dy}--\eqref{eq:b_d}.

Recovering $F_{\widetilde{Y}(d)}(y)$ from $a_{d,y}$ and $b_d$ via their definitions gives
\[F_{\widetilde{Y}(d)}(y)=\Phi\Big(\frac{a_{d,y}}{\sqrt{1+b_{d}^2}}\Big), \qquad d\in \mathcal{D}^{\mathrm{id}}\text{ and }y\in \mathcal{\widetilde{Y}}_t.\]

Finally, since $g_2$ is normalized to the identity and $g_1$ is strictly increasing, 
\[F_{Y_2(d)}(y) =  F_{\widetilde{Y}(d)}(y), \qquad
    F_{Y_1(d)}(y) =  F_{\widetilde{Y}(d)}\big(g^{-1}_1(y)\big).\]
\end{proof}

\begin{proof}[Proof of Proposition~\ref{prop:globalID_LGR}]
The argument follows the proof of Corollary~\ref{cor:Gaussian} closely, with the following modification.
 \begin{align*}
     F_{\widetilde{Y}_{t}\mid D_{t}}(y\mid d) & =	 \frac{\frac{\partial}{\partial \delta}F_{\widetilde{Y}_t(d),D_t}(y,\delta)}{f_{D_t}(\delta)} \bigg|_{\delta=d} \\
     & =  \frac{	\frac{\partial}{\partial \delta }C^{G}\left(F_{\widetilde{Y}_{t}(d)}(y),F_{D_t}(\delta);\rho_{\widetilde{Y}_{t}(d),D_{t}}(y,\delta)\right)}{f_{D_t}(\delta)} \bigg|_{\delta=d}\\
& = 	\frac{\partial}{\partial v} C^{G}\left(F_{\widetilde{Y}_{t}(d)}(y),v;\rho_{\widetilde{Y}_{t}(d),D_{t}}(y,d)\right) \bigg|_{v=F_{D_t}(d)} \\
	&  \ \hspace{0.1cm} + \frac{1}{f_{D_t}(\delta)} \frac{\partial}{\partial \rho }C^{G}\left(F_{\widetilde{Y}_{t}(d)}(y),F_{D_t}(\delta);\rho_{\widetilde{Y}_{t}(d),D_{t}}(y,\delta)\right)\frac{\partial}{\partial \delta}\rho_{\widetilde{Y}_{t}(d),D_{t}}(y,\delta)\bigg|_{\delta=d}\\
    & = \frac{\partial}{\partial v} C^{G}\left(F_{\widetilde{Y}_{t}(d)}(y),v;\rho_{\widetilde{Y}_{t}(d),D_{t}}(y,d)\right) \bigg|_{v=F_{D_t}(d)}
 \end{align*}
 where the third equality follows from the chain rule, and the fourth one follows from Assumption~\ref{ass:LGR}(ii).

By Assumption~\ref{ass:stationary}, the counterfactual distribution $F_{\widetilde{Y}_t(d)}(y)$ is common across $t$, write
$F_{\widetilde{Y}(d)}(y)\equiv F_{\widetilde Y_1(d)}(y)=F_{\widetilde Y_2(d)}(y)$. By Assumption~\ref{ass:LGR}(i), the local correlation is common across $t$ at $(y,d)$, write
$\rho_d(y)\equiv\rho_{\widetilde Y_{1}(d),D_{1}}(y,d)
=\rho_{\widetilde Y_{2}(d),D_{2}}(y,d)$. Then, by the Gaussian copula form,
\[\Phi^{-1}\big(F_{\widetilde Y_t\mid D_t}(y\mid d)\big)
=a_{d,y}+b_{d,y}\,\Phi^{-1}\big(F_{D_t}(d)\big),\qquad t=1,2,\]
where
\[a_{d,y}\equiv\frac{\Phi^{-1}\!\left(F_{\widetilde{Y}(d)}(y)\right)}{\sqrt{1-\rho_{d}(y)^{2}}},
\qquad
b_{d,y}\equiv-\frac{\rho_{d}(y)}{\sqrt{1-\rho_{d}(y)^{2}}}.\]
Since $F_{D_1}(d)\neq F_{D_2}(d)$ for $d\in\calD^{\mathrm{id}}$, the two-equation system identifies $(a_{d,y},b_{d,y})$, and hence $F_{\widetilde{Y}(d)}(y)$ and $\rho_d(y)$. Unlike the Gaussian case, $b_{d,y}$ may depend on $y$. Finally,
\[F_{Y_2(d)}(y)=F_{\widetilde{Y}(d)}(y),
\qquad
F_{Y_1(d)}(y)=F_{\widetilde{Y}(d)}\big(g_1^{-1}(y)\big),\]
which completes the proof.
\end{proof}

\begin{proof}[Proof of Proposition~\ref{prop:globalID_X}]
Fix $x\in\calX$ outside an $F_X$-null set and $d\in\calD^{\mathrm{id}}(x)$, so \\ 
$d\in\interior \left(\supp(D_1\mid X=x)\right)\cap\interior \left(\supp(D_2\mid X=x)\right) $ and
$F_{D_1\mid X}(d\mid x)\neq F_{D_2\mid X}(d\mid x)$.

Under Assumptions~\ref{ass:commontrend_X} and \ref{ass:stationary_X},
\[
\mathbb P(Y_2\le y\mid D_1=d,D_2=d,X=x)
=\mathbb P\big(Y_1\le g_1(y,x)\mid D_1=d,D_2=d,X=x\big).
\]
Since $g_1(\cdot,x)$ does not depend on $d$,
integrating both sides against $F_{D_1\mid\Delta D,X}(\cdot\mid 0,x)$ gives
\[\mathbb P(Y_2\le y\mid\Delta D=0,X=x)=\mathbb P(Y_1\le g_1(y,x)\mid\Delta D=0,X=x),\]
and by Assumption~\ref{ass:regularity_X}(iii), the covariate-specific trend is identified by
\begin{equation}\label{eq:timetrend_X}
g_1(y,x)=F_{Y_1\mid\Delta D,X}^{-1}\big(F_{Y_2\mid\Delta D,X}(y\mid 0,x)\mid 0,x\big), \qquad y\in \supp(Y_2\mid X=x).
\end{equation}
By consistency and monotonicity, the detrended conditional CDFs are identified,
\begin{align}
F_{\widetilde Y_1\mid D_1,X}(y\mid d,x)&=F_{Y_1\mid D_1,X}\big(g_1(y,x)\mid d,x\big),
   \label{eq:Q1_cov_def}\\
F_{\widetilde Y_2\mid D_2,X}(y\mid d,x)&=F_{Y_2\mid D_2,X}(y\mid d,x).
   \label{eq:Q2_cov_def}
\end{align}

By Assumption~\ref{ass:stationary_X}, integrating over $(D_1,D_2)\mid X=x$ gives $F_{\widetilde Y_1(d)\mid X}(\cdot\mid x)=F_{\widetilde Y_2(d)\mid X}(\cdot\mid x)\equiv F_{\widetilde{Y}(d)\mid X}(\cdot\mid x)$. By Lemma~\ref{lem:LGR} conditional on $X=x$, for each $t$
and $\delta$,
\[
F_{\widetilde Y_t(d),D_t\mid X}(y,\delta\mid x)
=\Phi_2\big(\, \alpha,\, \beta_t(\delta) ;\, \rho_t(y,\delta\mid x)\big),
\]
where $\alpha\equiv\Phi^{-1}\big(F_{\widetilde{Y}(d)\mid X}(y\mid x)\big)$, $
\beta_t(\delta)\equiv\Phi^{-1}\big(F_{D_t\mid X}(\delta\mid x)\big)$, and $\rho_t(y,\delta\mid x)\equiv\rho_{\widetilde Y_t(d),D_t\mid X}(y,\delta\mid x)$.
By consistency and $f_{D_t\mid X}(\cdot\mid x)>0$,
\[
F_{\widetilde Y_t\mid D_t,X}(y\mid d,x)
=\frac{\partial_\delta F_{\widetilde Y_t(d),D_t\mid X}(y,\delta\mid x)}
       {f_{D_t\mid X}(\delta\mid x)}\bigg|_{\delta=d}.
\]
Using $\partial_\beta\Phi_2(\alpha,\beta;\rho)
=\phi(\beta)\,\Phi\big(\tfrac{\alpha-\rho\beta}{\sqrt{1-\rho^2}}\big)$
and $\partial_\delta\beta_t(\delta)=f_{D_t\mid X}(\delta\mid x)/\phi(\beta_t(\delta))$,
the chain rule gives
\[
\partial_\delta F_{\widetilde Y_t(d),D_t\mid X}(y,\delta\mid x)
=f_{D_t\mid X}(\delta\mid x)\,
 \Phi\Big(\tfrac{\alpha-\rho_t(y,\delta\mid x)\beta_t(\delta)}
                 {\sqrt{1-\rho_t(y,\delta\mid x)^2}}\Big)
+\partial_\rho\Phi_2\big(\alpha,\beta_t(\delta);\rho_t(y,\delta\mid x)\big)\,
 \partial_\delta\rho_t(y,\delta\mid x).
\]
By Assumption~\ref{ass:copula_timeinvariant_X}, the local flatness implies  $\partial_\delta\rho_t(y,\delta\mid x)\big|_{\delta=d}=0$, so the second term vanishes; it is also invariant in $t$, so set $\rho_d(y\mid x)\equiv\rho_t(y,d\mid x)$. Dividing by
$f_{D_t\mid X}(d\mid x)$,
\begin{equation}\label{eq_pf:conditionalCDF_X}
    F_{\widetilde Y_t\mid D_t,X}(y\mid d,x)
=\Phi\left(\frac{\Phi^{-1}(F_{\widetilde{Y}(d)\mid X}(y\mid x))
      -\rho_d(y\mid x)\,\Phi^{-1}(F_{D_t\mid X}(d\mid x))}
     {\sqrt{1-\rho_d(y\mid x)^2}}\right),\quad t=1,2.
\end{equation}

Set $q_t(y,d,x)=\Phi^{-1}\big(F_{\widetilde Y_t\mid D_t,X}(y\mid d,x)\big)$ and
$z_t(d,x)=\Phi^{-1}\big(F_{D_t\mid X}(d\mid x)\big)$, both finite for
$y\in\big(\inf\calY_{t\mid X}(x),\sup\calY_{t\mid X}(x)\big)$ and $d$ interior.
Applying $\Phi^{-1}$ to \eqref{eq_pf:conditionalCDF_X} yields
\begin{equation}\label{eq:gaussian_system_X}
q_t(y,d,x)=a(y,d,x)+b(y,d,x)\,z_t(d,x),\qquad t=1,2,
\end{equation}
with $a=\Phi^{-1}(F_{\widetilde{Y}(d)\mid X}(y\mid x))/\sqrt{1-\rho_d(y\mid x)^2}$ and
$b=-\rho_d(y\mid x)/\sqrt{1-\rho_d(y\mid x)^2}$. Since $d\in\calD^{\mathrm{id}}(x)$
gives $z_1(d,x)\neq z_2(d,x)$, the system solves uniquely,
\begin{align}
a(y,d,x)&=\frac{q_1 z_2-q_2 z_1}{z_2-z_1},\label{eq:a_cov_pop}\\
b(y,d,x)&=\frac{q_2-q_1}{z_2-z_1},\label{eq:b_cov_pop}
\end{align}
and, using $\sqrt{1+b^2}=1/\sqrt{1-\rho_d^2}$,
\begin{equation}\label{eq:F_cov_pop}
F_{\widetilde{Y}(d)\mid X}(y\mid x)=\Phi\bigg(\frac{a(y,d,x)}{\sqrt{1+b(y,d,x)^2}}\bigg),
\qquad
\rho_d(y\mid x)=-\frac{b(y,d,x)}{\sqrt{1+b(y,d,x)^2}}.
\end{equation}
Finally, by $g_2(\cdot,x)=\mathrm{id}$ and strict monotonicity of $g_1(\cdot,x)$,
\[
F_{Y_2(d)\mid X}(y\mid x)=F_{\widetilde{Y}(d)\mid X}(y\mid x),
\qquad
F_{Y_1(d)\mid X}(y\mid x)=F_{\widetilde{Y}(d)\mid X}\big(g_1^{-1}(y,x)\mid x\big),
\]
where $g_1^{-1}(\cdot,x)$ inverts $y\mapsto g_1(y,x)$. 
\end{proof}



\subsection{Identification with Other Copulas}\label{appsubsec:othercopulas}
\paragraph{Farlie-Gumbel-Morgenstern (FGM) Copula}
We next consider the FGM copula as an analytically tractable alternative. The FGM copula is defined by
\begin{equation*}
    C(u,v;\rho) = uv\bigl[1 + \rho(1-u)(1-v)\bigr], \quad \rho \in [-1,1].
\end{equation*}
It is constructed by adding the interaction term $\rho u v (1-u)(1-v)$ to the independence copula $C(u,v)=uv$, so that dependence is introduced as a smooth perturbation around independence.\footnote{The FGM copula captures only weak dependence: the attainable range of Spearman's rank correlation is $[-1/3, 1/3]$, which limits its applicability when selection into treatment is strong.} Like the Gaussian copula, it is
indexed by a single parameter $\rho \in [-1,1]$, with $\rho = 0$
corresponding to independence. 
Its derivative with respect to the second argument is
\begin{equation}\label{eq:FGM_d}
    \partial_2 C(u,v;\rho) = u + \rho u(1-u)(1-2v).
\end{equation}
For each $d$ and $y$, write $u \equiv F_{\widetilde{Y}(d)}(y)$, $v_t \equiv F_{D_t}(d)$, and $q_t \equiv F_{\widetilde{Y}_t|D_t}(y \mid d)$. Substituting \eqref{eq:FGM_d} into \eqref{eq:sys1}--\eqref{eq:sys2},  we obtain
\begin{align}
    q_1 &= u + \rho_d\, u(1-u)(1 - 2v_1), \label{eq:fgm1}\\
    q_2 &= u + \rho_d\, u(1-u)(1 - 2v_2). \label{eq:fgm2}
\end{align}
Since $q_t$ is linear in $(1-2v_t)$, $u$ is given by 
\[u=\frac{q_2(1-2v_1)-q_1(1-2v_2)}{2(v_2-v_1)},\] provided \(v_2-v_1\neq 0\). Hence, \(F_{\widetilde{Y}(d)}(y)=u\) is identified, and the dependence parameter $\rho_d$ can be recovered from either equation.
The specification also yields testable implications: the recovered value $u$ must lie in (0,1), and the implied dependence parameter must satisfy $\rho_d\in[-1,1]$. Violation of either condition implies that the model is misspecified.

\subsection{Numerical Examples in Figure \ref{fig:nonGaussian_copula}}\label{appsubsec:numerical}

Let $\widetilde Y_t(d_0)\sim N(0,1)$ and $D_t\sim N(\mu_t,1)$, where $\mu_1=-0.7$, $\mu_2=0.7$, and $d_0=0$. Define the target treatment ranks $v_t^*=F_{D_t}(d_0)$ and the copula
\[
C(u,v)=C^G_{\rho_0}(u,v)+\eta A(u)\bar B(v),
\]
where $C_{\rho_0}^G$ is the Gaussian copula with parameter $\rho_0$, and 
\[
A(u)=u^2(1-u)^2(2u-1),\qquad
B(v)=\left[v(1-v)(v-v_1^*)(v-v_2^*)\right]^2,
\]
and $\bar B(v)=B(v)/M$ with $M=\max_{v\in[0,1]}|B'(v)|$. The normalization makes $\max_v|\bar B'(v)|=1$, so the magnitude of $\eta$ is easy to interpret. For any $(u,v)\in(0,1)^2$, define the local Gaussian correlation $\rho(u,v)$ by
\[
C(u,v)=C^G_{\rho(u,v)}(u,v).
\]

To verify that this is a valid copula, the boundary restrictions $A(0)=A(1)=B(0)=B(1)=0$ imply
$C(u,0)=C(0,v)=0$, $C(u,1)=u$, and $C(1,v)=v$. Its density is
\[
c(u,v)=c^G_{\rho_0}(u,v)+\eta A'(u)\bar B'(v).
\]
Thus, a necessary and sufficient condition for this smooth perturbation to be a copula is
$c(u,v)\geq0$ on $(0,1)^2$. Because $B(v_t^*)=0$,
\[
C(u,v_t^*)=C^G_{\rho_0}(u,v_t^*),
\]
and therefore $\rho_t(y,d_0)=\rho_0$ for every $y$ and both periods. Moreover, $B'(v_t^*)=0$, so the copula and the Gaussian benchmark also have the same derivative with respect to $v$ at each target rank. Implicit differentiation then gives
\[
\left.\frac{\partial}{\partial\delta}\rho_t(y,\delta)\right|_{\delta=d_0}=0.
\]
The restriction is local, so neither equality across periods nor flatness is imposed away
from the two evaluation ranks \(v_1^*\) and \(v_2^*\).

\section{Supplements to Estimation and Inference}\label{appsec:Inf_details}
This appendix provides the proofs for Theorems~\ref{thm:Inf_FCLT} and~\ref{thm:Inf_bootstrap}. Recall that our estimator is $\Psi(\widehat \eta)$, where $\Psi$ maps the first-stage objects into the counterfactual distributions. The argument first establishes a joint FCLT for $\widehat \eta$ (Lemma~\ref{lem:Inf_firststage}), then verifies the Hadamard differentiability of $\Psi$ (Lemma~\ref{lem:Inf_map}), and finally applies the functional delta method and its bootstrap analogue. 

\paragraph{Notation.} Let
$\eta_0=(H_1,H_2,F_{Y_1\mid D_1,X},F_{Y_2\mid D_2,X},F_{D_1\mid X},F_{D_2\mid X})$
collect the six conditional CDFs. We view them as bounded functions on the regions where they are estimated: $\calY_t^+\times\calX$ for $H_t$, $\calY_t^+\times\calD_0\times\calX$ for $F_{Y_t\mid D_t,X}$, and $\calD_0\times\calX$ for $F_{D_t\mid X}$. A perturbation of $\eta_0$ is $h_0=(h_1^H,h_2^H,h_1^Y,h_2^Y,h_1^D,h_2^D)$. Let
\[
m_t(y,d,x)\equiv F_{Y_t(d)\mid X}(y\mid x)
\]
denote the conditional counterfactual distribution, so $F_{Y_t(d)}(y)=\int m_t(y,d,x)\dd F_X(x)$ and $\widehat F_{Y_t(d)}(y)=\Pn\widehat m_t(y,d,\cdot)$, where $\Pn f=n^{-1}\sum_{i=1}^n f(X_i)$. As in \citet{chernozhukov2013inference}, we treat $F_X$ as the operator $f\mapsto\int f\dd F_X$ on a class \[\calF_X=\{m_t(y,d,\cdot):(y,d)\in \calT_t, \ t=1,2\}\cup \calR_X,\] where $\calR_X$ contains the indicators of all rectangles in $\mathbb{R}^{d_X}$. We write $\eta=(\eta_0,F_X)$ and $\widehat\eta=(\widehat\eta_0,\Pn)$.

\subsection{Joint first-stage limit theory}\label{subsec:Inf_firststage}

\begin{lemma}[Joint first-stage DR process]\label{lem:Inf_firststage}
Under Assumptions~\ref{ass:Inf_regions}--\ref{ass:Inf_smooth},
\begin{equation}\label{eq:app_Inf_firstFCLT}
    \sqrt n(\widehat\eta-\eta)
\weak \mathbb G_{\eta},
\end{equation}
in the product of the corresponding $\ell^\infty$ spaces, where $\mathbb G_{\eta}$ is a mean-zero Gaussian process with uniformly continuous paths. Conditional on the data, the nonparametric bootstrap satisfies
\begin{equation}\label{eq:app_Inf_firstboot}
\sqrt n(\widehat\eta^*-\widehat\eta)
\weakP \mathbb G_{\eta}.
\end{equation}

\end{lemma}

\begin{proof}
\textit{DR models.} Consider one of the six DR models and suppress its index $t$. Let
\[ I_i(y)=\ind\{Y_i\le y\},\qquad p_i(y)=\Lambda \left( P_i'\,\beta(y) \right). \]  The score of the binary-response log-likelihood at $\beta(y)$ is
\[
\dot\ell_i(y)
=P_i\,\frac{\dot\Lambda\bigl(P_i'\beta(y)\bigr)}{p_i(y)\bigl(1-p_i(y)\bigr)}
  \bigl(I_i(y)-p_i(y)\bigr),
\]
and $J(y)=\E\bigl[\dot\ell_i(y)\dot\ell_i(y)'\bigr]$ is the information matrix. By Assumptions~\ref{ass:Inf_regions}--\ref{ass:Inf_DR}, the model satisfies Condition~DR of \citet{chernozhukov2013inference}. Their Corollary~5.3 then gives the linear representation
\begin{equation}\label{eq:app_EI_DRIF}
\sqrt n\bigl(\widehat\beta(y)-\beta(y)\bigr)
=J(y)^{-1}\frac{1}{\sqrt n}\sum_{i=1}^n\dot\ell_i(y)+o_p(1),
\end{equation}
uniformly in $y$, where the scores $\{\dot\ell_i(y)\}$ form a Donsker class. The fitted CDF is $\widehat F(y\mid r)=\Lambda \left(P(r)'\widehat\beta(y) \right) $, where $P(r)$ is continuous, and hence bounded on the compact evaluation region. By the delta method,
\[
\sqrt n\bigl(\widehat F(y\mid r)-F(y\mid r)\bigr)
=\dot\Lambda\bigl(P(r)'\beta(y)\bigr)\,P(r)'
  \sqrt n\bigl(\widehat\beta(y)-\beta(y)\bigr)+o_p(1),
\]
uniformly over $(y,r)$ in that region.

\textit{Empirical distribution of $X$.} 
We treat $F_X$ as the functional $f\mapsto\int f\,dF_X$ on $\calF_X$, which contains the functions $m_t(y,d,\cdot)$ and the rectangle indicators, and we need to show that $\calF_X$ is Donsker.

The rectangle indicators form a VC class and are therefore Donsker. It remains to show that $m_t(y,d,x)$ is Lipschitz in $(y,d)$, uniformly in $x$. Since $m_t$ is a composition of several maps, we verify that each is Lipschitz on the relevant region.
\begin{enumerate}[label=(\arabic*), leftmargin=2em, itemsep=3pt]
\item $F_{Y_t\mid D_t,X}$ is Lipschitz in $y$ because it has a bounded density by Assumption~\ref{ass:Inf_DR}(ii), and Lipschitz in $d$ by Assumption~\ref{ass:Inf_smooth}(iv). $F_{D_t\mid X}$ is Lipschitz in $d$ because it has a bounded density by Assumption~\ref{ass:Inf_DR}(ii).
\item The time trend $g_1$ and its inverse are Lipschitz in $y$, since their derivatives are ratios of quasi-stayer densities, which are bounded above by Assumption~\ref{ass:Inf_DR}(ii) and away from zero by Assumption~\ref{ass:Inf_smooth}(i).
\item The normal CDF $\Phi$ is Lipschitz everywhere, and $\Phi^{-1}$ is Lipschitz on $[\kappa,1-\kappa]$, and Assumption~\ref{ass:Inf_smooth}(ii) keeps its arguments in this interval.
\item The map $(q_1,q_2,z_1,z_2)\mapsto(a,b)$ involves division by $z_2-z_1$, so it is Lipschitz on $\{|z_2-z_1|\ge c_z\}$, and Assumption~\ref{ass:Inf_smooth}(iii) keeps its arguments in this set.
\end{enumerate}

Since the class $m_t(y,d,\cdot)$ is Lipschitz in $(y,d)$ and the index set $\calT_t$ is bounded, the class $\{m_t(y,d,\cdot):(y,d)\in\calT_t\}$ is Donsker \citep[Theorem~2.7.11]{van1996weak}. Hence, $\calF_X$ is Donsker.

\textit{Joint convergence and bootstrap.}
The six score classes and $\calF_X$ are Donsker classes of functions of the same observation $W_i$. Since a finite union of Donsker classes is Donsker, the joint empirical process converges to a tight mean-zero Gaussian process with uniformly continuous paths. The component for $F_X$ is this empirical process indexed by $\calF_X$, while the components for the six fitted CDFs follow from the uniform linear representations and fitted-CDF expansions above. The continuous mapping theorem therefore yields \eqref{eq:app_Inf_firstFCLT}, and the limit $\mathbb G_\eta$ inherits uniformly continuous paths. The bootstrap result \eqref{eq:app_Inf_firstboot} follows in the same way from the bootstrap version of the linear representations \citep[Corollary~5.4]{chernozhukov2013inference}.
\end{proof}

\subsection{Differentiability of the Plug-in Map}\label{app:Inf_derivative}
We write $h_0=(h_1^H,h_2^H,h_1^Y,h_2^Y,h_1^D,h_2^D)$ for a perturbation of the six conditional CDFs, $h_X$ for a perturbation of $F_X$, and $f_t^H(y\mid x)\equiv f_{Y_t\mid \Delta D,X}(y\mid 0,x)$ for the density of $H_t(\cdot\mid x)$.

\begin{lemma}[Plug-in map]\label{lem:Inf_map}
Under Assumptions~\ref{ass:Inf_regions}--\ref{ass:Inf_smooth}, $\Psi$ is Hadamard differentiable at $\eta$, tangentially to perturbations $(h_0,h_X)$ in the support of $\mathbb G_\eta$. Its derivative is $\Psi'_\eta[h_0,h_X]=(\dot F_{Y_1(d)},\dot F_{Y_2(d)})$, where for $(y,d)\in\calT_t$,
\begin{equation}\label{eq:app_EI_marg}
\dot F_{Y_t(d)}(y)=\int \dot m_t(y,d,x)\dd F_X(x)+h_X\big[m_t(y,d,\cdot)\big],
\end{equation}
and $\dot m_t$ is given in \eqref{eq:app_EI_m2dot}--\eqref{eq:app_EI_m1dot} below.
\end{lemma}

\begin{proof}
We show that each step of the plug-in map is Hadamard differentiable, then combine them using the chain rule. The bounds in Assumption~\ref{ass:Inf_smooth} hold uniformly in $x$, so all statements below hold uniformly in $(y,d,x)$. By Assumption~\ref{ass:Inf_regions}(ii), the points $g_1(y,x)$ and $g_1^{-1}(y,x)$ lie in the interior of the regions where the corresponding CDFs are estimated, so small perturbations of these points stay within those regions.

\emph{Time trend.} The map $g_1(\cdot,x)=H_1^{-1}(H_2(\cdot\mid x)\mid x)$. Since $H_1(\cdot\mid x)$ has a uniformly continuous density bounded away from zero (Assumptions~\ref{ass:Inf_DR}(ii) and~\ref{ass:Inf_smooth}(i)), inversion and composition are Hadamard differentiable \citep[Lemmas~3.9.23 and~3.9.27]{van1996weak}. Differentiating $H_1(g_1(y,x)\mid x)=H_2(y\mid x)$ gives the derivative
\begin{equation}\label{eq:app_EI_gdot}
\dot g_1(y,x)=\frac{h_2^H(y\mid x)-h_1^H(g_1(y,x)\mid x)}{f_1^H(g_1(y,x)\mid x)}.
\end{equation}
Reversing the CDFs gives the derivative of the inverse, 
\begin{equation}\label{eq:app_EI_ginversedot}
\dot g_1^{-1}(s,x)=\frac{h_1^H(s\mid x)-h_2^H(g_1^{-1}(s,x)\mid x)}{f_2^H(g_1^{-1}(s,x)\mid x)}.
\end{equation}

\emph{Probit-index inversion.} Fix $(y,d,x)$ and suppress these arguments. Write
\[
q_1=\Phi^{-1}\bigl(F_{Y_1\mid D_1,X}(g_1\mid d,x)\bigr),\quad
q_2=\Phi^{-1}\bigl(F_{Y_2\mid D_2,X}(y\mid d,x)\bigr),\quad
z_t=\Phi^{-1}\bigl(F_{D_t\mid X}(d\mid x)\bigr)
\]
and $b=(q_2-q_1)/(z_2-z_1)$ and $a=q_1-bz_1$. A perturbation of $g_1$ changes the point at which $F_{Y_1\mid D_1,X}$ is evaluated in $q_1$. This is Hadamard differentiable since $F_{Y_1\mid D_1,X}$ has a uniformly continuous density (Assumption~\ref{ass:Inf_DR}(ii)). The other maps are smooth with bounded derivatives where they are evaluated: $\Phi^{-1}$ on $[\kappa,1-\kappa]$, $(q_1,q_2,z_1,z_2)\mapsto(a,b)$ on $\{|z_2-z_1|\ge c_z\}$ (Assumption~\ref{ass:Inf_smooth}(ii)--(iii)), and $\Phi$ everywhere. The chain rule gives
\begin{align}
&\dot q_1=\frac{h_1^Y(g_1\mid d,x)+f_{Y_1\mid D_1,X}(g_1\mid d,x)\,\dot g_1}{\phi(q_1)},
 \qquad
\dot q_2=\frac{h_2^Y}{\phi(q_2)},
 \qquad
\dot z_t=\frac{h_t^D}{\phi(z_t)},\label{eq:app_EI_scoresdot}\\
&\dot b=\frac{(\dot q_2-\dot q_1)-b(\dot z_2-\dot z_1)}{z_2-z_1},
 \qquad
\dot a=\dot q_1-z_1\dot b-b\dot z_1.
 \label{eq:app_EI_bdot}
\end{align}
Since $m_2=\Phi\big(a/\sqrt{1+b^2}\big)$,
\begin{equation}\label{eq:app_EI_m2dot}
\dot m_2(y,d,x)=\frac{\phi\big(a/\sqrt{1+b^2}\big)}{\sqrt{1+b^2}}
  \left\{\dot a-\frac{ab\,\dot b}{1+b^2}\right\}.
\end{equation}
For period~1, $m_1(y,d,x)=m_2(g_1^{-1}(y,x),d,x)$. We have
\begin{equation}\label{eq:app_EI_m1dot}
\dot m_1(y,d,x)=\dot m_2\big(g_1^{-1}(y,x),d,x\big)
 +f_{\widetilde Y(d)\mid X}\big(g_1^{-1}(y,x)\mid x\big)\,\dot g_1^{-1}(y,x),
\end{equation}
where $f_{\widetilde Y(d)\mid X}=\partial_y m_2$ is uniformly continuous by Assumptions~\ref{ass:Inf_DR}(ii) and~\ref{ass:Inf_smooth}(i)--(iii). All coefficients in \eqref{eq:app_EI_gdot}--\eqref{eq:app_EI_m1dot} are bounded and uniformly continuous, so $\dot m_t$ is uniformly continuous whenever $h_0$ is.

\emph{Averaging over covariates.} By \citet[Lemma~D.1]{chernozhukov2013inference}, the map \[(m_t,F_X)\mapsto\int m_t\dd F_X\] is Hadamard differentiable, with derivative 
\[(\dot m_t,h_X)\mapsto\int\dot m_t\dd F_X+h_X[m_t],\] tangentially to uniformly continuous $\dot m_t$ and to the paths of $\mathbb G_\eta$.

Combining the three steps gives \eqref{eq:app_EI_marg}.
\end{proof}

\subsection{Proof of the Main Asymptotic Results}\label{app:Inf_proofFCLT}

\begin{proof}[Proof of Theorem~\ref{thm:Inf_FCLT}]

By Lemma~\ref {lem:Inf_firststage}, $\sqrt{n}(\widehat \eta -\eta)\weak \mathbb{G}_\eta$, and by Lemma~\ref{lem:Inf_map}, $\Psi$ is Hadamard differentiable at $\eta$ tangentially to the support of $\mathbb{G}_\eta$. The functional delta method gives
\[
\sqrt n\big(\Psi(\widehat\eta)-\Psi(\eta)\big)
=
\Psi'_\eta
\left[
\sqrt n(\widehat\eta-\eta)
\right]
+o_p(1)
\weak
\Psi'_\eta[\mathbb G_\eta].
\]
This establishes \eqref{eq:Inf_FCLT}. Since $\Psi'_\eta$ is continuous and linear, the limit is a tight mean-zero Gaussian process. Its paths are uniformly continuous because $\Psi'_\eta$ maps uniformly continuous perturbations to uniformly continuous functions (Lemma~\ref{lem:Inf_map}).

Finally, we may rearrange the estimated quasi-stayer CDF $\widehat H_t$ to enforce monotonicity before inversion. Under Assumptions~\ref{ass:Inf_DR}(ii) and~\ref{ass:Inf_smooth}(i), the population CDF $H_t$ are continuously differentiable, with densities uniformly bounded away from zero on the relevant inversion regions.  By \citet[Corollaries~1 and~3]{chernozhukov2010quantile}, rearrangement is first-order equivalent to the original estimator and therefore does not affect the limiting process derived above.
\end{proof}

\begin{proof}[Proof of Corollary~\ref{cor:Inf_functionals}]
The $\varepsilon$-margin ensures that the relevant quantiles lie in the interior of $\calY_{t,0}$. Since $f_{Y_t(d)}(y)$ is continuous in $(y,d)$ and uniformly bounded away from zero on this region, the quantile map $F\mapsto F^{-1}$ is Hadamard differentiable, with derivative
\[
h\mapsto
-\frac{h(F^{-1}(\tau))}{f(F^{-1}(\tau))}.
\]
Applying the functional delta method to Theorem~\ref{thm:Inf_FCLT} yields \eqref{eq:EI_QSF_limit} uniformly over the relevant quantile and treatment regions. The QTE result then follows because taking differences of the QSF process at two treatment levels is a continuous linear map.
\end{proof}

\begin{proof}[Proof of Theorem~\ref{thm:Inf_bootstrap}]
Lemma~\ref{lem:Inf_firststage} gives, conditional on the data,
\[
\sqrt n(\widehat\eta^*-\widehat\eta)\weakP\mathbb G_\eta.
\]
The same differentiable map $\Psi$ is applied to the original and bootstrap samples. The bootstrap functional delta method and Lemma~\ref{lem:Inf_map} imply
\[
\sqrt n \left(\Psi(\widehat\eta^*)-\Psi(\widehat\eta)\right)
\weakP\Psi'_\eta[\mathbb G_\eta]
=(\ZZ_1,\ZZ_2),
\]
which gives \eqref{eq:Inf_bootFCLT}. Applying the bootstrap delta method to the inverse-CDF operator gives the QSF result. For studentized confidence bands, uniform bootstrap convergence and the corresponding quantile regularity conditions imply consistency of the rescaled bootstrap interquartile range. Under the positive bound on the limiting standard deviation stated after Algorithm~\ref{alg:Inf_bands}, and assuming continuity of the limiting studentized supremum distribution at the critical value,  the bands have asymptotic correct coverage, following the standard studentization argument of \citet[Remark~3.2]{chernozhukov2013inference}.
\end{proof}

\subsection{Inference for the Average Structural Function}\label{appsubsec:ASF}
The ASF requires integration over the entire real line, but Theorem~\ref{thm:Inf_FCLT} establishes convergence only on compact outcome regions. We therefore impose an additional tail condition.

\begin{proposition}[Average structural function]
For $t\in\{1,2\}$, suppose Assumptions~\ref{ass:Inf_regions}--\ref{ass:Inf_smooth} hold on every compact outcome region, $\sup_{d\in\calD_0} \mathbb{E}|Y_t(d)|<\infty$, and for every
$\varepsilon>0$,
\begin{equation} \label{eq:Inf_ASF_tail}
\lim_{M\to\infty}\limsup_{n\to\infty}
\mathbb{P}\left(
\sqrt n
\sup_{d\in\calD_0}
\int_{|y|>M}
\left|
\widehat F_{Y_t(d)}(y)-F_{Y_t(d)}(y)
\right|
\dd y
>
\varepsilon
\right)
=0.
\end{equation}
Then, 
\begin{equation}\label{eq:Inf_ASF_limit}
    \sqrt n
\left\{
\widehat\asf_t(d)-\asf_t(d)
\right\}
\weak
-\int_{\mathbb R}\ZZ_t(y,d)\,\dd y, \quad \text{ in }\ell^\infty(\calD_0).
\end{equation}

\end{proposition}

Condition~\eqref{eq:Inf_ASF_tail} is a high-level condition, and it requires estimation error outside compact outcome regions to be asymptotically negligible at the $\sqrt n$ scale.

\begin{proof}
Write
\[
\mathbb X_n(d)
=-\int_{\mathbb R}\sqrt n
\left\{\widehat F_{Y_t(d)}(y)-F_{Y_t(d)}(y)\right\}\dd y,
\]
and let $\mathbb X_{n,M}$ denote the integral restricted to $[-M,M]$. For each fixed $M$, integration is a continuous linear map on the space of bounded functions over $[-M,M]\times\calD_0$. Thus, by Theorem~\ref{thm:Inf_FCLT} and the continuous mapping theorem,
\[
\mathbb X_{n,M}\weak
\mathbb X_M,\qquad
\mathbb X_M(d)=-\int_{-M}^M\ZZ_t(y,d)\dd y,\quad \text{ in } \ell^\infty(\calD_0).
\]

We next show that the tails of the limiting process are negligible. For fixed $K>M$, the map
$h\mapsto
\sup_{d\in\calD_0}\int_{M<|y|\le K}|h(y,d)|\dd y$
is continuous under the supremum norm. Hence, Theorem~\ref{thm:Inf_FCLT} and the continuous mapping theorem imply 
\[
\sqrt n\sup_{d\in\calD_0}
\int_{M<|y|\leq K}
\left|\widehat F_{Y_t(d)}(y)-F_{Y_t(d)}(y)\right|
\dd y \weak
\sup_{d\in\calD_0}
\int_{M<|y|\le K}|\ZZ_t(y,d)|\dd y.
\]
By the Portmanteau theorem, for every $\varepsilon>0$,
\[
\begin{aligned}
&\mathbb P\left(
\sup_{d\in\calD_0}
\int_{M<|y|\le K}|\ZZ_t(y,d)|\dd y
>\varepsilon\right)\\
&\quad\le
\liminf_{n\to\infty}
\mathbb P\left(
\sqrt n\sup_{d\in\calD_0}
\int_{|y|>M}
\left|\widehat F_{Y_t(d)}(y)-F_{Y_t(d)}(y)\right|
\dd y>\varepsilon\right).
\end{aligned}
\]
Letting $K\to\infty$, and then $M\to\infty$, condition~\eqref{eq:Inf_ASF_tail} yields
\[
\lim_{M\to\infty}
\mathbb P\left(
\sup_{d\in\calD_0}
\int_{|y|>M}|\ZZ_t(y,d)|\dd y
>\varepsilon\right)=0.
\]
Since the tail integrals are nonincreasing in $M$, they converge to zero almost surely. Consequently, $\mathbb X_M$ converges almost surely in $\ell^\infty(\calD_0)$ to
\[
\mathbb X(d)=-\int_{\mathbb R}\ZZ_t(y,d)\dd y.
\]
Finally, by the triangle inequality,
\[
\sup_{d\in\calD_0}|\mathbb X_n(d)-\mathbb X_{n,M}(d)|
\le
\sqrt n\sup_{d\in\calD_0}
\int_{|y|>M}
\left|\widehat F_{Y_t(d)}(y)-F_{Y_t(d)}(y)\right|\dd y.
\]
Condition \eqref{eq:Inf_ASF_tail} implies that this difference is asymptotically negligible as $M\to\infty$. By the approximation theorem \citep[Theorem~3.2]{billingsley1999convergence}, $\mathbb X_n\weak\mathbb X$, which establishes \eqref{eq:Inf_ASF_limit}.
\end{proof}

\section{Supplements to Simulation}\label{appsec:simulation}
\subsection{Linear random coefficient model: additional results}\label{appsubsec:simulation_linear}

\paragraph{Scalar heterogeneity.} We first set $\beta_i=1$, leaving other features of the main design unchanged. The outcome then depends on the scalar unobservable $\alpha_i+\varepsilon_{it}$. For the proposed estimator, we use linear probit distribution regressions: the outcome regressions include an intercept and $D_{it}$, and the quasi-stayer regressions include an intercept and $\Delta D_i$. These DR models are correctly specified under this DGP. We compare the proposed estimator with the parametric minimum-distance estimator of \citet{ishihara2020identification}, using a correctly specified linear structural function.

Table~\ref{tab:rc-scalar} reports accuracy for quantile structural functions. Both estimators have small bias, and their RMSEs decline with sample size. Their performance is very similar, with Ishihara's estimator generally achieving slightly lower RMSE.

\begin{table}[htbp]
\centering
\caption{Accuracy of estimated quantile structural functions}
\label{tab:rc-scalar}
\small
\begin{tabular}{llrrrrrr}
\toprule
& & \multicolumn{2}{c}{$\tau=0.25$}
  & \multicolumn{2}{c}{$\tau=0.50$}
  & \multicolumn{2}{c}{$\tau=0.75$} \\
\cmidrule(lr){3-4}\cmidrule(lr){5-6}\cmidrule(lr){7-8}
$n$ & Method & RMS bias & RMSE & RMS bias & RMSE
    & RMS bias & RMSE \\
\midrule
500
& Proposed       & 0.006 & 0.121 & 0.002 & 0.096 & 0.003 & 0.102 \\
& Ishihara & 0.018 & 0.110 & 0.012 & 0.097 & 0.007 & 0.094 \\
\addlinespace
1,000
& Proposed       & 0.005 & 0.090 & 0.002 & 0.072 & 0.002 & 0.074 \\
& Ishihara & 0.004 & 0.076 & 0.001 & 0.067 & 0.001 & 0.067 \\
\addlinespace
2,000
& Proposed       & 0.001 & 0.062 & 0.001 & 0.050 & 0.003 & 0.050 \\
& Ishihara & 0.003 & 0.053 & 0.001 & 0.046 & 0.005 & 0.047 \\
\bottomrule
\end{tabular}
\par\vspace{6pt}
\begin{minipage}{\textwidth}\footnotesize
\textit{Notes:} Results are based on 500 Monte Carlo replications. Proposed uses correctly specified linear probit distribution regressions. Ishihara denotes the parametric minimum-distance estimator of \citet{ishihara2020identification}, using a correctly specified linear structural function. 
RMS bias is the root mean squared Monte Carlo bias across doses. RMSE is the root mean squared estimation error across doses and replications.

\end{minipage}
\end{table}

\paragraph{Additive time effects.}
We retain random slopes $\beta_i$ but set $s_1=1$, so that the time effect is additive. In this benchmark, TWFE and GP can recover the average partial effect $\mathbb{E}(\beta_i)$.

Table~\ref{tab:rc-additive} shows that TWFE and GP have little bias, with TWFE achieving the lowest RMSE. The proposed estimator's bias and RMSE decrease with sample size, and its
RMSE is lower than that of GP at all three sample sizes.

\begin{table}[htbp]
\centering
\caption{Accuracy of estimated average partial effect}
\label{tab:rc-additive}
\begin{tabular}{lrrrrrr}
\toprule
& \multicolumn{2}{c}{$n=500$}
& \multicolumn{2}{c}{$n=1000$}
& \multicolumn{2}{c}{$n=2000$} \\
\cmidrule(lr){2-3}\cmidrule(lr){4-5}\cmidrule(lr){6-7}
Method & Bias & RMSE & Bias & RMSE & Bias & RMSE \\
\midrule
Proposed
& $-$0.078 & 0.266 & $-$0.045 & 0.185 & $-$0.029 & 0.126 \\
GP
& 0.005 & 0.285 & $-$0.006 & 0.237 & 0.009 & 0.173 \\
TWFE
& $-$0.004 & 0.090 & $-$0.003 & 0.069 & $-$0.001 & 0.047 \\
\bottomrule
\end{tabular}
\par\vspace{6pt}
\begin{minipage}{\textwidth}\footnotesize
\textit{Notes:} Results are based on 500 Monte Carlo replications. GP denotes the estimator of \citet{graham2012identification}, which allows common intercept and slope shifts across periods. TWFE denotes the two-way fixed effects estimator. The proposed estimator is the slope between the two endpoints of the estimated ASF in period 2. The true average partial effect is 1.
\end{minipage}
\end{table}

\subsection{Nonlinear model with covariates}\label{appsubsec:simulation_nonlinear}

This section examines estimation accuracy and bootstrap coverage in three nonlinear designs with observed covariates. The designs differ in slope heterogeneity and the copula between potential outcomes and treatment.

\paragraph{Data generating process.} Units are i.i.d. and observed in two periods $t\in\{1,2\}$. Potential outcomes and treatments are generated by
\begin{align*}
Y_{i1}(d)= &\ \Phi\left( \frac{1+X_i+2U_{i1}(d)}{3}  \right), \quad  
Y_{i2}(d)=  \Phi\left( \frac{ U_{i2}(d)}{3} \right),\\
 U_{it}(d) = &\ \alpha_i+\beta_i\,d + X_i + \varepsilon_{it},\\
    D_{it}= &\ \eta_t+\gamma_i+X_i+\nu_{it}
\end{align*}
where $(\eta_1,\eta_2)=(-0.5,0.5)$ are deterministic time effects, $(\alpha_i,\beta_i,\gamma_i)$ are latent individual-specific effects, and $X_i\sim \calU(-1,1)$ is an observed baseline covariate. The idiosyncratic shocks $\varepsilon_{it}$ and $\nu_{it}$ are mutually independent standard normal variables, independent of $X_i$ and $(\alpha_i,\beta_i,\gamma_i)$. $\Phi$ denotes the standard normal CDF. The observed outcome $Y_{it}=Y_{it}(D_{it})$.

In this model, the detrended potential outcome and the period-1 time transformation are $$\widetilde{Y}_{it}(d)=\Phi\left( \frac{U_{it}(d)}{3} \right),\quad g_1(y,X_i)=\Phi\left(\frac{1+X_i+6\Phi^{-1}(y)}{3} \right).$$

\noindent\emph{DGP 1}: Deterministic slope $\beta_i$ and Gaussian copula. Set $\beta_i=1$, and \[
\begin{pmatrix}
\alpha_i\\ \gamma_i
\end{pmatrix}
\sim
\mathcal{N}\left(
\begin{pmatrix}
0\\ 0
\end{pmatrix}
,
\begin{pmatrix}
1 &  0.5\\
0.5 & 1
\end{pmatrix}
\right).
\]

\noindent\emph{DGP 2}: Correlated random slope $\beta_i$ and Gaussian copula.
\[
\begin{pmatrix}
\alpha_i\\ \beta_i\\ \gamma_i
\end{pmatrix}
\sim
\mathcal{N}\left(
\begin{pmatrix}
0\\ 1\\ 0
\end{pmatrix}
,
\begin{pmatrix}
1 & 0.25 & 0.5\\
0.25 & 0.25 & 0.25\\
0.5 & 0.25 & 1
\end{pmatrix}
\right).
\]

\noindent\emph{DGP 3}: Deterministic slope $\beta_i$ and Student-t copula. Set $\beta_i=1$, and replace $\alpha_i+\varepsilon_{it}$ and $\gamma_i+\nu_{it}$ by $q_i(\alpha_i+\varepsilon_{it})$ and $q_i(\gamma_i+\nu_{it})$, respectively, where
\[
q_i(z)=\sqrt{2}\,\Phi^{-1}\!\left[
F_5\!\left(\frac{z}{\sqrt{2W_i}}\right)\right], \qquad W_i\sim\chi_5^2/5,
\]
where $F_5$ is the Student-$t$ CDF with five degrees of freedom, and $\chi_5^2$ denotes the chi-square distribution with five degrees of freedom.

All three designs have the same marginal treatment distributions. DGPs 1 and 3 also have the same marginal distributions of potential outcomes at each dose, but different copulas. DGPs 1 and 2 satisfy all identifying assumptions, whereas DGP 3 violates the one-parameter copula restriction.


\paragraph{Implementation.}
We use the same linear-index probit distribution regressions (DRs) in all three
designs, with basis functions $S_t(\delta,x)=(1,\delta,x)'$, $P_t(d,x)=(1,d,x)'$, and $R_t(x)=(1,x)'$, for the quasi-stayer, outcome, and treatment models, respectively, where $\delta$ denotes a generic value of $\Delta D=D_2-D_1$. All three DR models are correctly specified in DGP 1.
In DGPs 2 and 3, the outcome and quasi-stayer DRs are generally misspecified, while the treatment model remains correctly specified.

For $n\in\{200,500,1000\}$, we evaluate $ASF_2(d)$ and $QSF_2(\tau,d)$ at 30 equally spaced doses and $\tau\in\{0.25,0.50,0.75\}$. Estimation accuracy is evaluated using 500 Monte Carlo replications. Coverage is evaluated using 300 replications, with 299 bootstrap draws in each replication.

\paragraph{RMSE and Bias.}
Table~\ref{tab:copula-accuracy} reports root mean squared error (RMSE) and root mean squared bias (RMS bias) for the proposed estimator. RMSE declines with sample size across all designs and targets. DGP 2 has higher bias and RMSE than DGP 1, particularly for the median and upper quartile. At $n=1000$, the RMS biases for the median and upper quartile in DGP 2 are $0.0079$ and $0.0100$, compared with $0.0010$ and $0.0004$ in DGP 1. This suggests that misspecification of the working DR models introduces additional bias. More flexible specifications may help reduce it.

DGP 3 has higher RMS bias than DGP 1 but similar RMSE. RMS bias decreases with sample size for the mean, lower quartile, and median, but remains around $0.003$ for the upper quartile. At $n=1000$, the difference in RMSE is less than $0.001$ for every target. These results suggest that the departure from Gaussian dependence has only a modest effect on RMSE in this design, although some bias remains.

\begin{table}[htbp]
\centering
\caption{Accuracy of estimated average and quantile structural functions}
\label{tab:copula-accuracy}
\small
\setlength{\tabcolsep}{4.5pt}
\renewcommand{\arraystretch}{1.14}
\begin{tabular}{rrrrrrrrr}
\toprule
 & \multicolumn{2}{c}{Mean} & \multicolumn{2}{c}{$\tau=0.25$} & \multicolumn{2}{c}{$\tau=0.50$} & \multicolumn{2}{c}{$\tau=0.75$} \\
\cmidrule(lr){2-3}\cmidrule(lr){4-5}\cmidrule(lr){6-7}\cmidrule(lr){8-9}
$n$ & RMS bias & RMSE & RMS bias & RMSE & RMS bias & RMSE & RMS bias & RMSE \\
\midrule
\multicolumn{9}{l}{\textit{Panel A: DGP 1 (Gaussian copula, deterministic slope)}} \\[1pt]
200 & 0.0044 & 0.0270 & 0.0138 & 0.0563 & 0.0043 & 0.0368 & 0.0026 & 0.0336 \\
500 & 0.0021 & 0.0170 & 0.0049 & 0.0339 & 0.0014 & 0.0211 & 0.0022 & 0.0192 \\
1000 & 0.0020 & 0.0119 & 0.0042 & 0.0245 & 0.0010 & 0.0147 & 0.0004 & 0.0133 \\
\addlinespace[3pt]
\midrule
\multicolumn{9}{l}{\textit{Panel B: DGP 2 (Gaussian copula, correlated random slope)}} \\ [1pt]
200 & 0.0064 & 0.0300 & 0.0110 & 0.0600 & 0.0114 & 0.0430 & 0.0106 & 0.0362 \\
500 & 0.0056 & 0.0192 & 0.0040 & 0.0359 & 0.0073 & 0.0255 & 0.0124 & 0.0242 \\
1000 & 0.0044 & 0.0134 & 0.0037 & 0.0250 & 0.0079 & 0.0182 & 0.0100 & 0.0178 \\
\addlinespace[3pt]
\midrule
\multicolumn{9}{l}{\textit{Panel C: DGP 3 (Student $t_5$ copula, deterministic slope)}} \\[1pt]
200 & 0.0069 & 0.0284 & 0.0157 & 0.0562 & 0.0085 & 0.0386 & 0.0030 & 0.0337 \\
500 & 0.0049 & 0.0185 & 0.0099 & 0.0383 & 0.0055 & 0.0231 & 0.0033 & 0.0195 \\
1000 & 0.0037 & 0.0125 & 0.0069 & 0.0246 & 0.0043 & 0.0155 & 0.0030 & 0.0137 \\
\bottomrule
\end{tabular}
\par\vspace{5pt}
\begin{minipage}{\linewidth}
\footnotesize
\emph{Notes.}  Results use 500 replications and 30 equally spaced doses between the 20th and 80th percentiles of the period-2 treatment distribution.
RMS bias is the root mean squared Monte Carlo bias across doses. RMSE is the root mean squared estimation error across doses and replications.
\end{minipage}
\end{table}

\paragraph{Coverage.}
Table~\ref{tab:copula-coverage} reports simultaneous coverage and average confidence band width. In DGP 1, coverage ranges from $92.7\%$ to $98.3\%$, generally close to the nominal $95\%$ level. In DGP 2, coverage at $n=1000$ is $90.3\%$ for the mean, $90.0\%$ for the median, and $89.3\%$ for the upper quartile. Although DGP 2 satisfies the identifying assumptions, misspecification of the working DR models may lead to lower coverage. In DGP 3, coverage remains close to $95\%$ for the mean, lower quartile, and median, but falls to $91.7\%$ for the upper quartile at $n=1000$. 

Confidence bands narrow with sample size in all three designs. The undercoverage in DGPs 2 and 3 reflects the remaining bias becoming more important as the bands narrow. Thus, declining RMSE, or RMSE close to the correctly specified benchmark, does not necessarily imply coverage close to the nominal level.

\begin{table}[htbp]
\centering
\caption{Coverage and width of 95\% simultaneous confidence bands}
\label{tab:copula-coverage}
\small
\setlength{\tabcolsep}{4.2pt}
\renewcommand{\arraystretch}{1.12}
\begin{tabular}{rrrrrrrrr}
\toprule
 & \multicolumn{2}{c}{Mean} & \multicolumn{2}{c}{$\tau=0.25$} & \multicolumn{2}{c}{$\tau=0.50$} & \multicolumn{2}{c}{$\tau=0.75$} \\
\cmidrule(lr){2-3}\cmidrule(lr){4-5}\cmidrule(lr){6-7}\cmidrule(lr){8-9}
$n$ & Cov. (\%) & Width & Cov. (\%) & Width & Cov. (\%) & Width & Cov. (\%) & Width \\
\midrule
\multicolumn{9}{l}{\textit{Panel A: DGP 1 (Gaussian copula, deterministic slope)}} \\[1pt]
200 & 92.7 & 0.1395 & 95.0 & 0.4344 & 96.0 & 0.3011 & 97.0 & 0.3082 \\
500 & 96.0 & 0.0905 & 97.3 & 0.2540 & 96.3 & 0.1595 & 98.3 & 0.1564 \\
1000 & 93.7 & 0.0627 & 97.3 & 0.1618 & 96.0 & 0.0988 & 94.3 & 0.0891 \\
\addlinespace[2pt]
\midrule
\multicolumn{9}{l}{\textit{Panel B: DGP 2 (Gaussian copula, correlated random slope)}} \\[1pt]
200 & 91.7 & 0.1473 & 93.0 & 0.4280 & 96.0 & 0.3148 & 96.7 & 0.3238 \\
500 & 95.7 & 0.0939 & 95.0 & 0.2428 & 95.7 & 0.1685 & 96.0 & 0.1629 \\
1000 & 90.3 & 0.0650 & 95.0 & 0.1579 & 90.0 & 0.1066 & 89.3 & 0.0941 \\
\addlinespace[2pt]
\midrule
\multicolumn{9}{l}{\textit{Panel C: DGP 3 (Student $t_5$ copula, deterministic slope)}} \\[1pt]
200 & 96.0 & 0.1404 & 96.7 & 0.4485 & 95.0 & 0.2930 & 99.0 & 0.3031 \\
500 & 95.0 & 0.0905 & 95.3 & 0.2479 & 96.7 & 0.1583 & 96.7 & 0.1558 \\
1000 & 95.3 & 0.0626 & 95.0 & 0.1558 & 94.3 & 0.0984 & 91.7 & 0.0893 \\
\bottomrule
\end{tabular}
\par\vspace{5pt}
\begin{minipage}{\linewidth}
\footnotesize
\emph{Notes.} Results are based on 300 Monte Carlo replications, with 299 bootstrap resamples per replication. The 95\% confidence bands are simultaneous across 30 doses. Band widths are averaged across doses.
\end{minipage}
\end{table}

\section{Supplements to Empirical Application}
\label{appsec:empirical}

This section assesses the sensitivity of the empirical results to alternative specifications and covariate adjustment. We consider soil water-holding capacity (WHC) and precipitation as covariates, and we treat precipitation in 2007 and 2008 as separate components of a time-invariant covariate vector.

Table~\ref{tab:edd_sensitivity} reports the estimated effects of increasing extreme heat exposure from 25 to 85 degree-days under alternative specifications. Panel A excludes covariates and replaces the quadratic specification with natural cubic splines in either the outcome or the quasi-stayer distribution regressions. Panel B retains the quadratic specification and progressively includes WHC, precipitation in both years, and squared precipitation terms as covariates.

\begin{table}[htbp]
\centering
\small
\setlength{\tabcolsep}{1pt}
\renewcommand{\arraystretch}{1}
\caption{Effects of extreme heat under alternative specifications}
\label{tab:edd_sensitivity}
\makebox[\textwidth][c]{%
\begin{threeparttable}
\begin{tabular}{@{}l@{\hspace{0em}}cccc@{}}
\toprule
 & \multicolumn{3}{c}{Quantile treatment effect} & ATE \\
\cmidrule(lr){2-4}\cmidrule(l){5-5}
 & Q25 & Median & Q75 & \\
\midrule

\multicolumn{5}{@{}l}{\textit{Panel A. No covariates}} \\
\addlinespace[0.5em]

Quadratic (main specification)
& $-$0.344 & $-$0.082 & $-$0.109 & $-$0.238 \\
& {\footnotesize [$-$0.879, $-$0.134]}
& {\footnotesize [$-$0.112, $-$0.055]}
& {\footnotesize [$-$0.131, $-$0.076]}
& {\footnotesize [$-$0.303, $-$0.189]} \\[0.25em]

Natural cubic spline, outcome DR
& $-$0.276 & $-$0.074 & $-$0.104 & $-$0.193 \\
& {\footnotesize [$-$0.528, $-$0.126]}
& {\footnotesize [$-$0.100, $-$0.038]}
& {\footnotesize [$-$0.123, 0.013]}
& {\footnotesize [$-$0.244, $-$0.144]} \\[0.25em]

Natural cubic spline, stayer DR
& $-$0.224 & $-$0.079 & $-$0.096 & $-$0.240 \\
& {\footnotesize [$-$0.939, $-$0.128]}
& {\footnotesize [$-$0.114, $-$0.056]}
& {\footnotesize [$-$0.122, $-$0.034]}
& {\footnotesize [$-$0.312, $-$0.192]} \\[0.25em]

\addlinespace[0.6em]
\multicolumn{5}{@{}l}{\textit{Panel B. With covariates}} \\
\addlinespace[0.5em]

WHC
& $-$1.046 & $-$0.122 & $-$0.118 & $-$0.339 \\
& {\footnotesize [$-$1.149, $-$0.420]}
& {\footnotesize [$-$0.169, $-$0.081]}
& {\footnotesize [$-$0.134, $-$0.075]}
& {\footnotesize [$-$0.392, $-$0.280]} \\[0.25em]

WHC + precipitation
& $-$0.737 & $-$0.111 & $-$0.117 & $-$0.304 \\
& {\footnotesize [$-$1.138, $-$0.309]}
& {\footnotesize [$-$0.144, $-$0.067]}
& {\footnotesize [$-$0.140, $-$0.074]}
& {\footnotesize [$-$0.361, $-$0.227]} \\[0.25em]

WHC + precipitation + precipitation$^2$
& $-$0.339 & $-$0.079 & $-$0.088 & $-$0.235 \\
& {\footnotesize [$-$0.794, $-$0.148]}
& {\footnotesize [$-$0.117, $-$0.033]}
& {\footnotesize [$-$0.114, $-$0.038]}
& {\footnotesize [$-$0.284, $-$0.178]} \\[0.25em]

\bottomrule
\end{tabular}

\par\vspace{5pt}
\begin{minipage}{\linewidth}
\footnotesize
\noindent\textit{Notes:} The table reports the effects of increasing extreme heat exposure from 25 to 85 degree-days on the 2008 yield
distribution, measured in log points. WHC denotes soil water-holding capacity. ATE denotes the average treatment effect. Brackets report 95\% pointwise percentile bootstrap confidence intervals based on 300 bootstrap replications.
\end{minipage}
\end{threeparttable}%
}

\end{table}

Across all specifications, the estimated quantile treatment effects are negative at all three quartiles, with the largest decline at the 25th percentile. The estimated effects at the median and upper quartile are relatively stable, whereas those at the lower quartile are more sensitive to covariate adjustment. Replacing the quadratic specification with natural cubic splines reduces the magnitude of the estimated effect at the lower quartile. The estimated average treatment effects are negative and statistically significant across all specifications. Overall, the finding that greater heat exposure leads to larger yield losses at lower quantiles is robust across specifications, although the magnitude of these losses varies.

\end{appendix}

\end{document}